\pdfoutput=1
\documentclass[11pt]{article}
\usepackage[utf8]{inputenc}
\usepackage[T1]{fontenc}
\usepackage{cite}
\usepackage{hyperref}
\hypersetup{colorlinks=true,linkcolor=blue2,citecolor=red2,urlcolor=green2,pdfencoding=auto,linktocpage}
\usepackage{amsmath,amssymb,amsbsy,amstext,amsthm,simplewick,amsfonts}
\usepackage{mathrsfs}
\usepackage{graphicx}
\usepackage{wrapfig}
\usepackage{upgreek}
\usepackage{bm} 
\usepackage{framed}
\usepackage{bbm}
\usepackage{textcomp}
\usepackage{adjustbox}
\usepackage{makecell}
\usepackage{tcolorbox}
\usepackage{empheq}
\usepackage[normalem]{ulem}
\usepackage{enumitem}
\usepackage{braket} 
\usepackage{array}
\usepackage{dsfont}
\usepackage{physics}
\usepackage{ulem}
\usepackage{xcolor}
\usepackage{caption}
\usepackage{subcaption}
\usepackage{tocloft}
\usepackage{graphicx}
\usepackage{hhline}
\usepackage{tabularray}
\usepackage{ragged2e}
\usepackage{tikz}
\usetikzlibrary{decorations.pathmorphing,decorations.markings}
\usetikzlibrary{arrows.meta}
\usetikzlibrary{positioning}
\usetikzlibrary{tikzmark,calc}
\usepackage{circuitikz}
\usepackage{booktabs}
\usepackage{pifont}

\usepackage[framemethod=default]{mdframed}

\newmdenv[backgroundcolor=gray!15,%
skipabove=5pt,%
skipbelow=5pt,%
leftmargin=2pt,%
rightmargin=2pt,%
innertopmargin=-6pt,%
innerbottommargin=5pt,%
innerleftmargin=5pt,%
innerrightmargin=5pt,%
splittopskip=0pt,%
splitbottomskip=0pt,%
linewidth=0pt,%
nobreak=true]%
{keyeqn}

\newmdenv[backgroundcolor=gray!15,%
skipabove=5pt,%
skipbelow=5pt,%
leftmargin=2pt,%
rightmargin=2pt,%
innertopmargin=5pt,%
innerbottommargin=5pt,%
innerleftmargin=5pt,%
innerrightmargin=5pt,%
splittopskip=0pt,%
splitbottomskip=0pt,%
linewidth=0pt,%
nobreak=true]%
{keyeqn2}

\usepackage{colortbl}

\definecolor{red2}{RGB}{214, 39, 40}
\definecolor{green2}{RGB}{0,170,0}
\definecolor{blue2}{RGB}{0,100,200}
\definecolor{magenta2}{RGB}{191,64,191}
\definecolor{purple2}{RGB}{112,48,160}
\definecolor{orange2}{RGB}{255,192,0}

\def\Tr{{\rm Tr}}

\def\i{\mathrm{i}}
\def\d{\mathrm{d}}

\def\Re{\mathrm{Re}\,}
\def\Im{\mathrm{Im}\,}
\def\Poly{{\rm Poly}}
\def\Deg{{\rm Deg\,}}

\newcommand{\mdreg}{$m$\&$d$ reg }

\newcommand{\QQ}{\xi}
\newcommand{\del}{\partial}
\newcommand{\vk}{\mathbf{k}}
\newcommand{\vq}{\mathbf{q}}

\numberwithin{equation}{section}

\allowdisplaybreaks[1]
\colorlet{reheat}{blue!8}
\colorlet{reheatLines}{blue!25}
\colorlet{reheatContour}{blue!55}

\usetikzlibrary{decorations.pathmorphing, decorations.markings,
                calc, positioning, arrows.meta, shapes.geometric,patterns.meta,decorations.pathreplacing}
\tikzset{
    prop/.style    = {thick},
    momentum/.style    = {thick, dotted},
    vertex/.style  = {circle, fill=black, inner sep=0pt, minimum size=2pt},
    loopvertex/.style  = {circle, draw=black, inner sep=0pt, minimum size=5pt},
    blob/.style={
    circle, draw, line width=0.6pt, fill=gray!30, minimum size=7mm, inner sep=0pt
    },
    blobvertex/.style={
    circle, fill=black, minimum size=3pt, inner sep=0pt
    },
    xcircle/.style={
        circle, draw, minimum size=5pt, fill=white,inner sep=0pt,
        path picture={
            \draw (path picture bounding box.south east) -- (path picture bounding box.north west);
            \draw (path picture bounding box.south west) -- (path picture bounding box.north east);
        }
    }
}

\usetikzlibrary{calc}
\newcommand{\bub}[3]{%
  \draw[loop] (#1) to[bend left=#3]  (#2);
  \draw[loop] (#1) to[bend right=#3] (#2);
  }

\newcommand{\drawcorr}{\useasboundingbox (-0.2,-0.7) rectangle (1.2,0.7); 
            \fill[reheat,opacity=0.8] (-0.2,-0.7) rectangle (1.2,0.7);
            \draw[reheatContour,thick] (-0.2,-0.7) rectangle (1.2,0.7);}

\newsavebox{\dSgridbox}
\newcommand{\wavepacketfills}{%
  \begin{scope}[blend mode=multiply]
  \fill[blue2,fill opacity=0.22] (0,6) -- (0,3) arc[start angle=180,end angle=360,radius=0.6] -- (1.2,6) -- cycle;
  \fill[orange2,fill opacity=0.30] ({0.6+0.6/sqrt(2)},{3-0.6/sqrt(2)})
      arc[start angle=-45,end angle=-225,radius=0.6]
      -- ({0.6-0.6/sqrt(2)+6-(3+0.6/sqrt(2))},6) -- ({0.6+0.6/sqrt(2)+6-(3-0.6/sqrt(2))},6) -- cycle;
  \end{scope}}
\newcommand{\wavepacketoutlines}{%
  \draw[blue2,very thick] (0,6) -- (0,3) arc[start angle=180,end angle=360,radius=0.6] -- (1.2,6);
  \draw[orange2,very thick] ({0.6-0.6/sqrt(2)+6-(3+0.6/sqrt(2))},6) -- ({0.6-0.6/sqrt(2)},{3+0.6/sqrt(2)})
      arc[start angle=135,end angle=315,radius=0.6] -- ({0.6+0.6/sqrt(2)+6-(3-0.6/sqrt(2))},6);
  \draw[blue2,very thick] (0.6,3) circle[radius=0.6];
  \draw[orange2,very thick,dash pattern=on 3pt off 3pt] (0.6,3) circle[radius=0.6];}
\newcommand{\poincareframe}{%
  \draw (0,0) -- (6,0); \draw[thick] (0,0) -- (0,6); \draw[blue!55,very thick] (0,6) -- (6,6);
  \draw (6,6) -- (6,0); \draw[thick] (0,0) -- (6,6); \draw[red,dashed,thick] (0,6) -- (3,3);}
\usetikzlibrary{decorations.pathreplacing}

\begin{document}

\begin{titlepage}
	\setcounter{page}{1} \baselineskip=15.5pt 
	\thispagestyle{empty}

    \begin{center}
		{\fontsize{18}{18}\centering {\bf Zooming in on Loops in the Wavefunction Formalism}}\\
	\end{center}
 
	\vskip 18pt
	\begin{center}
		\noindent
		{\fontsize{12}{18}\selectfont Alexander Farren\footnote{\tt amf94@cam.ac.uk}$^{,a}$ and Xi Tong  \footnote{\tt x.tong2@uva.nl}$^{,b,a}$}
	\end{center}
	
	\begin{center}
		\vskip 12pt
		$^{a}$ \textit{Department of Applied Mathematics and Theoretical Physics, University of Cambridge,\\Wilberforce Road, Cambridge, CB3 0WA, UK} \\
        \vskip 6pt
        $^{b}$ \textit{Institute of Physics, University of Amsterdam, Amsterdam, 1098 XH, The Netherlands} 
	\end{center}

	\vskip 40pt
		
	\noindent\rule{\textwidth}{0.5pt}
	\noindent \textbf{Abstract} ~~ Just as in quantum mechanics, expectation values can be computed in the Schrödinger picture of quantum field theory using the Born rule. However, due to the infinite dimensionality of the functional basis of fields, one encounters divergent loop integrals in perturbation theory when the wavefunction is non-Gaussian. We explore the ultraviolet (UV) divergences of these Born loops and demonstrate that they are qualitatively different from those appearing in the calculation of the wavefunction itself. In particular, we argue that Born loops are UV-divergent only if interactions persist until the observation time, and can therefore be renormalised by local counterterms on this time slice. This generates an operator dressing in the form of local field redefinitions. Focusing on late-time cosmological correlators in $(d+1)$-dimensional de Sitter, we then derive bounds on the superficial degree of UV divergence of Born loops for a soft, massless scalar that respects scale invariance. In $d=3$, our bound implies that theories with single Adler zeros (such as ordinary shift-symmetric theories) exhibit UV-convergent Born loops for all correlators but the power spectrum, whereas softer theories with double or higher Adler zeros exhibit completely UV-convergent Born loops for all correlators.

	
\end{titlepage} 


\newpage
\setcounter{page}{2}
{
	\tableofcontents
}

\newpage

\section{Introduction}

Expectation values (often called in-in correlators) play the central role of observables in primordial cosmology~\cite{Maldacena:2002vr,Weinberg:2005vy}. We try to infer our early cosmic history by measuring the statistics of observational data coming from a specific moment in time. In the inflationary paradigm, this special moment is most conveniently chosen as the reheating surface, where the massless quantum fluctuations have become frozen outside the Hubble horizon and later become imprinted in the $n$-point correlation function of local operators. These so-called primordial non-Gaussianities are then inferred from cosmological datasets at later times, such as anisotropies of the cosmic microwave background (CMB), inhomogeneities of the large-scale structure (LSS) and the 21-cm tomography of neutral hydrogen atoms during the dark ages~\cite{Meerburg:2019qqi,Achucarro:2022qrl}.

\vskip 5pt

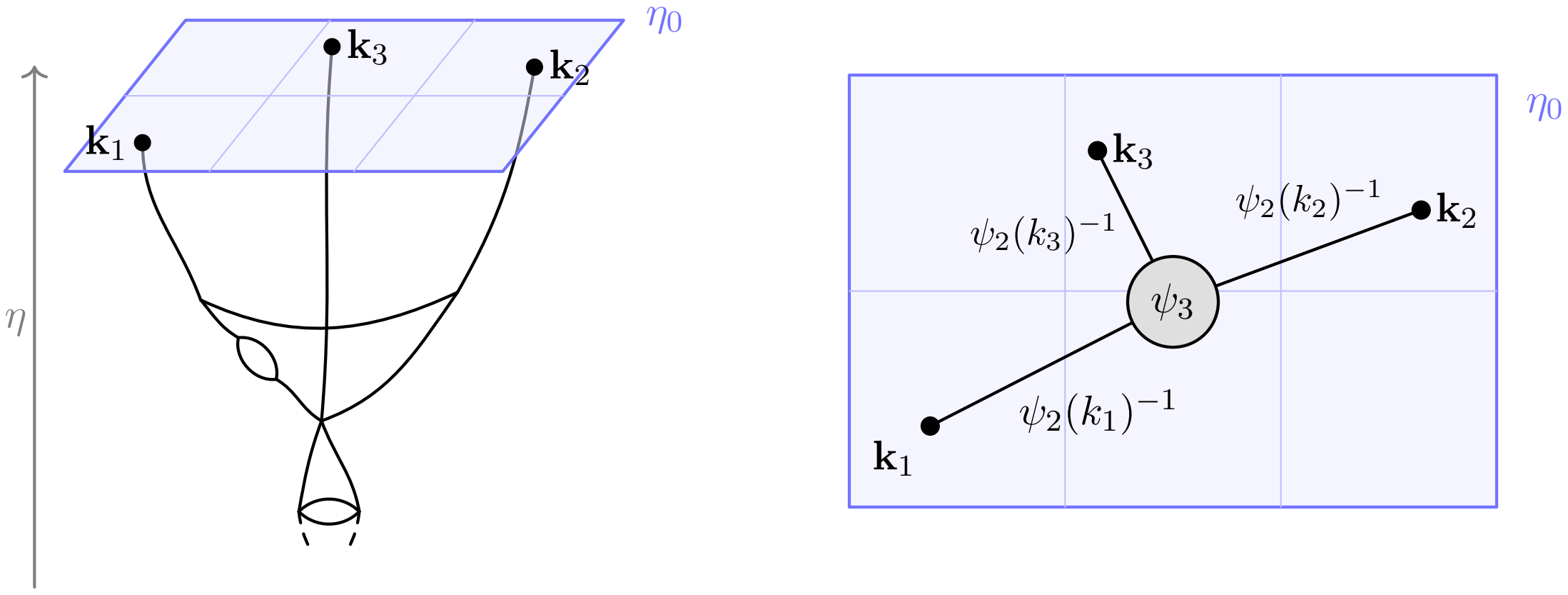
\begin{figure}[htb]
\begin{minipage}[h]{0.48\textwidth}
\centering
\begin{tikzpicture}[scale=0.7,
  line cap=round,line join=round,
  leg/.style={thick},
  loop/.style={thick},
  bdot/.style={circle,fill=black,inner sep=1.6pt},
  vtx/.style={circle,fill=black,inner sep=1.3pt}
]

\coordinate (SW) at (0.4,0);
\coordinate (SE) at (6.2,0);
\coordinate (NE) at (7.8,2.0);
\coordinate (NW) at (2.0,2.0);

\coordinate (P1) at (1.43,0.38);
\coordinate (P2) at (6.62,1.38);
\coordinate (P3) at (3.94,1.65);

\coordinate (V1) at (2.2,-1.7);
\coordinate (V2) at (5.6,-1.6);
\coordinate (V3) at (3.8,-3.3);

\draw[leg] (P1) to[out=-90,in=110] (V1);
\draw[leg] (P2) to[out=-100,in=60]  (V2);
\draw[leg] (P3) to[out=-95,in=85]   (V3);

\draw[loop] (V1) to[out=-25,in=205] (V2);   
\draw[loop] (V2) to[out=235,in=20]  (V3);   
\coordinate (c1) at (2.7,-2.2);
\coordinate (c2) at (3.2,-2.75);
\draw[loop] (V1) to[out=-50,in=150] (c1);
\bub{c1}{c2}{55}
\draw[loop] (c2) to[out=-30,in=150] (V3);

\coordinate (W1) at (3.5,-4.5);
\coordinate (W2) at (4.3,-4.5);
\draw[loop] (V3) to[out=-110,in=80] (W1);
\draw[loop] (V3) to[out=-70,in=100] (W2);
\draw[loop] (W1) to[bend left=45]  (W2);
\draw[loop] (W1) to[bend right=45] (W2);

\coordinate (U1) at ($(W1)+(0.15,-0.5)$);
\coordinate (U2) at ($(W2)+(-0.15,-0.5)$);
\draw[loop,dashed] (W1) to[bend right=10] (U1);
\draw[loop,dashed] (W2) to[bend left=10] (U2);

\draw[->,thick,gray] (0,-5.5)--(0,1.4);
\node[gray] at (-0.25,-2.0) {$\eta$};

\fill[reheat,opacity=0.5] (SW)--(SE)--(NE)--(NW)--cycle;
\draw[reheatContour,thick] (SW)--(SE)--(NE)--(NW)--cycle;
\draw[reheatLines] ($(SW)!0.33!(SE)$)--($(NW)!0.33!(NE)$);
\draw[reheatLines] ($(SW)!0.66!(SE)$)--($(NW)!0.66!(NE)$);
\draw[reheatLines] ($(SW)!0.5!(NW)$)--($(SE)!0.5!(NE)$);
\node[reheatContour] at ($(NE)+(0.55,0.0)$) {$\eta_0$};

\foreach \p in {P1,P2,P3} \node[bdot] at (\p) {};

\node[right]       at (P3) {$\mathbf{k}_3$};
\node[left]  at (P1) {$\mathbf{k}_1$};
\node[right]       at (P2) {$\mathbf{k}_2$};

\end{tikzpicture}
\end{minipage}
\begin{minipage}[h]{0.5\textwidth}
\centering
\begin{tikzpicture}[
  line cap=round,line join=round,
  leg/.style={thick},
  bdot/.style={circle,fill=black,inner sep=1.8pt},
  prop/.style={font=\small,inner sep=2pt}
]

\fill[reheat,opacity=0.5] (0,0) rectangle (6,4);
\draw[reheatContour,thick] (0,0) rectangle (6,4);
\foreach \x in {2,4} \draw[reheatLines] (\x,0)--(\x,4);   
\draw[reheatLines] (0,2)--(6,2);                          
\node[reheatContour] at (6.45,3.7) {$\eta_0$};

\coordinate (P1) at (0.75,0.75);
\coordinate (P2) at (5.30,2.75);
\coordinate (P3) at (2.30,3.30);

\coordinate (C) at (3.0,1.9);

\draw[leg] (P1)--(C) node[pos=.6,below right = 0.3,anchor=north] {$\psi_2(k_1)^{-1}$};
\draw[leg] (P2)--(C) node[prop,pos=0.45,above=0.2] {$\psi_2(k_2)^{-1}$};
\draw[leg] (P3)--(C) node[prop,pos=0.50,below left=0.1,anchor=east]       {$\psi_2(k_3)^{-1}$};

\fill[gray!25] (C) circle (0.42);
\draw[thick]   (C) circle (0.42);
\node at (C) {$\psi_3$};

\node[bdot] at (P1) {}; \node[below left] at (P1) {$\mathbf{k}_1$};
\node[bdot] at (P2) {}; \node[right]      at (P2) {$\mathbf{k}_2$};
\node[bdot] at (P3) {}; \node[right]      at (P3) {$\mathbf{k}_3$};
\end{tikzpicture}
\end{minipage}
    \caption{The wavefunction approach to quantum field theory (QFT) involves two acts. Act~1 (left) computes the wavefunction coefficients $\psi_n$ from bulk Witten diagrams using the interaction Lagrangian; shown is a multi-loop contribution to $\psi_3$. Act~2 (right) computes expectation values from the Born rule 
    with its own perturbation theory on the boundary: the $\psi_{n\geq 3}$ acts as a vertex and $\psi_2^{-1}$ is the propagator in this tree Born diagram. 
    Measurements are performed on the \textcolor{blue!55}{blue} hypersurface $\eta_0$.}
    \label{fig:wavefunction}
\end{figure}

This two-act conceptual procedure of an evolution and a measurement is best embodied by the wavefunction formalism~\cite{Maldacena:2002vr,Symanzik:1981wd,Anninos:2014lwa,Arkani-Hamed:2017fdk}. Here, one first computes the Schrödinger wavefunctional $\Psi[\varphi;\eta_0]$ by projecting the time-evolved Bunch--Davies initial state $\ket{\Psi(\eta_0)}$ at time $\eta_0$ onto the field eigenbasis $\ket{\varphi}$, before squaring and performing an average of observables over different boundary field configurations (see Figure \ref{fig:wavefunction} for an illustration of the two-stage procedure to observables in the wavefunction formalism). Of the two, the first act has been the most studied by far. It follows from a bulk Hamiltonian evolution, with the output being a set of wavefunction coefficients whose analytic structure is highly constrained by unitarity~\cite{Goodhew:2020hob,Baumann:2021fxj,Goodhew:2021oqg,Melville:2021lst,DiPietro:2021sjt,Meltzer:2021zin}, locality~\cite{Jazayeri:2021fvk}, causality~\cite{Tong:2021wai,Salcedo:2022aal,Agui-Salcedo:2023wlq} and symmetries~\cite{Green:2020ebl,Pajer:2020wxk,Cespedes:2020xqq,Arkani-Hamed:2018kmz,Goodhew:2024eup}. The recent decade has also witnessed a revolution in computational tools for understanding the kinematic dependence of these wavefunction coefficients and their cosmological amplitude cousins, including differential equations~\cite{Arkani-Hamed:2018kmz,Hillman_2022,Arkani-Hamed:2023bsv,De:2023xue,Baumann:2026atn}, integral representations~\cite{Sleight:2019mgd,Qin:2022fbv,Qin:2023bjk,Liu:2024str,Belrhali:2026ktb,Belrhali:2026ygh}, geometry~\cite{Arkani-Hamed:2017fdk,Arkani-Hamed:2024jbp,Benincasa:2024leu,Arundine:2026fbr,Arundine:2026myr,Figueiredo:2025daa}, spectral decomposition~\cite{Xianyu:2022jwk,Loparco:2023rug,Werth:2024mjg,Grafe:2026avi,Aoki:2026vbc}, amplitude uplifts~\cite{Chowdhury:2025ohm,Chowdhury:2026upp,Lee:2023kno,Cespedes:2025dnq}, and holography~\cite{Sleight:2021plv,DiPietro:2021sjt,Goodhew:2024eup,Thavanesan:2025ibm}. 

In contrast, the second act of using the Born rule to compute in-in expectation values remains less understood. Formally, it is equivalent to a classical statistical average over field configurations sampled from the probability distribution $|\Psi[\varphi;\eta_0]|^2$. However, because the wavefunction coefficients are mutually related by the same underlying Hamiltonian evolution, performing this boundary average is highly non-trivial. The Born rule induces cancellation of certain kinematic singularities through the erasure of intermediate boundary conditions~\cite{Agui-Salcedo:2023wlq,Lee:2023jby,Chowdhury:2023arc,Arkani-Hamed:2025mce,Pimentel:2026kqc,Zhu:2026xil}, but can also dominate the infrared (IR) and, after coarse graining, reproduce stochastic inflation~\cite{Cespedes:2023aal}. Interestingly the Born rule itself admits an all-order duality that maps between wavefunctions and correlators, allowing an efficient extraction of parity-violating signals~\cite{Stefanyszyn:2023qov,Stefanyszyn:2024msm,Stefanyszyn:2025yhq}. Ultimately, the wavefunction formalism repackages the in-in perturbation theory in a way that highlights different physical aspects of quantum field dynamics.

\vskip 5pt

We consider measurements performed at a fixed time $\eta_0$ (not necessarily asymptotic), in which case the Born rule is sensitive to important finite-time effects to which the in-out amplitudes are blind. In particular, performing the boundary Born path integral perturbatively introduces loop-level contractions of pre-computed wavefunction coefficients when $\abs{\Psi[\varphi;\eta_0]}^2$ is non-Gaussian. These contributions, which we shall refer to as \emph{Born loops} (which at leading order reduce to the ``classical'' loops defined in previous works~\cite{Cespedes:2023aal,Jain:2025maa,Farren:2026hao}), could diverge in the ultraviolet (UV) and must therefore be renormalised. Such divergences prevent expectation values and wavefunction coefficients from being simultaneously renormalised by the same set of counterterms in the Lagrangian. One might hope that Born loop divergences could entirely cancel with those from the wavefunction loops in the bulk path integral, so that the correlators are finite as long as the corresponding renormalised amplitudes are. However, this cancellation is incomplete in general and there are still leftover divergences in the result. Yet it is natural to renormalise the theory such that the observed expectation values are finite (especially for cosmological correlators). This means one can either \emph{(i)} ensure finiteness of the observed correlators only, leaving intermediate wavefunction coefficients divergent, or \emph{(ii)} first add counterterms which renormalise wavefunction coefficients and then compensate by adding more to tame Born loops. 

We argue that while Choice \emph{(i)} is always viable in practice, Choice \emph{(ii)} is equally well defined and provides more physical insights beyond correlators. We will show how the Born loops UV-diverge solely due to interactions near the observation time $\eta_0$ for a unitary theory in the vacuum. Therefore, the additional counterterms needed to remove these UV divergences according to Choice \emph{(ii)} are necessarily local operators on the boundary, meaning the original set of bulk counterterms added to the action to renormalise wavefunctions also do the job for asymptotic observables like amplitudes. These boundary counterterms generate a local non-linear field redefinition that effectively \emph{dresses} the input operators in the expectation value. Our finding echoes Symanzik's arguments in~\cite{Symanzik:1981wd} (see also~\cite{Jaramillo:1998ff} for related discussions) and generalises straightforwardly to non-renormalisable effective field theories (EFTs). 

As a corollary of this result, we show that if the interactions are switched off adiabatically before the observation time, all Born loops converge in the UV and no operator dressing is generated. In particular, for a single massless scalar in ${\rm dS}_{d+1}$ and at late times, we derive bounds on the UV scaling of Born loops according to its softness by extracting the superficial degree of divergence. From our bound, we learn that in $d=3$ the theories whose late-time wavefunctions exhibit single (double) Adler zeros are fully \emph{Born-finite} for expectation values of $n\geq 3$ ($n\geq 2$) fields. A generalisation of these bounds to power-law FLRW spacetimes is also considered but limited to one-loop order.

\vskip 5pt

\paragraph{Outline.} We start with a brief review of wavefunction coefficients and the Born rule for QFT in Section \ref{CLReviewSection}, before diving into the origin of UV-divergent Born loops in Section \ref{OriginSection}. After having developed in Section \ref{boundaryDressingSection} an understanding of how to renormalise these loops, we explore which theories in de Sitter are Born-finite and free of operator dressing in Section \ref{dSBoundsSection}. We summarise and give an outlook in Section \ref{SummarySection}. Technical details about the de Sitter discussion are included as Appendices \ref{app:details-bound} and \ref{app:cubic}. A supplementary generalisation of the UV-scaling bounds to FLRW spacetimes is given in Appendix \ref{FLRWBoundsSection}.

\paragraph{Notations and conventions.} Throughout this paper, we adopt natural units $c=\hbar=1$ and work with the $(-+\cdots+)$ metric sign convention with $d$ spatial dimensions, unless otherwise specified. Fourier transforms are defined by
\begin{align}
	f(\mathbf{x})=\int\frac{\d^d\mathbf{k}}{(2\pi)^d}e^{i\mathbf{k}\cdot \mathbf{x}}f(\mathbf{k})\equiv\int_{\mathbf{k}}e^{i\mathbf{k}\cdot \mathbf{x}}f(\mathbf{k})~.
\end{align}
We distinguish the wavefunction Witten diagrams in the bulk and the Born diagrams which compute expectation values on the boundary by
\begin{align}
    \begin{tikzpicture}[baseline={([yshift=-.6ex]current bounding box.center)}, line cap=round] 
    \useasboundingbox (-0.3,-0.8) rectangle (1.3,0.5); 
    \coordinate (M1) at (1/4,-0.25); 
    \coordinate (M2) at (3/4,-0.25); 
    \draw[prop] (0.1,0.3) -- (M1); 
    \draw[prop] (0.9,0.3) -- (M2); 
    \draw[prop] (M1) to[out=80, in=100, looseness=1.0] (M2); 
    \draw[prop] (M1) to[out=-80, in=-100, looseness=1.0] (M2); 
    \draw[reheatContour, line width=1.2pt] (-0.3,0.3) -- (1.3,0.3); 
    \end{tikzpicture}=\text{Wavefunctions } \psi_n~,\qquad
    \begin{tikzpicture}[baseline={([yshift=-.6ex]current bounding box.center)}, line cap=round]
            \drawcorr;
            \node[vertex] (M1) at (1/4, 0) {};
            \node[vertex] (M2) at (3/4, 0) {};
            \draw[prop] (0,0)  -- (M1);
            \draw[prop] (M2)   -- (1,0);
            \draw[prop] (M1) to[out=60,  in=120,  looseness=1.0] (M2);
            \draw[prop] (M1) to[out=-60, in=-120, looseness=1.0] (M2);
    \end{tikzpicture}=\text{Correlators } B_n~.
\end{align}
Sums of energy variables are denoted by $k_{i_1\cdots i_m}\equiv k_{i_1}+\cdots +k_{i_m}$. For simplicity we subtract tadpoles so that they do not appear in perturbation theory. We use hats to denote renormalised quantities $\widehat\psi_n,\ \widehat B_n$.

\section{Loops in the wavefunction formalism}\label{CLReviewSection}

In this section, we provide a short review on the wavefunction formalism for in-in correlators in QFT and discuss the different loop contributions in this approach. See~\cite{LONG1998247,Cespedes:2020xqq,Goodhew:2020hob} for reviews and also~\cite{Cespedes:2023aal,Palma:2026qgn,Benincasa:2024ptf,Jain:2025maa,Farren:2026hao,Huenupi:2024ztu,Green:2024cmx} for related discussions.

\subsection{A tale of two loops}
\label{sec:QvsC-loops}

Consider a scalar field $\phi$ in a flat FLRW universe with a metric $\d s^2=a^2(\eta)(-\d \eta^2+\d\mathbf{x}^2)$. We assume that the conformal time extends to past infinity i.e. $-\infty<\eta<0$, such that the scalar field is prepared in the asymptotic Bunch--Davies vacuum $|\Psi\rangle_{-\infty^+}=|\Omega\rangle$, where $-\infty^\pm\equiv -\infty(1\mp i\epsilon)$. In the Schrödinger picture, the finite-time state is obtained from applying a unitary evolution operator to the state\footnote{For simplicity, we assume the scalar field by itself forms a closed quantum system at low energy scales and evolves unitarily. We will see later in Section \ref{boundaryDressingSection} that this assumption is self-consistent under a unitary and local renormalisation of UV divergences.},
\begin{align}
    |\Psi\rangle_{\eta_0}=U(\eta_0,-\infty^+)|\Omega\rangle~.
\end{align}
To extract the physical information of the scalar field quantum state, we expand it in the field-eigenstate basis $\hat\phi(\mathbf{x}) |\varphi\rangle=\varphi(\mathbf{x})|\varphi\rangle$ and define the cosmological wavefunctional
\begin{align}
    \Psi[\varphi;\eta_0]\equiv\langle \varphi|\Psi\rangle_{\eta_0}=\int_{\phi(-\infty^+)=0}^{\phi(\eta_0)=\varphi}[\mathcal{D}\phi] \,e^{i S[\phi]}~,
\end{align}
where in the second step we have rewritten the evolution operator as a path integral over bulk field configurations that start out in the vacuum at past infinity and end up with the boundary value $\varphi$ at the observation time $\eta_0$. At this stage, the scalar field is still in a pure state and retains its quantum properties as a coherent superposition of field-value eigenstates. The distinction from a classical deterministic evolution from prescribed initial conditions is manifest in both the quantum initial condition $\phi(-\infty^+)=0$ and the deviation from the on-shell saddle,
\begin{align}
    \left.\frac{\delta S}{\delta\phi}\right|_{\phi=\phi_{\rm os}(\varphi)}=0~,\label{classicalEoM}
\end{align}
so that the cosmological wavefunctional can be decomposed as
\begin{align} 
    \Psi= \underbrace{ e^{i S[\phi_{\rm os}(\varphi)]} \vphantom{\int_{\delta\phi(-\infty)=0}^{\delta\phi(\eta_0)=0}} }_{\text{Wavefunction trees}} \times \underbrace{ \int_{\delta\phi(-\infty^+)=0}^{\delta\phi(\eta_0)=0} [\mathcal{D}\delta\phi]\, e^{i\left(S[\phi_{\rm os}+\delta\phi]-S[\phi_{\rm os}]\right)} }_{\text{Wavefunction loops}} ~. \label{bulkSPExpansion}
\end{align}
The first factor here represents the on-shell saddle, whereas the second factor characterises off-shell quantum corrections. Note that the on-shell saddle is not entirely classical, since the solutions to \eqref{classicalEoM} involve a quantum initial condition. For convenience, the cosmological wavefunctional is often parametrised as an exponential of boundary fields in momentum space,
\begin{align} 
	\label{WFU}
	\Psi[\varphi;\eta_0] = \exp\left[+\sum_{n=2}^{\infty}\frac{1}{n!} \int_{\mathbf{k}_{1} \cdots \mathbf{k}_{n}} \psi_{n}(\{ \mathbf{k} \};\eta_0)\, (2 \pi)^d \delta^d \bigg(\sum_{{\sf a}=1}^n {\mathbf{k}}_{\sf a} \bigg)\varphi(\mathbf{k}_{1}) \cdots \varphi(\mathbf{k}_{n}) \right] ~,
\end{align}
where $\psi_n$'s are \emph{wavefunction coefficients} that encode the kinematic dependence of the state $\Psi$ with respect to $n$ external boundary fields. These wavefunction coefficients can be computed perturbatively in the case of weak couplings, and the saddle-point expansion \eqref{bulkSPExpansion} gives a natural way to organise the diagrammatic expansion: the on-shell saddle yields tree diagrams whereas the off-shell corrections yield loop diagrams. These loop diagrams represent genuine deviation from a classical deterministic evolution and have been referred to as ``quantum loops'' in the literature~\cite{Cespedes:2023aal,Jain:2025maa}. To avoid any confusion, we shall hereafter use the more precise name  \emph{wavefunction loops}. Since quantum fluctuations can happen anywhere in the spacetime, wavefunction loops are also bulk loops. Correspondingly, the full wavefunction coefficients can be expanded as
\begin{align}
    \psi_n=\psi_n^{(0)}+\psi_n^{(1)}+\psi_n^{(2)}+\cdots~,
\end{align}
where $\psi_n^{(\ell)}$ collects all $n$-point wavefunction diagrams with $\ell$ loops.

The observables of interest are the in-in correlators of local operators (often just the scalar field $\phi$ but sometimes also its canonical conjugate $\uppi$). These are defined as an equal-time expectation value and are computed from the wavefunction via the Born rule,
\begin{align}
    \left\langle\mathcal{O}(\hat\phi,\hat\uppi)\right\rangle_{\eta_0}=\frac{{}_{\eta_0}\langle\Psi |\mathcal{O}(\hat\phi,\hat\uppi)|\Psi\rangle_{\eta_0}}{{}_{\eta_0}\langle\Psi |\Psi\rangle_{\eta_0}}=\frac{\int \mathcal{D}\varphi \, \Psi^*[\varphi;\eta_0] \,\mathcal{O}(\varphi,-i\frac{\delta}{\delta \varphi})\, \Psi[\varphi;\eta_0]}{\int \mathcal{D}\varphi\, \Psi^*[\varphi;\eta_0]\, \Psi[\varphi;\eta_0]}~,\label{BornRule}
\end{align}
which is familiar from textbook quantum mechanics. We note that when restricted to field correlators, the Born rule is mathematically indistinguishable from a statistical average drawn from a classical probability distribution $P[\varphi;\eta_0]\equiv |\Psi|^2/\int\mathcal{D}\varphi \,|\Psi|^2$,
\begin{align}
    \label{eq:field-restricted-Born}
    B_n(\{\vk\};\eta_0)\equiv \left\langle\hat\phi_{\vk_1}\cdots \hat\phi_{\vk_n}\right\rangle_{\eta_0}=\int \mathcal{D}\varphi \, P[\varphi;\eta_0] \,\varphi_{\vk_1}\cdots\varphi_{\vk_n}~.
\end{align}
In this sense, field correlators may also be understood as averaging over a classical mixture of random fields, with their quantum origin hidden in the functional dependence of the probability distribution. 
For weakly coupled scalars, the wavefunctional $\Psi$ is nearly Gaussian $\Psi[\varphi]\sim e^{\int \psi_2 \varphi^2}$, thus the Born rule can again be performed perturbatively using diagrammatics on the boundary,
\begin{align} 
    \label{eq:perturbative-Born}
    \int\mathcal{D}\varphi \, e^{\frac{1}{2}\int_{\mathbf{p}}\rho_2(p;\eta_0)\varphi(\mathbf{p})\varphi(-\mathbf{p})}\,\varphi_{\vk_1}\cdots\varphi_{\vk_n} \sum_{m=0}^\infty \frac{1}{m!}\left[\sum_{j=3}^\infty\int_{\mathbf{p}_1\cdots\mathbf{p}_j}\frac{\rho_j(\{\mathbf{p}\};\eta_0) }{j!}\varphi_{\mathbf{p}_1}\cdots\varphi_{\mathbf{p}_j}\right]^m~,
\end{align}
with the Gaussian power spectrum $B_2(p;\eta_0)=[-\rho_2(p;\eta_0)]^{-1}$ acting as the boundary propagator and the non-Gaussian kernels $\rho_n(\{\mathbf{p}\})\equiv \psi_n(\{\mathbf{p}\})+\psi_n^*(\{-\mathbf{p}\})$  for $n\geq 3$ acting as boundary vertices. Each vertex is given by a fully resummed non-Gaussian kernel, $\rho_j=\rho_j^{(0)}+\rho_j^{(1)}+\rho_j^{(2)}+\cdots$ which can be expanded in perturbation theory and spatial momentum conservation is imposed at each vertex, i.e. $(2\pi)^d \delta(\sum_j \mathbf{p}_j)$. (One should also expand the Gaussian kernel around the free theory $\rho_2^{(0)}$ to perform Wick contractions where $\rho_2^{(L)}$ for $L\geq 1$ are now counted as vertices.)

We call the loop-level contraction of the non-Gaussian kernels the \emph{Born loops}. Readers acquainted with the wavefunction approach may be aware of these under the name ``classical loops''~\cite{Cespedes:2023aal}. Indeed the two are closely related. At leading order, one can truncate $\rho_j\approx\rho_j^{(0)}$ in which case the Born loops reduce to the ``classical'' loops defined in~\cite{Cespedes:2023aal} by only involving tree-level kernels $\rho_j^{(0)}$.\footnote{We thank Dong-Gang Wang for useful discussions which clarified this point.} At higher orders, the Born loops additionally include kernels with higher wavefunction loops. One can therefore view the wavefunction formalism as repackaging the loop expansion in the in-in formalism in a \emph{nested} fashion: wavefunction loops in the bulk add up first to form effective vertices which can be arranged into Born loops on the boundary, as schematically depicted in Fig.~\ref{fig:wavefunction}.

A systematic way to implement the Born rule is via the cumulant generating functional~\cite{Stefanyszyn:2024msm,Palma:2026qgn}
\begin{align}
    Z[J]=\int\mathcal{D}\varphi\ P[\varphi;\eta_0] \ e^{i \int_{\mathbf{k}}J(\mathbf{k})\varphi(-\mathbf{k})}~,
\end{align}
where the connected $n$-point field correlators are defined as the coefficients of its Taylor-expanded exponent,
\begin{align} 
	Z[J] = \exp\left[+\sum_{n=2}^{\infty}\frac{i^n }{n!} \int_{\mathbf{k}_{1} \cdots \mathbf{k}_{n}} B_{n}(\{ \mathbf{k} \};\eta_0)\, (2 \pi)^d \delta^d \bigg(\sum_{{\sf a}=1}^n {\mathbf{k}}_{\sf a} \bigg)J(-\mathbf{k}_{1}) \cdots J(-\mathbf{k}_{n}) \right] ~.
\end{align}
A boundary saddle point expansion thus distinguishes Born trees and Born loops,
\begin{align}
    Z[J]=\underbrace{P[\varphi_{\rm os}(J)]e^{i \int_{\mathbf{k}}J(\mathbf{k})\varphi_{\rm os}(-\mathbf{k})}\vphantom{\int\mathcal{D}\delta\varphi \frac{P[\varphi_{\rm os}(J)+\delta\varphi]}{P[\varphi_{\rm os}(J)]} }}_{\text{Born trees}} \times\underbrace{\int\mathcal{D}\delta\varphi \frac{P[\varphi_{\rm os}(J)+\delta\varphi]}{P[\varphi_{\rm os}(J)]} e^{i \int_{\mathbf{k}}J(\mathbf{k})\delta\varphi(-\mathbf{k})}}_{\text{Born loops}}~,
\end{align}
with the boundary saddle $\varphi_{\rm os}(J)$ solved from
\begin{align}
    \left.\frac{\delta \log P }{\delta\varphi}\right|_{\varphi=\varphi_{\rm os}(J)}+i J=0~.
\end{align}
One can likewise define the Born loop expansion for the field correlators,
\begin{align}
    B_n=B_n^{[0]}+B_n^{[1]}+B_n^{[2]}+\cdots~,
\end{align}
where the superscript in square brackets counts the Born loops. In perturbative calculations, one must also truncate the wavefunction loops to stay at a fixed order in the couplings, 
\begin{align}
     B_n^{[L]}=\sum_{\ell=0}^\infty B_n^{[L](\ell)}=B_n^{[L](0)}+B_n^{[L](1)}+B_n^{[L](2)}+\cdots~,
\end{align}
and $B_n^{[L](\ell)}$ collects all Born diagrams with $L$ Born loops and a total of $\ell$ wavefunction loops.

\paragraph{Examples.} Suppose one wanted to compute an $n$-point expectation value $B_n=\langle \varphi^n(\eta_0)\rangle$ in a theory with a bulk cubic vertex like $g\phi^3$ up to $\mathcal{O}(g^4)$. First, one computes the wavefunction coefficients from bulk Feynman-Witten diagrams. Each vertex wavefunction coefficient scales as 
\begin{equation}
    \label{eq:wavefunction-counting}
    \psi_{n}^{(\ell)}\sim g^{n+2(\ell-1)}
\end{equation}
where $\ell$ counts the number of bulk wavefunction loops, so that up to $\mathcal{O}(g^4)$ we must compute
\begin{align}
    &\psi_2^{(0)}=\begin{tikzpicture}[baseline={([yshift=-.6ex]current bounding box.center)}, line cap=round] 
    \useasboundingbox (-0.3,-0.8) rectangle (1.3,0.5); 
    \coordinate (M) at (1/2,-0.25); 
    \draw[prop] (0.1,0.3) -- (M); 
    \draw[prop] (0.9,0.3) -- (M); 
    \draw[reheatContour, line width=1.2pt] (-0.3,0.3) -- (1.3,0.3); 
    \end{tikzpicture}~,\qquad
    \psi_2^{(1)}=\begin{tikzpicture}[baseline={([yshift=-.6ex]current bounding box.center)}, line cap=round] 
    \useasboundingbox (-0.3,-0.8) rectangle (1.3,0.5); 
    \coordinate (M1) at (1/4,-0.25); 
    \coordinate (M2) at (3/4,-0.25); 
    \draw[prop] (0.1,0.3) -- (M1); 
    \draw[prop] (0.9,0.3) -- (M2); 
    \draw[prop] (M1) to[out=80, in=100, looseness=1.0] (M2); 
    \draw[prop] (M1) to[out=-80, in=-100, looseness=1.0] (M2); 
    \draw[reheatContour, line width=1.2pt] (-0.3,0.3) -- (1.3,0.3); 
    \end{tikzpicture}~,\\
    &\psi_3^{(0)}=\begin{tikzpicture}[baseline={([yshift=-.6ex]current bounding box.center)}, line cap=round] 
    \useasboundingbox (-0.3,-0.8) rectangle (1.3,0.5); 
    \coordinate (M) at (1/2,-0.25); 
    \draw[prop] (0.1,0.3) -- (M); 
    \draw[prop] (0.5,0.3) -- (M); 
    \draw[prop] (0.9,0.3) -- (M); 
    \draw[reheatContour, line width=1.2pt] (-0.3,0.3) -- (1.3,0.3); 
    \end{tikzpicture}~,\qquad \psi_3^{(1)}=\begin{tikzpicture}[baseline={([yshift=-.6ex]current bounding box.center)}, line cap=round] 
    \useasboundingbox (-0.3,-0.8) rectangle (1.3,0.5); 
    \coordinate (M1) at (1/4,-0.4); 
    \coordinate (M2) at (1/2,0); 
    \coordinate (M3) at (3/4,-0.4); 
    \draw[prop] (0.1,0.3) -- (M1); 
    \draw[prop] (0.5,0.3) -- (M2); 
    \draw[prop] (0.9,0.3) -- (M3); 
    \draw[prop] (M1) -- (M2) -- (M3);
    \draw[prop] (M1) -- (M3);
    \draw[reheatContour, line width=1.2pt] (-0.3,0.3) -- (1.3,0.3); 
    \end{tikzpicture}+\begin{tikzpicture}[baseline={([yshift=-.6ex]current bounding box.center)}, line cap=round] 
    \useasboundingbox (-0.3,-0.8) rectangle (1.3,0.5); 
    \coordinate (M) at (1/2,-0.25);
    \coordinate (N1) at ($(0.1,0.3)!0.3!(M)$);
    \coordinate (N2) at ($(0.1,0.3)!0.7!(M)$);
    \draw[prop] (N1) to[bend left=45, looseness=1.7] (N2); 
    \draw[prop] (N1) to[bend right=45, looseness=1.7] (N2); 
    \draw[prop] (0.1,0.3) -- (N1); 
    \draw[prop] (N2) -- (M); 
    \draw[prop] (0.5,0.3) -- (M); 
    \draw[prop] (0.9,0.3) -- (M); 
    \draw[reheatContour, line width=1.2pt] (-0.3,0.3) -- (1.3,0.3); 
    \end{tikzpicture}~,\\
    &\psi_4^{(0)}=\begin{tikzpicture}[baseline={([yshift=-.6ex]current bounding box.center)}, line cap=round] 
    \useasboundingbox (-0.3,-0.8) rectangle (1.3,0.5); 
    \coordinate (M1) at (1/4,-0.25); 
    \coordinate (M2) at (3/4,-0.25); 
    \draw[prop] (0.1,0.3) -- (M1); 
    \draw[prop] (0.4,0.3) -- (M1); 
    \draw[prop] (0.6,0.3) -- (M2); 
    \draw[prop] (0.9,0.3) -- (M2); 
    \draw[prop] (M1) -- (M2); 
    \draw[reheatContour, line width=1.2pt] (-0.3,0.3) -- (1.3,0.3); 
    \end{tikzpicture}~,
    \qquad\psi_5^{(0)}=\begin{tikzpicture}[baseline={([yshift=-.6ex]current bounding box.center)}, line cap=round] 
    \useasboundingbox (-0.3,-0.8) rectangle (1.3,0.5); 
    \coordinate (M1) at (1/4,-0.25); 
    \coordinate (M2) at (1/2,-0.25); 
    \coordinate (M3) at (3/4,-0.25); 
    \draw[prop] (0.1,0.3) -- (M1); 
    \draw[prop] (0.4,0.3) -- (M1); 
    \draw[prop] (0.5,0.3) -- (M2); 
    \draw[prop] (0.6,0.3) -- (M3); 
    \draw[prop] (0.9,0.3) -- (M3); 
    \draw[prop] (M1) -- (M2)--(M3); 
    \draw[reheatContour, line width=1.2pt] (-0.3,0.3) -- (1.3,0.3); 
    \end{tikzpicture}~.
\end{align}
At this point one can choose whether or not to renormalise the wavefunction coefficients $\widehat\psi_n^{(\ell)}=\psi^{(\ell)}_n+\psi_n^{\rm ct}$, as we discuss soon in Section~\ref{sec:renorm-perspective}. 

After taking the modulus $\abs{\Psi}^2$ to obtain the probability density in \eqref{eq:field-restricted-Born}, the wavefunction coefficients become the kernels $\rho_n$ with which one constructs boundary diagrams according to the perturbative Born rule \eqref{eq:perturbative-Born}. To find out which Born diagrams to keep, we carry out another layer of perturbative counting. An $L$-loop Born diagram made of $V$ wavefunction vertices $v=1,\ldots, V$ (each with $n_v$ and $\ell_v$) adding up to $\ell=\sum_v \ell_v$ scales as, summing over \eqref{eq:wavefunction-counting},
\begin{equation}
    \label{eq:Born-power-counting}
    B_n^{[L](\ell)}\sim g^{\sum_{v\in V}(n_v+2(\ell_v-1))}\sim g^{n+2(L-1)+2\ell}
\end{equation}
where we used $\sum n_v=n+2I$ and $V-I=1-L$. We see that a Born diagram scales as `expected' of an $L$-loop diagram in a cubic theory but each vertex $v$ itself can be higher order in the coupling $g$ if one increases the nested bulk wavefunction loop order $\ell_v$. For example, if one only uses tree-level wavefunctions ($\ell_v=0$) then $B_n^{[L](0)}\sim g^{n+2(L-1)}$. Notice that to compute an $n$-point function at $L$ Born loops, one needs the wavefunction coefficients up to $n+2L$ points $\psi_{n+2L}^{(0)}$. In practice, however, many terms could vanish due to special interactions (such as when there is a $Z_2$ symmetry $\phi\to -\phi$, all odd $\rho_{2m+1}^{(\ell_v)}$ vertices vanish). We can now use \eqref{eq:Born-power-counting} to draw all Born diagrams up to and including $\mathcal{O}(g^3)$:
\begin{subequations}
\label{BornExamples}
    \begin{align}
    B_2^{[0]}(k)&=\begin{tikzpicture}[baseline={([yshift=-.6ex]current bounding box.center)}, line cap=round]
            \drawcorr;
            \draw[thick] (0,0) -- (1,0);
        \end{tikzpicture}+
        \begin{tikzpicture}[baseline={([yshift=-.6ex]current bounding box.center)}, line cap=round]
            \drawcorr;
            \draw[prop] (0,0) -- (1,0);
            \node[vertex] (M) at (0.5,0) {};
            \node[loopvertex] at (M) {};
        \end{tikzpicture}=\frac{1}{-\rho_2^{(0)}(k)}+\frac{\rho_2^{(1)}(k)}{\left(-\rho_2^{(0)}(k)\right)^2}~,\\ 
    \nonumber B_2^{[1]}(k)&=\begin{tikzpicture}[baseline={([yshift=-.6ex]current bounding box.center)}, line cap=round]
            \drawcorr;
            \draw[prop] (0,0) -- (1,0);
            \node[vertex] (M) at (0.5,0) {};
            \draw[prop] (M) to[out=40, in=140, loop, looseness=30] (M);
        \end{tikzpicture}
        +
        \begin{tikzpicture}[baseline={([yshift=-.6ex]current bounding box.center)}, line cap=round]
            \drawcorr;
            \node[vertex] (M1) at (1/4, 0) {};
            \node[vertex] (M2) at (3/4, 0) {};
            \draw[prop] (0,0)  -- (M1);
            \draw[prop] (M2)   -- (1,0);
            \draw[prop] (M1) to[out=60,  in=120,  looseness=1.0] (M2);
            \draw[prop] (M1) to[out=-60, in=-120, looseness=1.0] (M2);
        \end{tikzpicture}=\frac{1}{2\left(-\rho_2^{(0)}(k)\right)^2}\left[\int_{\mathbf{q}}\frac{\rho_4^{(0)}(\mathbf{k},\mathbf{q},-\mathbf{q},-\mathbf{k})}{-\rho_2^{(0)}(q)}\right.\\
        &\qquad\qquad \left.+\int_{\mathbf{q}}\frac{\rho_3^{(0)}(\mathbf{k},\mathbf{q},-\mathbf{k}-\mathbf{q})\rho_3^{(0)}(\mathbf{k}+\mathbf{q},-\mathbf{q},-\mathbf{k})}{\left(-\rho_2^{(0)}(q)\right)\left(-\rho_2^{(0)}(\abs{\mathbf{k}+\mathbf{q}})\right)}\right]~,\\
    \nonumber B_3^{[0]}(\mathbf{k}_i)&=\begin{tikzpicture}[baseline={([yshift=-.6ex]current bounding box.center)}, line cap=round]
            \drawcorr; 
            \coordinate (T1) at (0,0);
            \coordinate (T2) at (1.0,0.5);
            \coordinate (T3) at (1.0,-0.5);
            \coordinate (C) at (0.6,0);
            \draw[prop] (T1) -- (C);
            \draw[prop] (T2) -- (C);
            \draw[prop] (T3) -- (C);
            \node[vertex] (M) at (C){};
        \end{tikzpicture}
        +
        \begin{tikzpicture}[baseline={([yshift=-.6ex]current bounding box.center)}, line cap=round]
            \drawcorr; 
            \coordinate (T1) at (0,0);
            \coordinate (T2) at (1.0,0.5);
            \coordinate (T3) at (1.0,-0.5);
            \coordinate (C) at (0.6,0);
            \draw[prop] (T1) -- (C);
            \draw[prop] (T2) -- (C);
            \draw[prop] (T3) -- (C);
            \node[vertex] (M) at (C){};
            \node[loopvertex] (M) at (C){};
        \end{tikzpicture}+\left[\ 
        \begin{tikzpicture}[baseline={([yshift=-.6ex]current bounding box.center)}, line cap=round]
            \drawcorr; 
            \coordinate (T1) at (0,0);
            \coordinate (T2) at (1.0,0.5);
            \coordinate (T3) at (1.0,-0.5);
            \coordinate (C) at (0.6,0);
            \coordinate (rho2) at (0.3,0);
            \draw[prop] (T1) -- (C);
            \draw[prop] (T2) -- (C);
            \draw[prop] (T3) -- (C);
            \node[vertex] (M) at (C){};
            \node[vertex] at (rho2){};
            \node[loopvertex] at (rho2){};
        \end{tikzpicture}
        +(1\leftrightarrow2)+(1\leftrightarrow3)\right]\\
        \nonumber &=\frac{1}{(-1)^3\rho_2^{(0)}(k_1)\rho_2^{(0)}(k_2)\rho_2^{(0)}(k_3)}\Bigg[\rho_3^{(0)}(\mathbf{k}_1,\mathbf{k}_2,\mathbf{k}_3)+\rho_3^{(1)}(\mathbf{k}_1,\mathbf{k}_2,\mathbf{k}_3)\\
        &\qquad\qquad \left.+\rho_3^{(0)}(\vk_1,\vk_2,\vk_3)\sum_{a=1}^3\frac{\rho_2^{(1)}(k_a)}{-\rho_2^{(0)}(k_a)}\right]~,\\
    B_3^{[1]}(\mathbf{k}_i)&=
        \begin{tikzpicture}[baseline={([yshift=-.6ex]current bounding box.center)}, line cap=round]
            \drawcorr; 
            \coordinate (T1) at (0,0);
            \coordinate (T2) at (1.0,0.5);
            \coordinate (T3) at (1.0,-0.5);
            \coordinate (T1half) at (0.3,0);
            \coordinate (T2half) at (0.8,0.25);
            \coordinate (T3half) at (0.8,-0.25);
            \draw[prop] (T1) -- (T1half);
            \draw[prop] (T2) -- (T2half);
            \draw[prop] (T3) -- (T3half);
            \draw[prop] (T1half) -- (T2half) -- (T3half) -- (T1half);
            \node[vertex] at (T1half){};
            \node[vertex] at (T2half){};
            \node[vertex] at (T3half){};
        \end{tikzpicture}
        +
        \begin{tikzpicture}[baseline={([yshift=-.6ex]current bounding box.center)}, line cap=round]
            \drawcorr; 
            \coordinate (T1) at (0,0);
            \coordinate (T2) at (1.0,0.5);
            \coordinate (T3) at (1.0,-0.5);
            \coordinate (C) at (0.6,0);
            \draw[prop] (T1) -- (C);
            \draw[prop] (T2) -- (C);
            \draw[prop] (T3) -- (C);
            \node[vertex] (M) at (C){};
            \draw[prop] (M) edge[out=80, in=170, loop, looseness=30] (M);
        \end{tikzpicture}+\left[\ 
        \begin{tikzpicture}[baseline={([yshift=-.6ex]current bounding box.center)}, line cap=round]
            \drawcorr; 
            \coordinate (T1) at (0,0);
            \coordinate (T2) at (1.0,0.5);
            \coordinate (T3) at (1.0,-0.5);
            \coordinate (T1a) at (0.15,0);
            \coordinate (T1b) at (0.45,0);
            \coordinate (C) at (0.6,0);
            \draw[prop] (T1) -- (T1a);
            \draw[prop] (T1b) -- (C);
            \draw[prop] (T2) -- (C);
            \draw[prop] (T3) -- (C);
            \node[vertex] (M) at (C){};
            \node[vertex] (M1) at (T1a){};
            \node[vertex] (M2) at (T1b){};
            \draw[prop] (M1) to[out=60,  in=120,  looseness=1.0] (M2);
            \draw[prop] (M1) to[out=-60, in=-120, looseness=1.0] (M2);
        \end{tikzpicture}
        +
        \begin{tikzpicture}[baseline={([yshift=-.6ex]current bounding box.center)}, line cap=round]
            \drawcorr; 
            \coordinate (T1) at (0,0);
            \coordinate (T2) at (1.0,0.5);
            \coordinate (T3) at (1.0,-0.5);
            \coordinate (C) at (0.6,0);
            \coordinate (rho3) at (0.3,0);
            \draw[prop] (T1) -- (C);
            \draw[prop] (T2) -- (C);
            \draw[prop] (T3) -- (C);
            \node[vertex] (M) at (C){};
            \node[vertex] (M2) at (rho3){};
            \draw[prop] (M2) edge[out=40, in=140, loop, looseness=20] (M2);
        \end{tikzpicture}
        +
        \begin{tikzpicture}[baseline={([yshift=-.6ex]current bounding box.center)}, line cap=round]
            \drawcorr; 
            \coordinate (T1) at (0,0);
            \coordinate (T2) at (1.0,0.5);
            \coordinate (T3) at (1.0,-0.5);
            \coordinate (T1a) at (0.15,0);
            \coordinate (C) at (0.6,0);
            \draw[prop] (T1) -- (T1a);
            \draw[prop] (T2) -- (C);
            \draw[prop] (T3) -- (C);
            \node[vertex] (M) at (C){};
            \node[vertex] (M1) at (T1a){};
            \draw[prop] (M1) to[out=60,  in=120,  looseness=1.0] (M);
            \draw[prop] (M1) to[out=-60, in=-120, looseness=1.0] (M);
        \end{tikzpicture}
        +\mathrm{perms}\right]~,\\
    B_4^{[0]}(\mathbf{k}_i)&=\begin{tikzpicture}[baseline={([yshift=-.6ex]current bounding box.center)}, line cap=round]
            \drawcorr; 
            \coordinate (L1) at (0,0.5);
            \coordinate (L2) at (0,-0.5);
            \coordinate (R1) at (1.0,0.5);
            \coordinate (R2) at (1.0,-0.5);
            \coordinate (C) at (0.5,0);
            \draw[prop] (R1) -- (C) -- (L2);
            \draw[prop] (L1) -- (C) -- (R2);
            \node[vertex] at (C) {};
        \end{tikzpicture}+\left[\ \begin{tikzpicture}[baseline={([yshift=-.6ex]current bounding box.center)}, line cap=round]
            \drawcorr; 
            \coordinate (L1) at (0,0.5);
            \coordinate (L2) at (0,-0.5);
            \coordinate (R1) at (1.0,0.5);
            \coordinate (R2) at (1.0,-0.5);
            \coordinate (C1) at (0.25,0);
            \coordinate (C2) at (0.75,0);
            \draw[prop] (L1) -- (C1) -- (L2);
            \draw[prop] (R1) -- (C2) -- (R2);
            \draw[prop] (C1) -- (C2);
            \node[vertex] at (C1) {};
            \node[vertex] at (C2) {};
        \end{tikzpicture}
        + (s\leftrightarrow t) + (s\leftrightarrow u)\right]~,\\
        B_5^{[0]}(\mathbf{k}_i)&=\begin{tikzpicture}[baseline={([yshift=-.6ex]current bounding box.center)}, line cap=round]
            \drawcorr; 
            \coordinate (C) at (0.5,0);
            \foreach \a in {90,162,234,306,378}
                \draw[prop] (C) -- ++(\a:0.6);
            \node[vertex] at (C) {};
        \end{tikzpicture}+\left[\ 
\begin{tikzpicture}[baseline={([yshift=-.6ex]current bounding box.center)}, line cap=round]
    \drawcorr; 
    \coordinate (VL) at (0.3,0);
    \coordinate (VR) at (0.7,0);
    \draw[prop] (VL) -- (0,0.45);
    \draw[prop] (VL) -- (-0.03,0);
    \draw[prop] (VL) -- (0,-0.45);
    \draw[prop] (VR) -- (1.0,0.45);
    \draw[prop] (VR) -- (1.0,-0.45);
    \draw[prop] (VL) -- (VR);
    \foreach \p in {VL,VR} \node[vertex] at (\p){};
\end{tikzpicture}+\begin{tikzpicture}[baseline={([yshift=-.6ex]current bounding box.center)}, line cap=round]
            \drawcorr; 
            \coordinate (V1) at (0.2,0);
            \coordinate (V2) at (0.5,0);
            \coordinate (V3) at (0.8,0);
            \draw[prop] (V1) -- (0,0.4);
            \draw[prop] (V1) -- (0,-0.4);
            \draw[prop] (V2) -- (0.5,0.5);
            \draw[prop] (V3) -- (1.0,0.4);
            \draw[prop] (V3) -- (1.0,-0.4);
            \draw[prop] (V1) -- (V2) -- (V3);
            \foreach \p in {V1,V2,V3} \node[vertex] at (\p){};
        \end{tikzpicture}+\mathrm{perms}\right]
\end{align}
\end{subequations}
where we have applied the boundary Feynman rules: solid lines denote the free propagator $1/(-\rho_2^{(0)})$, dot vertices denote the probability kernels $\rho_n^{(0)}$ while a circled dot means the one-loop vertex $ \rho_n^{(1)}$. (We consider explicit examples with $\ell=0,1$, and suggest the use of $\ell$ circles for $\rho_n^{(\ell)}$ or simply writing $\ell$ next to the first circle.) Symmetry factors are the same as usual, e.g. $1/2$ for each Born bubble. Note that we have not included tadpole diagrams like
\begin{gather*}
    \begin{tikzpicture}[baseline={([yshift=-.6ex]current bounding box.center)}, line cap=round]
            \drawcorr; 
            \coordinate (T1) at (0,0);
            \coordinate (T2) at (1.0,0.5);
            \coordinate (T3) at (1.0,-0.5);
            \coordinate (C) at (0.6,0);
            \coordinate (rho3) at (0.3,0);
            \coordinate (rho3above) at (0.3,0.25);
            \draw[prop] (T1) -- (C);
            \draw[prop] (T2) -- (C);
            \draw[prop] (T3) -- (C);
            \node[vertex] (M) at (C){};
            \node[vertex] at (rho3){};
            \node[vertex] (M2) at (rho3above){};
            \draw[prop] (rho3) -- (rho3above);
            \draw[prop] (M2) edge[out=40, in=140, loop, looseness=20] (M2);
        \end{tikzpicture}~,\qquad
        \begin{tikzpicture}[baseline={([yshift=-.6ex]current bounding box.center)}, line cap=round]
            \drawcorr;
            \draw[prop] (0,0) -- (1,0);
            \node[vertex] (M1) at (0.5,0) {};
            \node[vertex] (M2) at (0.5,0.25) {};
            \draw[prop] (M1) -- (M2);
            \draw[prop] (M2) edge[out=40, in=140, loop, looseness=20] (M2);
        \end{tikzpicture}~,\qquad 
        \begin{tikzpicture}[baseline={([yshift=-.6ex]current bounding box.center)}, line cap=round]
            \drawcorr; 
            \coordinate (T1) at (0,0);
            \coordinate (T2) at (1.0,0.5);
            \coordinate (T3) at (1.0,-0.5);
            \coordinate (C) at (0.6,0);
            \draw[prop] (T1) -- (C);
            \draw[prop] (T2) -- (C);
            \draw[prop] (T3) -- (C);
            \node[vertex] (M) at (C){};
            \node[vertex] (Mup) at (0.5,0.25){};
            \draw[prop] (C) -- (0.5,0.25);
            \draw[prop] (Mup) edge[out=40, in=140, loop, looseness=20] (Mup);
        \end{tikzpicture}~,\ldots~.
\end{gather*}
In addition, we are primarily interested in the UV divergences and renormalisation of Born loops and therefore further exclude one-particle-reducible loop Born diagrams like
\begin{equation}
    \label{eq:1PR-examples}
    \begin{tikzpicture}[baseline={([yshift=-.6ex]current bounding box.center)}, line cap=round]
            \drawcorr; 
            \coordinate (T1) at (0,0);
            \coordinate (T2) at (1.0,0.5);
            \coordinate (T3) at (1.0,-0.5);
            \coordinate (T1a) at (0.15,0);
            \coordinate (T1b) at (0.45,0);
            \coordinate (C) at (0.6,0);
            \draw[prop] (T1) -- (T1a);
            \draw[prop] (T1b) -- (C);
            \draw[prop] (T2) -- (C);
            \draw[prop] (T3) -- (C);
            \node[vertex] (M) at (C){};
            \node[vertex] (M1) at (T1a){};
            \node[vertex] (M2) at (T1b){};
            \draw[prop] (M1) to[out=60,  in=120,  looseness=1.0] (M2);
            \draw[prop] (M1) to[out=-60, in=-120, looseness=1.0] (M2);
        \end{tikzpicture}~,\qquad 
        \begin{tikzpicture}[baseline={([yshift=-.6ex]current bounding box.center)}, line cap=round]
            \drawcorr; 
            \coordinate (T1) at (0,0);
            \coordinate (T2) at (1.0,0.5);
            \coordinate (T3) at (1.0,-0.5);
            \coordinate (C) at (0.6,0);
            \coordinate (rho3) at (0.3,0);
            \draw[prop] (T1) -- (C);
            \draw[prop] (T2) -- (C);
            \draw[prop] (T3) -- (C);
            \node[vertex] (M) at (C){};
            \node[vertex] (M2) at (rho3){};
            \draw[prop] (M2) edge[out=40, in=140, loop, looseness=20] (M2);
        \end{tikzpicture}~,\qquad \begin{tikzpicture}[baseline={([yshift=-.6ex]current bounding box.center)}, line cap=round]
            \drawcorr; 
            \coordinate (L1) at (0,0.5);
            \coordinate (L2) at (0,-0.5);
            \coordinate (R1) at (1.0,0.5);
            \coordinate (R2) at (1.0,-0.5);
            \coordinate (C) at (0.5,0);
            \coordinate (rho) at (0.75,0.25); 
            \draw[prop] (R1) -- (C) -- (L2);
            \draw[prop] (L1) -- (C) -- (R2);
            \node[vertex] at (C) {};
            \node[vertex] (M2) at (rho) {};
            \draw[prop] (M2) edge[out=-95, in=5, loop, looseness=20] (M2);
        \end{tikzpicture}~,\qquad \begin{tikzpicture}[baseline={([yshift=-.6ex]current bounding box.center)}, line cap=round]
            \drawcorr; 
            \coordinate (L1) at (0,0.5);
            \coordinate (L2) at (0,-0.5);
            \coordinate (R1) at (1.0,0.5);
            \coordinate (R2) at (1.0,-0.5);
            \coordinate (C1) at (0.25,0);
            \coordinate (C2) at (0.75,0);
            \coordinate (Ba) at (0.37,0);     
            \coordinate (Bb) at (0.63,0);
            \coordinate (rho) at (0.125,-0.25); 
            \draw[prop] (L1) -- (C1) -- (L2);
            \draw[prop] (R1) -- (C2) -- (R2);
            \draw[prop] (C1) -- (Ba);
            \draw[prop] (Bb) -- (C2);
            \node[vertex] at (C1) {};
            \node[vertex] at (C2) {};
            \node[vertex] (M1) at (Ba) {};
            \node[vertex] (M2) at (Bb) {};
            \draw[prop] (M1) to[out=60,  in=120,  looseness=1.0] (M2);
            \draw[prop] (M1) to[out=-60, in=-120, looseness=1.0] (M2);
            \node[vertex] (M3) at (rho) {};
            \draw[prop] (M3) edge[out=-77, in=23, loop, looseness=20] (M3);
        \end{tikzpicture}~,\ldots~ .
\end{equation}
Divergences of subdiagrams should be accounted for from lower-point renormalisation.

\paragraph{Relationship with Schwinger--Keldysh loops.} The wavefunction approach is equivalent to the in-in/Schwinger--Keldysh formalism~\cite{Schwinger:1960qe,Keldysh:1964ud,Chen:2017ryl} at the level of the final correlators, as illustrated by the undoing of the Born rule,
\begin{subequations}
    \begin{align}
        \int \mathcal{D}\varphi \, \Psi^*[\varphi;\eta_0] \,\mathcal{O}(\varphi)\, \Psi[\varphi;\eta_0]=\langle 0|\bar{\rm T}\left[e^{i\int_{-\infty^-}^{\eta_0} \d\eta' \hat H_{\rm int}(\eta')}\right]\mathcal{O}(\hat\varphi){\rm T}\left[e^{-i\int_{-\infty^+}^{\eta_0} \d\eta \hat H_{\rm int}(\eta)}\right]|0\rangle~,
    \end{align}
\end{subequations}
where the time integration contour runs from $-\infty^+$ to the observation time $\eta_0$ in $\Psi$ (the $+$ branch) and back to $-\infty^-$ in $\Psi^*$ (the $-$ branch). Consequently, wavefunction and Born loops in the wavefunction formalism are just rearrangements of time-ordered and mixed-time-ordered loops in the Schwinger--Keldysh (SK) formalism. In particular, a wavefunction loop contains at least one fully time-ordered SK diagram with all vertices descending from the time-ordered contour, as well as a combination of mixed-time-ordered diagrams. A Born loop only maps to mixed-time-ordered diagrams with at least one vertex descending from the anti-time ordered contour (see~\cite{Palma:2026qgn} for a systematic mapping rule between the two):
\begin{subequations}
    \label{CLQLVsSKLoops}
\begin{align}
    \text{Wavefunction loop }&=\text{ (All $+$ loop)}+\sum \text{ (Mixed $\pm$ loops)}~,\\
    \text{Born loop }&=~ \sum{}' \text{ (Mixed $\pm$ loops)}~,
\end{align}
\end{subequations}
while the conjugates of the wavefunction loops (e.g. the All$-$ loops) appear in $\Psi^*$. In the $r/a$ Keldysh basis which is more usually associated with ``quantum/classical'' the split is not as clean~\cite{Kamenev_2011}. We discuss this further in the outlook. We can also compare with the perturbative counting above. Returning to the $g\phi^3$ example, an $L^{\rm SK}$-loop connected Schwinger--Keldysh correlator scales as
\begin{equation}
    B_n^{L^{\rm SK}}\sim g^{n+2(L^{\rm SK}-1)}~.
\end{equation}
where we used $V^{\rm SK}-I^{\rm SK}=1-L^{\rm SK}$ and $3V^{\rm SK}=2I^{\rm SK}+n$. This means that in perturbation theory the Schwinger--Keldysh organisation of diagrams corresponds to the wavefunction organisation
\begin{equation}
    \label{eq:SK-to-WF-counting}
    B_n^{L^{\rm SK}}=\sum_{L+\ell=L^{\rm SK}}B_n^{[L](\ell)}~.
\end{equation}
A Born diagram with only tree wavefunctions ($\ell_v=0$) then has as many Born loops as Schwinger--Keldysh loops. Meanwhile, if one is interested in a perturbative order up to $g^{n+2(L^{\rm SK}-1)}$ but with no Born loops (i.e. a tree Born diagram), then $L=0$ and all the loop orders are hidden in the wavefunction vertices with the most straightforward contribution being $B_n^{L^{\rm SK}}\supset \rho_n^{(L^{\rm SK})}/(-\rho_2^{(0)})^n$. Conversely, many combinations of $L$ and $\{\ell_v\}$ contribute to the same order as $L^{\rm SK}$. 

\paragraph{Counting $\hbar$'s.}
One can also count factors of $\hbar$ which appear in the Born loop diagrammatics. (This discussion builds on that of~\cite{Cespedes:2023aal} which focused on the $\hbar$'s in $\psi_n^{(\ell)}$.) For the wavefunction loops, we focus on the wavefunctional as the usual quantum path integral
\begin{equation}
    \Psi[\varphi]=\int_{\rm BD}^\varphi \mathcal{D}\phi\ e^{\frac{i}{\hbar}S[\phi]}
\end{equation}
with vertices therefore contributing $\hbar^{-1}$ and the bulk-to-bulk propagator contributing $G_k(\eta_1,\eta_2)\sim \hbar^{+1}$. For the wavefunction coefficients $\psi_n^{(\ell)}$, which are by definition connected, we therefore count $\hbar^{I-V}=\hbar^{\ell-1}$ as usual. We see that wavefunction loops each carry an additional factor $\hbar$, whereas $\psi_n^{(0)}\sim \hbar^{-1}$ which is expected since these are associated with the (semi-)classical saddle of $\Psi\sim e^{iS/\hbar}$. Moving onto connected Born diagrams, the generating functional is just $\abs{\Psi}^2$ which has no explicit factors of $\hbar$. We calculate $B_n^{[L](\ell)}$ for which we need $V$ vertices made up of $\rho_{n_v}^{(\ell_v)}\sim\hbar^{\ell_v-1}$ (where $\sum_v\ell_v=\ell$) and $I$ internal lines $(-\rho_2^{(0)}(q))^{-1}\sim \hbar^{+1}$ plus another $n$ external lines so that we find
\begin{equation}
 B_n^{[L](\ell)}\sim \hbar^{n+I+(\ell-V)}\sim\hbar^{n+L+\ell-1}~.
\end{equation}
This means that Born loops (even the leading ones $B_n^{[L](0)}$) contribute just as many $\hbar$'s as wavefunction loops and can appear at the same order in perturbation theory, which makes sense if we recall they have the same origin of quantum fluctuations. In the outlook, we expand on some of our reservations about using the current name ``classical'' for these loops.

Of course, for a pure initial BD state with unitary time evolution and $\hbar$ appearing explicitly outside of the action, the reason why the curvature perturbations are observed with a variance of $k^3\langle \zeta_{\vk}\zeta_{-\vk}\rangle'/(2\pi^2)\sim 10^{-9}$ and not $\hbar$ is because $\langle \zeta_{\vk}\zeta_{-\vk}\rangle' =(H/\dot{\overline{\phi}})^2\langle \phi_{\vk}\phi_{-\vk}\rangle'=(H/\dot{\overline{\phi}})^2\hbar H^2/2k^3$ in spatially flat gauge where $\overline{\phi}$ is the inflaton background and we think of $\phi$ as the quantum fluctuations. So other parameters (or more specifically, the field velocity $\dot{\bar\phi}$) compete with $\hbar$. We keep these other parameters fixed in the sense that we assume they don't depend on $\hbar$ (see~\cite{Brodsky_2011} for an extensive discussion on $\hbar$ counting in QFT). Although by the end of inflation the superhorizon modes have long been `squeezed' by the expansion, their variance is $\propto \hbar$ so we assign the randomness and (therefore the loops) a quantum origin.

\subsection{Renormalisation perspective}
\label{sec:renorm-perspective}
As highlighted earlier, because the Born rule introduces divergences, one can either\footnote{We thank Enrico Pajer for inspiring discussions on this question.}
\begin{itemize}
    \item[(i)] reserve counterterms for the divergences which survive in the final expectation value, or
    \item[(ii)] choose to renormalise the intermediate wavefunctions at the cost of adding additional counterterms to cure Born loop divergences.
\end{itemize}
In the wavefunction formalism there is a certain freedom in this. Born loop divergences partially cancel with those in the $\psi_n^{(\ell)}$ and so Choice (i) seems `simpler' at surface level since it avoids unnecessarily adding-and-subtracting the same boundary counterterm.  Our perspective is that, if one insists on only renormalising the final correlator as in Choice (i), then it would be simpler to just use the in-in formalism. Conversely, we believe there is an actual advantage in splitting the loops into `wavefunction' and `Born', and separately renormalising them as in Choice (ii):
\begin{itemize}
    \item First, by conceptually separating evolution from measurement, the wavefunction coefficients occupy a middle ground of theoretical control, much as scattering amplitudes do relative to observable cross sections. The wavefunction coefficients have simple Hermitian analytic properties that follow from a fully time-ordered unitary evolution~\cite{Goodhew:2020hob,Melville:2021lst,Baumann:2021fxj,Salcedo:2022aal,Stefanyszyn:2023qov}. Some of these properties could be obscured by complex conjugation for individual Schwinger--Keldysh diagrams or the final correlators. For instance, wavefunction loops can induce imaginary parts~\cite{Lee:2023jby,Goodhew:2024eup} in renormalised $\widehat\psi_n^{(\ell)}$ which are universally tied to the renormalisation scale dependence of their real parts~\cite{Jain:2025maa,Farren:2026hao}. This implies an infinite set of consistency relations among correlators that are yet far from evident in the Schwinger--Keldysh approach~\cite{Farren:2026hao}.
    
    \item Second, the UV/IR scalings of wavefunction and Born loops can be drastically different. For instance in de Sitter space, thanks to the Dirichlet boundary condition, the bulk-to-bulk propagator of light fields admits a much softer behaviour than Feynman/Wightman propagators in the late-time limit, essentially making wavefunction loops IR-convergent~\cite{Huenupi:2024ztu,Palma:2026qgn} (see also Appendix \ref{app:soft-exchange} for details). Therefore, the splitting allows one to clearly isolate and resum IR divergences in the Born loops, thereby systematically recovering stochastic inflation~\cite{Cespedes:2023aal}. 
    
    \item In Section \ref{OriginSection}, we will demonstrate that this split also makes manifest the UV divergence structure and suggests a clear distinction between renormalising observables and renormalising the Lagrangian. One can therefore simultaneously preserve the interesting structure appearing in loop-level wavefunction coefficients with a simple boundary field redefinition needed to tie back to the desired expectation value.

    \item In fact this motivates the study of which theories are \emph{Born-finite} in the sense that they present no UV divergences in the Born rule. This feature presents obvious practical advantages since Choice (i) and (ii) then coincide, which supports the importance and utility of the wavefunction formalism in computing expectation values beyond tree level. Born-finiteness is far from the generic situation and is closely tied to adiabatic decoupling, as we will see in Section \ref{OriginSection}. Fortunately, in de Sitter where expectation values are celebrated cosmological correlators, we will find in Section \ref{sec:bounding-dS} that generic derivatively-coupled soft EFTs are mostly Born-finite such that one may not even \emph{need} to perform this field redefinition. In Section \ref{sec:EFT-example} we give an example.

    \item Last but not least, cosmological correlators are not the only physical quantities of theoretical interest. Studying the quantum-information-theoretic aspects of QFTs in curved spacetime also involves quantities such as the entanglement entropy, which is given by tracing over the cosmological wavefunctions. Although the direct observability of such quantities remains questionable, they give crucial insights on complex quantum many-body and QFT systems, providing information that would otherwise be difficult to access from the correlators alone (see e.g.~\cite{Pueyo:2024twm}). Finite wavefunction coefficients are also the natural choice from the perspective of holography since there they naturally correspond to boundary correlators~\cite{Araujo-Regado:2025elv}. Having a well-defined and renormalised cosmological wavefunction as an intermediate theoretical tool is thus important for further understanding the broader structure of QFTs in curved spacetimes.
\end{itemize}

To conclude, when renormalising a theory to obtain finite expectation values, we advocate for the adoption of Choice (ii) in the wavefunction formalism (where the whole point is to tease out features present in the time-evolved state) whereas Choice (i) seems more practical for in-in computations.

\section{Origin of UV-divergent Born loops}\label{OriginSection}

Having introduced the notion of Born loops, we now zoom in and study their behaviour in the UV. For simplicity, we first work with Minkowski spacetime in this section, and leave the de Sitter and FLRW discussions to Section \ref{dSBoundsSection} and Appendix \ref{FLRWBoundsSection}. More specifically, we shall study a toy model of a massless scalar field with a quartic interaction,
\begin{align}
    S=\int\d\eta\,\d^d \mathbf{x} \left[-\frac{1}{2}(\partial_\mu\phi)^2-\frac{\lambda}{4!}\left(\partial_\eta^N\phi\right)^4\right]~,\quad N=0,1,2,\ldots ~.\label{ToyModelLagrangian}
\end{align}
Note that with $N> (3-d)/4$, the interaction is irrelevant and must be understood in the EFT sense. Using the Bunch--Davies mode function $f_k(\eta)=e^{-i k\eta}/\sqrt{2k}$, the wavefunction propagators are
\begin{align}
  K(\eta,k)&=e^{ik(\eta-\eta_0)}~,\\
  G(\eta_1,\eta_2;k)&=\frac{1}{2k}
  \left[e^{-ik(\eta_1-\eta_2)}\theta(\eta_1-\eta_2)+e^{ik(\eta_1-\eta_2)}\theta(\eta_2-\eta_1)-e^{ik(\eta_1+\eta_2-2\eta_0)}\right]~,
  \label{eq:propagator}
\end{align}
with $\eta_0$ being the observation time. To keep things simple, in this section we will ignore the additional `seagull' vertices which come from Legendre transform of differentiated interactions like $\dot\phi^3$~\cite{Gerstein:1971fm,Chen:2017ryl,Abolhasani:2022twf}.

\subsection{Leading one-loop UV divergences}\label{UVdivsSubsection}
Here we will determine the UV behaviour of the leading one-loop Born diagrams $B_n^{[1](0)}$ for $n=2,4$ in the above toy model.
The first few tree-level wavefunction coefficients are given by
\begin{align}
	\psi_2^{(0)}&=\begin{tikzpicture}[baseline={([yshift=-.6ex]current bounding box.center)}, line cap=round] 
    \useasboundingbox (-0.3,-0.8) rectangle (1.3,0.5); 
    \coordinate (M) at (1/2,-0.25); 
    \draw[prop] (0.1,0.3) -- (M); 
    \draw[prop] (0.9,0.3) -- (M); 
    \draw[reheatContour, line width=1.2pt] (-0.3,0.3) -- (1.3,0.3); 
    \end{tikzpicture}=-k~,\\
	\psi_4^{(0)}&=\begin{tikzpicture}[baseline={([yshift=-.6ex]current bounding box.center)}, line cap=round] 
    \useasboundingbox (-0.3,-0.8) rectangle (1.3,0.5); 
    \coordinate (M) at (1/2,-0.25); 
    \draw[prop] (0.1,0.3) -- (M); 
    \draw[prop] (0.4,0.3) -- (M); 
    \draw[prop] (0.6,0.3) -- (M); 
    \draw[prop] (0.9,0.3) -- (M); 
    \draw[reheatContour, line width=1.2pt] (-0.3,0.3) -- (1.3,0.3); 
    \end{tikzpicture}=-\frac{\lambda}{k_T}(k_1\cdots k_4)^N~,\label{eq:psi4}\\
    \psi_6^{(0)}&=\begin{tikzpicture}[baseline={([yshift=-.6ex]current bounding box.center)}, line cap=round] 
    \useasboundingbox (-0.3,-0.8) rectangle (1.3,0.5); 
    \coordinate (M1) at (1/4,-0.25); 
    \coordinate (M2) at (3/4,-0.25); 
    \draw[prop] (0.1,0.3) -- (M1); 
    \draw[prop] (0.25,0.3) -- (M1); 
    \draw[prop] (0.4,0.3) -- (M1); 
    \draw[prop] (0.6,0.3) -- (M2); 
    \draw[prop] (0.75,0.3) -- (M2); 
    \draw[prop] (0.9,0.3) -- (M2); 
    \draw[prop] (M1) -- (M2); 
    \draw[reheatContour, line width=1.2pt] (-0.3,0.3) -- (1.3,0.3); 
    \end{tikzpicture}=\frac{\lambda^2}{k_T E_L E_R}(-k_1\cdots k_6 \tilde{k}_{123}^2)^N\left(1+\frac{k_T}{\tilde{k}_{123}}\sin^2 \frac{N\pi}{2}\right)+\text{9 perms.}~,
\end{align}
with $k_T\equiv k_1+\cdots+k_n$ denoting the total-energy variable and $E_L\equiv k_1+k_2+k_3+\tilde{k}_{123}$, $E_R\equiv k_4+k_5+k_6+\tilde{k}_{123}$ denoting the partial-energy variables. $\tilde{k}_{123}\equiv |\mathbf{k}_1+\mathbf{k}_2+\mathbf{k}_3|$ is the exchange momentum in the given permutation. All odd-point quantities vanish due to the $Z_2$ symmetry $\phi\to-\phi$ and time-translation invariance also implies that the finite-time wavefunction coefficients are independent of $\eta_0$. 

\paragraph{Two points.} The leading Born loop in perturbation theory is an $\mathcal{O}(\lambda)$ correction to the power spectrum due to $\rho_4^{(0)}$,
\begin{align}
    B_2^{[1](0)}=
    \begin{tikzpicture}[baseline={([yshift=-.6ex]current bounding box.center)}, line cap=round]
        \drawcorr;
        \draw[prop] (0,0) -- (1,0);
        \node[vertex] (M) at (0.5,0) {};
        \draw[prop] (M) to[out=40, in=140, loop, looseness=30] (M);
    \end{tikzpicture}
    &=\frac{1}{2\left(-\rho_2^{(0)}(k)\right)^2}\int_{\mathbf{q}}\frac{\rho_4^{(0)}(\mathbf{k},\mathbf{q},-\mathbf{q},-\mathbf{k})}{-\rho_2^{(0)}(q)}=-\frac{\lambda}{16k^{2}}\int\frac{\d^d \mathbf{q}}{(2\pi)^d}\frac{k^{2N}q^{2N}}{q(k+q)}~.\label{B21CLMink}
\end{align}
Therefore, this Born loop scales as $\Lambda^{d-2+2N}$ if the loop momentum is cut off at a large value $\Lambda$. For $d=3$ and $N=0$, i.e. the usual $\lambda\phi^4$ theory, this leads to a leading \emph{linear} divergence. By contrast, the wavefunction loop at the same order in $\lambda$ behaves as
\begin{align}
    \psi_2^{(1)}=\begin{tikzpicture}[baseline={([yshift=-.6ex]current bounding box.center)}, line cap=round] 
    \useasboundingbox (-0.3,-0.8) rectangle (1.3,0.5); 
    \node[inner sep=0pt] (M) at (1/2,-0.05) {}; 
    \draw[prop] (0.1,0.3) -- (M.center); 
    \draw[prop] (0.9,0.3) -- (M.center); 
    \draw[prop] (M) edge[out=-140, in=-40, loop, looseness=40,
                     shorten <=-0.6pt, shorten >=-0.6pt] (M);
    \draw[reheatContour, line width=1.2pt] (-0.3,0.3) -- (1.3,0.3); 
    \end{tikzpicture}&=\frac{\lambda}{8}\int\frac{\d^d \mathbf{q}}{(2\pi)^d}k^{2N}q^{2N}\left(\frac{(-1)^{N+1}}{k q}+\frac{1}{q(k+q)}\right)~,\label{psi21WL}
\end{align}
Here the first term in the parenthesis comes from the Feynman part of the bulk-to-bulk propagator and scales as $\Lambda^{d-1+2N}$. For $d=3$ and $N=0$, this is the usual quadratic divergence in a $\lambda\phi^4$ theory that renormalises the mass. The second term in the parenthesis comes from the factorised part of the bulk-to-bulk propagator and diverges as $\Lambda^{d-2+2N}$ (i.e. linearly for $d=3$ and $N=0$), the same way as the Born loop in $B_2^{[1](0)}$. In fact, the second term takes exactly the same form as the Born loop so that they precisely cancel in the final correlator (see the dictionary \eqref{eq:SK-to-WF-counting}),
\begin{align}
    B_2^{1^{\rm SK}}=
    B_2^{[0](1)}+B_2^{[1](0)}=
    \begin{tikzpicture}[baseline={([yshift=-.6ex]current bounding box.center)}, line cap=round]
        \drawcorr;
        \draw[prop] (0,0) -- (1,0);
        \node[vertex] (M) at (0.5,0) {};
        \node[loopvertex] at (M) {};
    \end{tikzpicture}
    +
    \begin{tikzpicture}[baseline={([yshift=-.6ex]current bounding box.center)}, line cap=round]
        \drawcorr;
        \draw[prop] (0,0) -- (1,0);
        \node[vertex] (M) at (0.5,0) {};
        \draw[prop] (M) to[out=40, in=140, loop, looseness=30] (M);
    \end{tikzpicture}
    =
    \frac{(-1)^{N+1}\lambda}{16k^{3-2N}}\int\frac{\d^d \mathbf{q}}{(2\pi)^d} q^{2N-1}~,
\end{align}
leaving only the Feynman part.

\paragraph{Four points.} The $n=4$ case involves two leading 1PI Born loops, namely
\begin{align}
    B_4^{[1](0)}=\begin{tikzpicture}[baseline={([yshift=-.6ex]current bounding box.center)}, line cap=round]
            \drawcorr
            \coordinate (L1) at (0,0.5);
            \coordinate (L2) at (0,-0.5);
            \coordinate (R1) at (1.0,0.5);
            \coordinate (R2) at (1.0,-0.5);
            \node[vertex] (M1) at (1/4, 0) {};
            \node[vertex] (M2) at (3/4, 0) {};
            \draw[prop] (L1)  -- (M1);
            \draw[prop] (L2)  -- (M1);
            \draw[prop] (M2)   -- (R1);
            \draw[prop] (M2)   -- (R2);
            \draw[prop] (M1) to[out=60,  in=120,  looseness=1.0] (M2);
            \draw[prop] (M1) to[out=-60, in=-120, looseness=1.0] (M2);
        \end{tikzpicture}+\begin{tikzpicture}[baseline={([yshift=-.6ex]current bounding box.center)}, line cap=round]
            \drawcorr; 
            \coordinate (L1) at (0,0.5);
            \coordinate (L2) at (0,-0.5);
            \coordinate (R1) at (1.0,0.5);
            \coordinate (R2) at (1.0,-0.5);
            \coordinate (C) at (0.5,0);
            \draw[prop] (R1) -- (C) -- (L2);
            \draw[prop] (L1) -- (C) -- (R2);
            \draw[prop] (C) to[out=50, in=130, loop, looseness=30, min distance=8mm] (C);
            \node[vertex] at (C) {};
        \end{tikzpicture}~.
\end{align}
The bubble diagram reads
\begin{align}
    \nonumber\begin{tikzpicture}[baseline={([yshift=-.6ex]current bounding box.center)}, line cap=round]
            \drawcorr
            \coordinate (L1) at (0,0.5);
            \coordinate (L2) at (0,-0.5);
            \coordinate (R1) at (1.0,0.5);
            \coordinate (R2) at (1.0,-0.5);
            \node[vertex] (M1) at (1/4, 0) {};
            \node[vertex] (M2) at (3/4, 0) {};
            \draw[prop] (L1)  -- (M1);
            \draw[prop] (L2)  -- (M1);
            \draw[prop] (M2)   -- (R1);
            \draw[prop] (M2)   -- (R2);
            \draw[prop] (M1) to[out=60,  in=120,  looseness=1.0] (M2);
            \draw[prop] (M1) to[out=-60, in=-120, looseness=1.0] (M2);
        \end{tikzpicture}&=\frac{1}{2\left(-\rho_2^{(0)}\right)^4}\int_{\mathbf{q}_1}\frac{\rho_4^{(0)}(\mathbf{k}_1,\mathbf{k}_2,\mathbf{q}_1,\mathbf{q}_2)\rho_4^{(0)}(-\mathbf{q}_1,-\mathbf{q}_2,\mathbf{k}_3,\mathbf{k}_4)}{\left(-\rho_2^{(0)}(q_1)\right)\left(-\rho_2^{(0)}(q_2)\right)}+\text{2 perms.}\\
    &=\frac{\lambda^2}{32}\left(k_1 k_2 k_3 k_4\right)^{N-1}\int\frac{\d^d \mathbf{q}_1}{(2\pi)^d}\frac{(q_1 q_2)^{2N-1}}{(k_{12}+q_+)(k_{34}+q_+)}+\text{2 perms.}~,\label{bubbleToyModel}
\end{align}
where $\vq_2=-\vq_1 -\vk_1-\vk_2$ in the $s$-channel, $k_{12}\equiv k_1+k_2$, $k_{34}\equiv k_3+k_4$ and $q_+\equiv q_1+q_2$. We have used a compressed notation $(-\rho_2^{(0)})^4$ for the external propagators. The leading UV divergence is therefore $\Lambda^{d-4+4N}$, which in $d=3$ and $N=0$ becomes convergent. The (1PI part\footnote{The one-particle-reducible (1PR) part of $\rho_6^{(0)}$ is to be treated separately together with the other explicit 1PR contributions with $\rho_4^{(0)}\rho_4^{(0)}$ and $\rho_4^{(0)}\rho_2^{(1)}$.} of the) octopus reads
\begin{align}
    \nonumber\begin{tikzpicture}[baseline={([yshift=-.6ex]current bounding box.center)}, line cap=round]
            \drawcorr; 
            \coordinate (L1) at (0,0.5);
            \coordinate (L2) at (0,-0.5);
            \coordinate (R1) at (1.0,0.5);
            \coordinate (R2) at (1.0,-0.5);
            \coordinate (C) at (0.5,0);
            \draw[prop] (R1) -- (C) -- (L2);
            \draw[prop] (L1) -- (C) -- (R2);
            \draw[prop] (C) to[out=50, in=130, loop, looseness=30, min distance=8mm] (C);
            \node[vertex] at (C) {};
        \end{tikzpicture}&=\frac{1}{2\left(-\rho_2^{(0)}\right)^4}\int_{\mathbf{q}_1}\frac{\rho_6^{(0)}(\mathbf{k}_1,\mathbf{k}_2,\mathbf{k}_3,\mathbf{k}_4,\mathbf{q}_1,-\mathbf{q}_1)}{\left(-\rho_2^{(0)}(q_1)\right)}\\
    \nonumber&=\frac{\lambda^2}{32}\left(k_1 k_2 k_3 k_4\right)^{N-1} \int\frac{\d^d \mathbf{q}_1}{(2\pi)^d} \frac{(q_1 q_2)^{2N-1}}{(k_{12}+q_+)(k_{34}+q_+)}\Bigg[-1+(-1)^{N}\frac{(k_T+q_+)(k_T+2q_+)}{(k_T+2q_1)(k_T+2q_2)}\Bigg]\\
    &\quad +\text{2 perms.}~.\label{octopusToyModel}
\end{align}
Adding these two contributions up yields a 1PI Born loop contribution
\begin{align}
    B_4^{[1](0)}=\frac{\lambda^2}{32}\left(k_1 k_2 k_3 k_4\right)^{N-1} \int\frac{\d^d \mathbf{q}_1}{(2\pi)^d} \frac{(-1)^{N}(q_1 q_2)^{2N-1}}{(k_{12}+q_+)(k_{34}+q_+)}\frac{(k_T+q_+)(k_T+2q_+)}{(k_T+2q_1)(k_T+2q_2)}+\text{2 perms.}~,\label{B41CLMink}
\end{align}
which again diverges as $\Lambda^{d-4+4N}$. In comparison, the wavefunction loop at the same order yields
\begin{align}
    \nonumber \psi_4^{(1)}&=\begin{tikzpicture}[baseline={([yshift=-.6ex]current bounding box.center)}, line cap=round] 
    \useasboundingbox (-0.3,-0.8) rectangle (1.3,0.5); 
    \coordinate (M1) at (1/4,-0.25); 
    \coordinate (M2) at (3/4,-0.25); 
    \draw[prop] (0.1,0.3) -- (M1); 
    \draw[prop] (0.4,0.3) -- (M1); 
    \draw[prop] (0.6,0.3) -- (M2); 
    \draw[prop] (0.9,0.3) -- (M2); 
    \draw[prop] (M1) to[out=-80, in=-100, looseness=1.0] (M2);
    \draw[prop] (M1) to[out=+80, in=+100, looseness=1.0] (M2);
    \draw[reheatContour, line width=1.2pt] (-0.3,0.3) -- (1.3,0.3); 
    \end{tikzpicture}\\
    \nonumber&= \frac{\lambda^2}{4}\left(k_1 k_2 k_3 k_4\right)^N \int\frac{\d^d \mathbf{q}_1}{(2\pi)^d} \frac{(q_1 q_2)^{2N-1}}{(k_{12}+q_+)(k_{34}+q_+)}\Bigg[\frac{q_+}{k_T}+1-(-1)^{N}\frac{(k_T+q_+)(k_T+2q_+)}{(k_T+2q_1)(k_T+2q_2)}\Bigg]\\
    &\quad +\text{2 perms.}~.\label{psi41WL}
\end{align}
Here the first term and half of the second term in the parenthesis come from the Feynman part of the bulk-to-bulk propagator and scale as $\Lambda^{d-3+4N}$, whereas the other terms come from the factorised parts as well as the mixture and scale as $\Lambda^{d-4+4N}$. When adding up the wavefunction and Born loops in the final four-point correlator, the last term of \eqref{psi41WL} exactly cancels the Born loop contribution, as observed in the two-point case above. This cancellation is rooted in the cosmological KLN theorem~\cite{Agui-Salcedo:2023wlq} and is a manifestation of the intermediate Dirichlet boundary condition at $\phi(\eta_0)=\varphi$ being integrated out in the Born rule, leading to a simpler kinematic structure in the correlators than in the wavefunction coefficients~\cite{Lee:2023jby,Arkani-Hamed:2025mce,Pimentel:2026kqc}. This partition is intrinsic to the wavefunction formalism (though see the recent reformulation~\cite{Zhu:2026xil} which avoids spurious poles by reorganising the Born rule). It simply provides a particular way to partition the contributions in the final correlators which may be redundant for kinematics but useful for other purposes (see discussions in Section \ref{sec:renorm-perspective}). In more general cases, the cancellation is incomplete (only the spurious singularities cancel) and Born loops do contribute non-trivially to the final result.

\paragraph{Summary.} We make the following observations from the toy example:
\begin{itemize}
    \item At finite time, Born loops can UV-diverge and the degree of divergence tends to grow with larger dimensionality and higher interaction derivatives.
    \item At one loop, the leading degree of divergence of Born loops seems always lower than that of wavefunction loops by one. This, however, does not mean that they are less important than those in the wavefunction loops, unless when they are genuinely finite by power-counting.
    \item Born loops partially cancel with wavefunction loops even before the momentum integrals.
\end{itemize}

\subsection{Turning off interactions at the endpoint}\label{AdiabaticDecouplingCaseStudySubsection}

\begin{figure}[htp]
    \centering
    \includegraphics[width=0.7\linewidth]{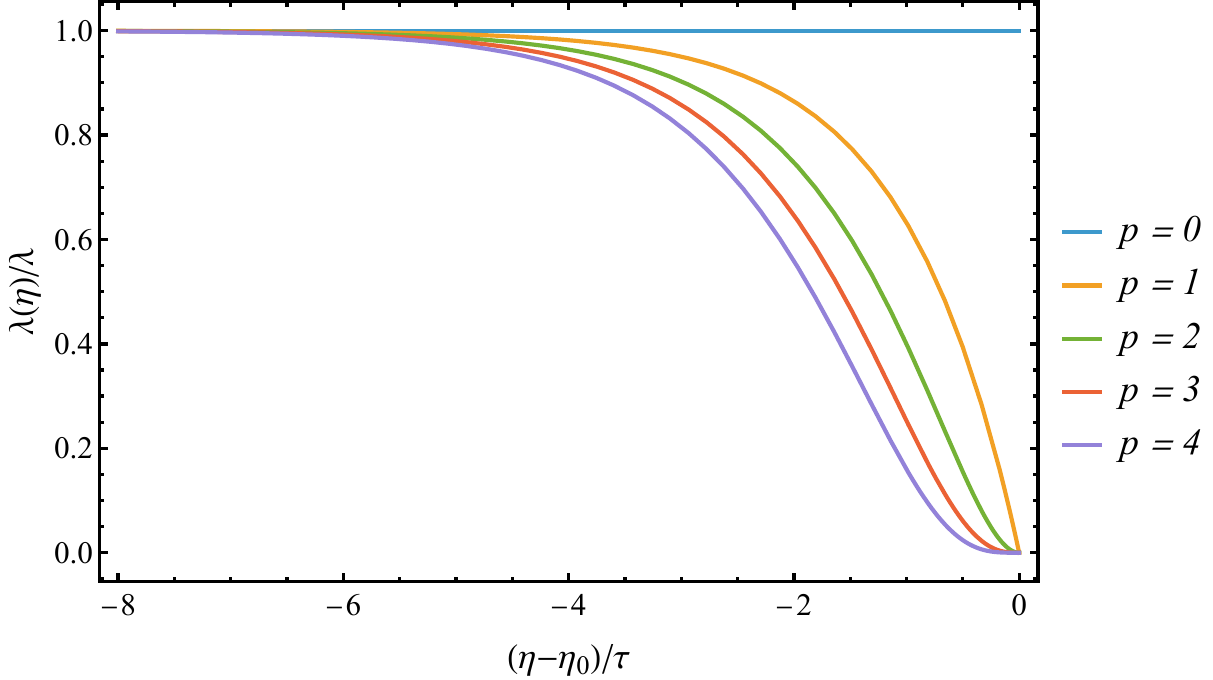}
    \caption{The window function switches off the coupling at the observation time $\eta_0$. Raising the power $p$ increases the differentiability of the coupling at $\eta_0$ and produces a smoother attenuation.}
    \label{windowFig}
\end{figure}

Since Born loops only involve boundary vertices and propagators, one naturally expects that their UV divergences should be cancelled by boundary counterterms. To fully locate their origin, we return to the toy model \eqref{ToyModelLagrangian} and consider turning off the interactions near the observation time $\eta_0$ through a smooth window function in the coupling (see Figure \ref{windowFig} for illustration),
\begin{align}
    \lambda(\eta)= \lambda\left[1-e^{-(\eta_0-\eta)/\tau}\right]^p\theta(\eta_0-\eta)~,
  \qquad \tau>0~,~p\in\mathbb{Z}_{\geq 0}~.
  \label{eq:smooth-window}
\end{align}
Away from the observation time $\eta_0$, the coupling approaches a constant, whereas near $\eta_0$, it decays as a power law i.e. $\lambda(\eta)\propto (\eta_0-\eta)^p$. 
The power $p$ is chosen to be indefinitely large (but finite for a fixed $N$) so that the interactions are turned off adiabatically, a case which we shall refer to as \emph{adiabatic decoupling}. Our strategy is simple: we will show Born loops turn out to converge for large enough $p$, from which we will infer their UV divergences to originate from interactions at the boundary. It is straightforward to evaluate the relevant wavefunction coefficients:
\begin{align}
	\psi_2^{(0)}&=\begin{tikzpicture}[baseline={([yshift=-.6ex]current bounding box.center)}, line cap=round] 
    \useasboundingbox (-0.3,-0.8) rectangle (1.3,0.5); 
    \coordinate (M) at (1/2,-0.25); 
    \draw[prop] (0.1,0.3) -- (M); 
    \draw[prop] (0.9,0.3) -- (M); 
    \draw[reheatContour, line width=1.2pt] (-0.3,0.3) -- (1.3,0.3); 
    \end{tikzpicture}=-k~,\\
	\psi_4^{(0)}&=\begin{tikzpicture}[baseline={([yshift=-.6ex]current bounding box.center)}, line cap=round] 
    \useasboundingbox (-0.3,-0.8) rectangle (1.3,0.5); 
    \coordinate (M) at (1/2,-0.25); 
    \draw[prop] (0.1,0.3) -- (M); 
    \draw[prop] (0.4,0.3) -- (M); 
    \draw[prop] (0.6,0.3) -- (M); 
    \draw[prop] (0.9,0.3) -- (M); 
    \draw[reheatContour, line width=1.2pt] (-0.3,0.3) -- (1.3,0.3); 
    \end{tikzpicture}=-\frac{\lambda}{k_T}(k_1\cdots k_4)^N\times \frac{p!}{\prod_{m=1}^p (m+ik_T\tau)}~,\label{eq:psi4New}\\
    \psi_6^{(0)}&=\begin{tikzpicture}[baseline={([yshift=-.6ex]current bounding box.center)}, line cap=round] 
    \useasboundingbox (-0.3,-0.8) rectangle (1.3,0.5); 
    \coordinate (M1) at (1/4,-0.25); 
    \coordinate (M2) at (3/4,-0.25); 
    \draw[prop] (0.1,0.3) -- (M1); 
    \draw[prop] (0.25,0.3) -- (M1); 
    \draw[prop] (0.4,0.3) -- (M1); 
    \draw[prop] (0.6,0.3) -- (M2); 
    \draw[prop] (0.75,0.3) -- (M2); 
    \draw[prop] (0.9,0.3) -- (M2); 
    \draw[prop] (M1) -- (M2); 
    \draw[reheatContour, line width=1.2pt] (-0.3,0.3) -- (1.3,0.3); 
    \end{tikzpicture}=-\lambda^2 (-k_1\cdots k_6 s^2)^N\sum_{m_1,m_2=0}^p (-1)^{m_{12}}\binom{p}{m_1} \binom{p}{m_2} \\
    &\qquad\qquad\qquad\qquad\qquad \times\frac{\tau^2}{s} \frac{i s\tau+\left(m_{12}+i k_T \tau\right)\sin^2 \frac{N\pi}{2}}{\left(m_{12}+i k_T \tau\right) \left(m_1+i E_L \tau\right) \left(m_2+i E_R\tau\right)}+\text{9 perms.}~,
\end{align}
where $m_{12}\equiv m_1+m_2$. We immediately see that, due to the power-law attenuation, the contact four-point wavefunction acquires a correction factor with more powers of the total energy $k_T$ in the denominator, making it parametrically \emph{softer} in the Born UV limit $k_T\to \infty$. While it is not obvious from the expression of $\psi_6^{(0)}$, straightforward inspection shows that its behaviour at $k_T,E_L,E_R,s\to \infty$ is also softened parametrically.

\paragraph{Two points.} The one-Born-loop contribution to the power spectrum is now softened by the same factor,
\begin{align}
    B_2^{[1](0)}=\begin{tikzpicture}[baseline={([yshift=-.6ex]current bounding box.center)}, line cap=round]
            \drawcorr;
            \draw[prop] (0,0) -- (1,0);
            \node[vertex] (M) at (0.5,0) {};
            \draw[prop] (M) to[out=40, in=140, loop, looseness=30] (M);
        \end{tikzpicture}&=-\frac{\lambda}{16k^{2}}\int\frac{\d^d \mathbf{q}}{(2\pi)^d}\frac{k^{2N}q^{2N}}{q(k+q)}\times \Re \frac{p!}{\prod_{m=1}^p [m+2i(k+q)\tau]}~,
\end{align}
which scales as $\Lambda^{d-2+2N-2 \lceil p/2\rceil}$ and becomes convergent for $p>2\lfloor d/2\rfloor-2+2N$.

\paragraph{Four points.} We encounter similar softening at four points when adiabatic decoupling is applied. The bubble diagram reads
\begin{align}
    \nonumber\begin{tikzpicture}[baseline={([yshift=-.6ex]current bounding box.center)}, line cap=round]
            \drawcorr
            \coordinate (L1) at (0,0.5);
            \coordinate (L2) at (0,-0.5);
            \coordinate (R1) at (1.0,0.5);
            \coordinate (R2) at (1.0,-0.5);
            \node[vertex] (M1) at (1/4, 0) {};
            \node[vertex] (M2) at (3/4, 0) {};
            \draw[prop] (L1)  -- (M1);
            \draw[prop] (L2)  -- (M1);
            \draw[prop] (M2)   -- (R1);
            \draw[prop] (M2)   -- (R2);
            \draw[prop] (M1) to[out=60,  in=120,  looseness=1.0] (M2);
            \draw[prop] (M1) to[out=-60, in=-120, looseness=1.0] (M2);
        \end{tikzpicture}&=\frac{\lambda^2}{32}\left(k_1 k_2 k_3 k_4\right)^{N-1}\int\frac{\d^d \mathbf{q}_1}{(2\pi)^d}\frac{(q_1 q_2)^{2N-1}}{(k_{12}+q_+)(k_{34}+q_+)}\\
    &\quad\times \Re \frac{p!}{\prod_{m=1}^p [m+i(k_{12}+q_+)\tau]} ~\Re\frac{p!}{\prod_{m=1}^p[m+i(k_{34}+q_+)\tau]} +\text{2 perms.}~,
\end{align}
which now scales as $\Lambda^{d-4+4N-4\lceil p/2\rceil}$ and is convergent for $p>2\lfloor d/4\rfloor-2+2N$. The 1PI part of the octopus diagram is
\begin{align}
    \nonumber\begin{tikzpicture}[baseline={([yshift=-.6ex]current bounding box.center)}, line cap=round]
            \drawcorr; 
            \coordinate (L1) at (0,0.5);
            \coordinate (L2) at (0,-0.5);
            \coordinate (R1) at (1.0,0.5);
            \coordinate (R2) at (1.0,-0.5);
            \coordinate (C) at (0.5,0);
            \draw[prop] (R1) -- (C) -- (L2);
            \draw[prop] (L1) -- (C) -- (R2);
            \draw[prop] (C) to[out=50, in=130, loop, looseness=30, min distance=8mm] (C);
            \node[vertex] at (C) {};
        \end{tikzpicture}&=\frac{\lambda^2}{32} (k_1 k_2 k_3 k_4)^{N-1} \sum_{m_1,m_2=0}^p (-1)^{m_{12}}\binom{p}{m_1} \binom{p}{m_2} \\
    \nonumber& \times\int\frac{\d^d \mathbf{q}_1}{(2\pi)^d} (q_1 q_2)^{2N-1} \Re\left\{\frac{-\tau^2}{ [m_1+i(k_{12}+q_+)\tau][m_2+i(k_{34}+q_+)\tau]}\right.\\
    &\left.\times\left(-1+(-1)^N\frac{[m_{12}+i(k_T+q_+)\tau][m_{12}+i(k_T+2q_+)\tau]}{[m_{12}+i(k_T+2q_1)\tau][m_{12}+i(k_T+2q_2)\tau]}\right)\right\}+\text{2 perms.}~.
\end{align}
The contribution corresponding to the $-1$ term in the last line above can be resummed to yield
\begin{align}
    \nonumber&-\frac{\lambda^2}{32}\left(k_1 k_2 k_3 k_4\right)^{N-1}\int\frac{\d^d \mathbf{q}_1}{(2\pi)^d}\frac{(q_1 q_2)^{2N-1}}{(k_{12}+q_+)(k_{34}+q_+)}\\
    &\quad\times \Re \frac{(p!)^2}{\prod_{m=1}^p [m+i(k_{12}+q_+)\tau][m+i(k_{34}+q_+)\tau]} +\text{2 perms.}~.
\end{align}
In the case without decoupling i.e. $p=0$, this contribution cancels with the bubble diagram (c.f. \eqref{bubbleToyModel} and \eqref{octopusToyModel}). However, with a general $p$, these contributions do not exactly cancel as the real part of a product is not a product of real parts. Examining the behaviour of the octopus diagram at large-$\mathbf{q}_1$, we obtain the leading degree of divergence $\Lambda^{d-4+4N-2p}$. Adding up the bubble and the octopus, we arrive at a four-point Born loop contribution
\begin{align}
    \nonumber &B_4^{[1](0)}=\frac{\lambda^2}{32}\left(k_1 k_2 k_3 k_4\right)^{N-1}\int\frac{\d^d \mathbf{q}_1}{(2\pi)^d}\frac{(q_1 q_2)^{2N-1}}{(k_{12}+q_+)(k_{34}+q_+)}\\
    \nonumber &\times\Bigg\{ \Im \frac{p!}{\prod_{m=1}^p [m+i(k_{12}+q_+)\tau]} ~\Im\frac{p!}{\prod_{m=1}^p[m+i(k_{34}+q_+)\tau]}\\
    \nonumber & + \sum_{m_1,m_2=0}^p (-1)^{N+m_{12}}\binom{p}{m_1} \binom{p}{m_2} \\
    \nonumber&\times \Re\frac{-\tau^2(k_{12}+q_+)(k_{34}+q_+)}{ [m_1+i(k_{12}+q_+)\tau][m_2+i(k_{34}+q_+)\tau]}\frac{[m_{12}+i(k_T+q_+)\tau][m_{12}+i(k_T+2q_+)\tau]}{[m_{12}+i(k_T+2q_1)\tau][m_{12}+i(k_T+2q_2)\tau]}\Bigg\}\\
    &+\text{2 perms.}~.
\end{align}
Its leading UV scaling is $\Lambda^{d-4+4N-2p}$ and is thus convergent for $p>d/2-2+2N$. For comparison, the wavefunction loops are now (c.f. \eqref{psi21WL})
\begin{align}
    \nonumber \psi_2^{(1)}&=\begin{tikzpicture}[baseline={([yshift=-.6ex]current bounding box.center)}, line cap=round] 
    \useasboundingbox (-0.3,-0.8) rectangle (1.3,0.5); 
    \node[inner sep=0pt] (M) at (1/2,-0.05) {}; 
    \draw[prop] (0.1,0.3) -- (M.center); 
    \draw[prop] (0.9,0.3) -- (M.center); 
    \draw[prop] (M) edge[out=-140, in=-40, loop, looseness=40,
                     shorten <=-0.6pt, shorten >=-0.6pt] (M);
    \draw[reheatContour, line width=1.2pt] (-0.3,0.3) -- (1.3,0.3); 
    \end{tikzpicture}\\
    &=\frac{\lambda}{8}\int\frac{\d^d \mathbf{q}}{(2\pi)^d}k^{2N}q^{2N}\left(\frac{(-1)^{N+1}}{k q}\frac{p!}{\prod_{m=1}^p [m+2i k\tau]}+\frac{1}{q(k+q)}\frac{p!}{\prod_{m=1}^p [m+2i (k+q)\tau]}\right)\label{psi21QLwithAD}
\end{align}
at two points and (c.f. \eqref{psi41WL})
\begin{align}
    \nonumber \psi_4^{(1)}&=\begin{tikzpicture}[baseline={([yshift=-.6ex]current bounding box.center)}, line cap=round] 
    \useasboundingbox (-0.3,-0.8) rectangle (1.3,0.5); 
    \coordinate (M1) at (1/4,-0.25); 
    \coordinate (M2) at (3/4,-0.25); 
    \draw[prop] (0.1,0.3) -- (M1); 
    \draw[prop] (0.4,0.3) -- (M1); 
    \draw[prop] (0.6,0.3) -- (M2); 
    \draw[prop] (0.9,0.3) -- (M2); 
    \draw[prop] (M1) to[out=-80, in=-100, looseness=1.0] (M2);
    \draw[prop] (M1) to[out=+80, in=+100, looseness=1.0] (M2);
    \draw[reheatContour, line width=1.2pt] (-0.3,0.3) -- (1.3,0.3); 
    \end{tikzpicture}\\
    \nonumber&=\frac{\lambda^2}{4}\left(k_1 k_2 k_3 k_4\right)^{N}\int\frac{\d^d \mathbf{q}_1}{(2\pi)^d}\frac{(q_1 q_2)^{2N-1}}{(k_{12}+q_+)(k_{34}+q_+)}\\
    \nonumber &\quad \times\Bigg\{ \frac{(p!)^2}{\prod_{m=1}^p [m+i(k_{12}+q_+)\tau][m+i(k_{34}+q_+)\tau]} \\
    \nonumber &\qquad\quad + \sum_{m_1,m_2=0}^p (-1)^{m_{12}}\binom{p}{m_1} \binom{p}{m_2} \frac{-\tau^2(k_{12}+q_+)(k_{34}+q_+)}{[m_1+i(k_{12}+q_+)\tau][m_2+i(k_{34}+q_+)\tau]}\\
    \nonumber&\qquad\qquad\qquad \times \Bigg[\frac{i \tau q_+}{m_{12}+i k_T\tau}-(-1)^N\frac{[m_{12}+i(k_T+q_+)\tau][m_{12}+i(k_T+2q_+)\tau]}{[m_{12}+i(k_T+2q_1)\tau][m_{12}+i(k_T+2q_2)\tau]}\Bigg]\Bigg\}\\
    &\quad +\text{2 perms.}\label{psi41QLwithAD}
\end{align}
at four points. Crucially, adiabatic decoupling does \emph{not} affect the leading UV divergences in the wavefunction loops. For instance, at two points, the divergent scaling of the first term in \eqref{psi21QLwithAD} always remains $\Lambda^{d-1+2N}$ regardless of the smoothing order $p$, whereas the second term does become UV-finite at large $p$. Similarly at four points, the leading UV divergence in \eqref{psi41QLwithAD} originates from the first term in the summation and is also independent of the smoothing order $p$, namely $\Lambda^{d-3+4N}$, same as in the case without adiabatic decoupling. This piece again derives from the Feynman part of the propagators.

We note in passing that the cancellation between the wavefunction and Born loops observed in the $p=0$ case is now incomplete at four points. In general, the Born loop divergences do contribute non-trivially to the final correlator. 

\paragraph{Summary.} To conclude, with adiabatic decoupling at the boundary, all Born loops become UV-finite, whereas the wavefunction loops remain at the same level of divergence. This qualitative difference confirms our expectation that UV divergences in Born loops originate from the lingering interactions near the observation time $\eta_0$ and must therefore be renormalised by local boundary counterterms there.

\subsection{A Schwinger--Keldysh perspective}\label{SKperspectiveSubsection}

\begin{figure}[htp]
    \captionsetup{justification=justified,singlelinecheck=false}
    \centering
    \begin{tikzpicture}[scale=1.2]
\coordinate (e0) at (-1.2,0);
\path (-4.5,0.45) -- (e0) coordinate[pos=0.23] (A) coordinate[pos=0.33] (B) coordinate[pos=0.89] (C);
\path (e0) -- (-4.5,-0.45) coordinate[pos=0.18] (D) coordinate[pos=0.67] (E);
\draw[->] (-5,0) -- (1,0) node[right] {$\Re\eta$};
\draw[->] (0,-1.5) -- (0,1.5) node[above] {$\Im\eta$};
\filldraw[fill=white,draw=black,thick] (0,0) circle (0.06);
\draw[very thick,blue,postaction={decorate},decoration={markings,mark=at position 0.55 with {\arrow[scale=1.1]{Latex}}}] (-4.5,0.45) -- (e0);
\draw[very thick,red,postaction={decorate},decoration={markings,mark=at position 0.55 with {\arrow[scale=1.1]{Latex}}}] (e0) -- (-4.5,-0.45);
\fill[blue] (A) circle (1.7pt);
\fill[blue] (B) circle (1.7pt);
\fill[blue] (C) circle (1.7pt);
\fill[red] (D) circle (1.7pt);
\fill[red] (E) circle (1.7pt);
\node[above=2pt,blue] at (A) {$A$};
\node[above=2pt,blue] at (B) {$B$};
\node[above=2pt,blue] at (C) {$C$};
\node[below=2pt,red] at (D) {$D$};
\node[below=2pt,red] at (E) {$E$};
\node[left] at (-4.5,0.45) {$-\infty(1-i\epsilon)$};
\node[left] at (-4.5,-0.45) {$-\infty(1+i\epsilon)$};
\fill (e0) circle (1.5pt);
\node[above right] at (e0) {$\eta_0$};
\end{tikzpicture}
    \caption{\justifying On the in-in contour, operators at \textcolor{blue}{A} and \textcolor{blue}{B} can produce UV-divergent wavefunction loops when they coincide. \textcolor{blue}{B} and \textcolor{red}{E} are far from each other under the contour ordering and therefore cannot produce UV divergences in Born loops. Instead, divergences can only arise at the endpoint $\eta_0$, for instance, when \textcolor{blue}{C} and \textcolor{red}{D} meet each other there. Furthermore, when the endpoint is the boundary of de Sitter $\eta_0=0$, certain interactions turn off sufficiently fast (indicated by the empty circle at the origin) so that no divergence is produced even when \textcolor{blue}{C} and \textcolor{red}{D} coincide. This is precisely what happens in the adiabatic decoupling scenario discussed in Section \ref{AdiabaticDecouplingCaseStudySubsection}. Soft de Sitter EFTs, for instance, naturally realise adiabatic decoupling at the conformal boundary $\eta_0=0$, as we will see later in Section \ref{dSBoundsSection}.}
    \label{classicalLoopsPhysPic}
\end{figure}
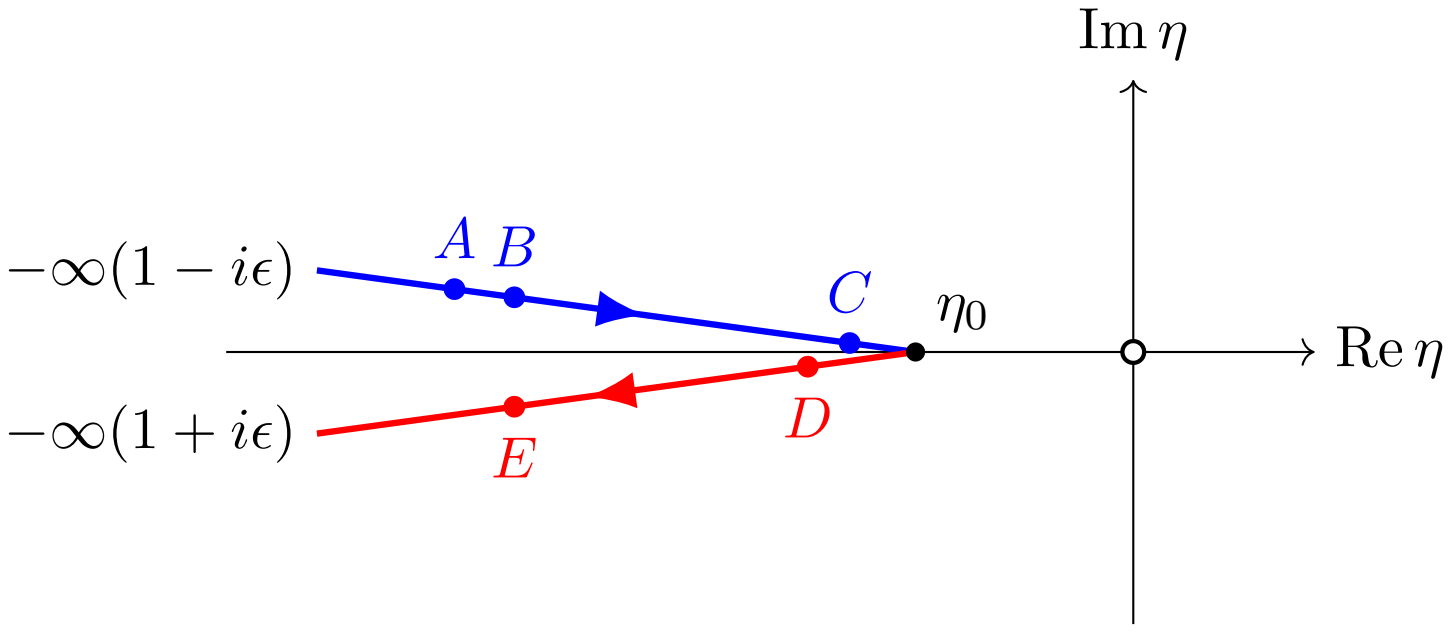

The boundary origin of UV-divergent Born loops can also be understood from an in-in/Schwinger--Keldysh perspective. As explained in Section \ref{CLReviewSection}, Born loops map to a linear combination of mixed-time-ordered Schwinger--Keldysh diagrams that involve at least one anti-time-ordered vertex~\cite{Palma:2026qgn}. Since UV divergences in QFTs originate from the short-distance singularities when operator insertions approach each other, Born loops are UV-divergent only when their constituent vertices living on different sides of the Schwinger--Keldysh contour coincide. This may only happen at the endpoint time $\eta_0$ (see Figure \ref{classicalLoopsPhysPic} for illustration).\footnote{Note that for $\eta,\eta'$ on different time-ordering contours, $\eta'\to \eta$ does not imply the interaction operators $\hat{H}_{\rm int}(\eta),\hat{H}_{\rm int}(\eta')$ are physically close to each other, since the contour ordering is such that they are well-separated by the time evolution in between and operator insertion at $\eta_0$.} If present, such divergences must therefore be localised on $\eta=\eta_0$. 

\begin{figure}[htp] 
    \centering \resizebox{\textwidth}{!}{ \begin{tikzpicture}[ line cap=round, line join=round, pe/.style={line width=1.25pt,blue!55}, pg/.style={line width=.65pt,blue!18}, bl/.style={line width=1.15pt}, bp/.style={circle,fill=black,inner sep=1.8pt}, p/.style={circle,fill={rgb,1:red,0;green,0;blue,1},inner sep=1.4pt}, m/.style={circle,fill={rgb,1:red,1;green,0;blue,0},inner sep=1.4pt}, pl/.style={text={rgb,1:red,0;green,0;blue,1},font=\small}, ml/.style={text={rgb,1:red,1;green,0;blue,0},font=\small} ] \newcommand{\diagram}[1]{ \fill[blue!5] (.55,3.92)--(7,3.92)--(8.1,5.82)--(1.65,5.82)--cycle; \draw[pg] (1.1,4.87)--(7.55,4.87) (2.7,3.92)--(3.8,5.82) (4.85,3.92)--(5.95,5.82); \foreach \n/\x/\y in { 1/3.75/1.65,2/3.98/1.82,3/4.5/1.82, 4/4.67/1.65,5/4.44/1.48,6/3.92/1.48 }\coordinate (a\n) at (\x,{\y+#1}); \foreach \n/\x/\y in { 1/1.85/4.8,2/2.95/5.55,3/5.75/5.55, 4/6.65/4.8,5/5.55/4.25,6/2.75/4.25 }\coordinate (b\n) at (\x,\y); \foreach \n in {1,...,6}{ \draw[bl] (a\n)--(b\n); \node[bp] at (b\n) {}; } \draw[pe] (.55,3.92)--(7,3.92)--(8.1,5.82)--(1.65,5.82)--cycle; \draw[bl] (a1)--(a2)--(a3)--(a4)--(a5)--(a6)--cycle; } \draw[gray!70,line width=1pt,-{Stealth[length=3mm,width=2.4mm]}] (-.15,1.05)--(-.15,6.05); \node[text=gray!70,font=\Large] at (-.55,3.5) {$\eta$}; \begin{scope} \diagram{0} \foreach \n in {1,...,6} \node[p] at (a\n) {}; \node[pl,anchor=east,xshift=-2pt] at (a1) {$+$}; \node[pl,anchor=south,yshift=2pt] at (a2) {$+$}; \node[pl,anchor=south,yshift=2pt] at (a3) {$+$}; \node[pl,anchor=west,xshift=2pt] at (a4) {$+$}; \node[pl,anchor=north,yshift=-2pt] at (a5) {$+$}; \node[pl,anchor=north,yshift=-2pt] at (a6) {$+$}; \end{scope} \begin{scope}[xshift=8cm] \diagram{2.95} \foreach \n in {1,2,4,6} \node[p] at (a\n) {}; \foreach \n in {3,5} \node[m] at (a\n) {}; \node[pl,anchor=east,xshift=-4pt,yshift=5pt] at (a1) {$+$}; \node[pl,anchor=south,yshift=2pt] at (a2) {$+$}; \node[ml,anchor=south,yshift=2pt] at (a3) {$-$}; \node[pl,anchor=west,xshift=4pt,yshift=5pt] at (a4) {$+$}; \node[ml,anchor=north,yshift=-2pt] at (a5) {$-$}; \node[pl,anchor=north,yshift=-2pt] at (a6) {$+$}; \end{scope} \node[text=blue!55,font=\Large] at (8.325,4.87) {$\eta_0$}; \end{tikzpicture} } 
\caption{\textit{Left:} fully time-ordered Schwinger--Keldysh diagrams diverge when all loop vertices meet at any time in the bulk. \textit{Right:} mixed-time-ordered diagrams diverge when all loop vertices meet which only happens near the boundary time. This exactly reduces the degree of divergence of Born loops by one when compared to the wavefunction loops.} \label{SKperspectiveFigure} 
\end{figure}
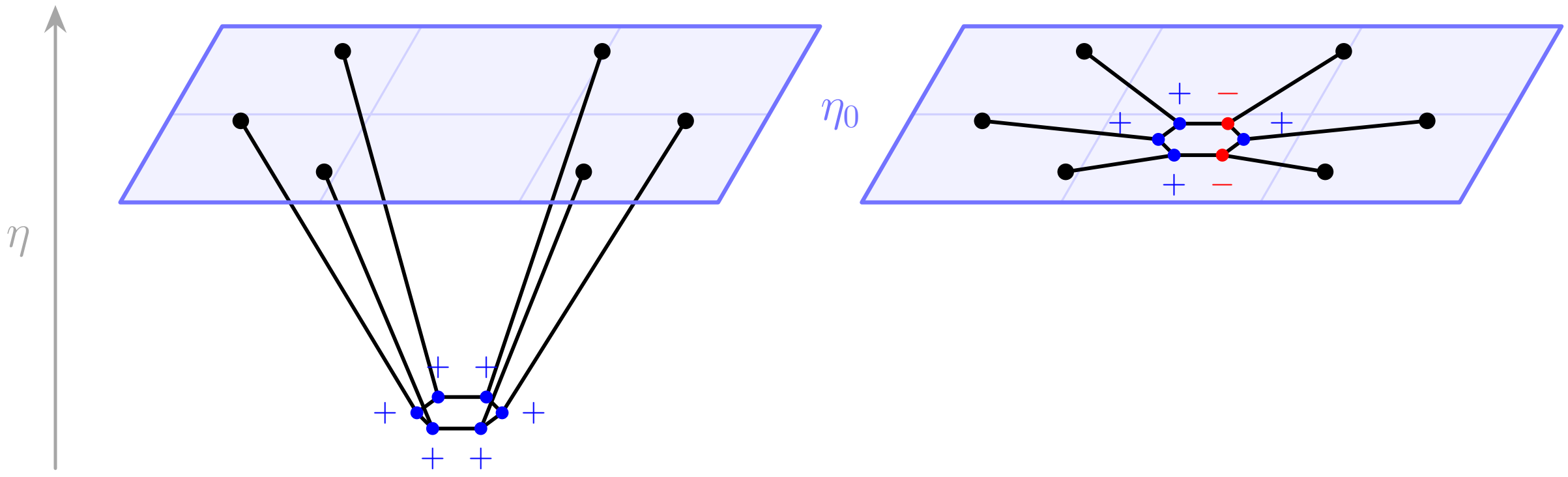

This physical picture provides a simple explanation for the difference in the degree of divergence of Born loops vs wavefunction loops noticed in the previous subsections. Consider a one-loop diagram (see Figure \ref{SKperspectiveFigure}) with $V$ vertices in position space. The fully time-ordered (all Feynman) diagram diverges when all $V$ vertices meet each other at any time and any location in the bulk,
\begin{align}
    \mathbf{x}_1=\cdots =\mathbf{x}_V~,\qquad  \eta_1=\cdots=\eta_V~.
\end{align}
The mixed-time-ordered diagrams, however, diverge only when all vertices meet each other at the time-boundary (but still at any location),
\begin{align}
    \mathbf{x}_1=\cdots =\mathbf{x}_V~,\qquad \eta_1=\cdots=\eta_V \stackrel{!}{=} \eta_0~.\label{localisationArgument}
\end{align}
This extra constraint on the vertex times thus reduces the phase space dimension exactly by one, leading to one fewer direction for the UV mode fluctuations. For interactions that persist at the boundary, we therefore have 
\begin{align}
    \Deg_{\rm UV} \text{(Mixed $\pm$ loops)} = \Deg_{\rm UV} \text{(All$+$ loop)} -1~,
\end{align}
where $\Deg_{\rm UV}$ counts the leading-order UV divergences. Due to the mapping \eqref{CLQLVsSKLoops} between these Schwinger--Keldysh diagrams and the quantum/Born loops, we therefore arrive at, in the absence of adiabatic decoupling, 
\begin{keyeqn}
    \begin{align}
        \Deg_{\rm UV} \text{(Born loops)}  =\Deg_{\rm UV}\text{(Wavefunction loops)} -1~.\label{DegDivRule}
    \end{align}
\end{keyeqn}
We have substantiated this argument at one Born loop in the above subsections, but we conjecture that the same conclusions hold at higher loops if one focuses on the uniform UV limit where all loop momenta approaches infinity at the same rate.

On the other hand, if adiabatic decoupling does happen at or before $\eta_0$, the theory essentially becomes free and there is no interaction to support UV divergences even if the vertex operators coincide. In such cases, the counting rule \eqref{DegDivRule} does not apply and all Born loops are fully UV-finite. We will see later in Section \ref{dSBoundsSection} that soft EFTs in de Sitter space provide a natural realisation of adiabatic decoupling where the Born rule is completely UV-finite.

We end this Schwinger--Keldysh subsection by stressing the importance of our assumptions on unitarity and the vacuum initial condition. The localisation of mixed-time-ordered loop divergences at the final time $\eta_0$ crucially relies on the contour path ordering and the vanishing of the contribution at the initial boundary. Breaching either assumption would invalidate the localisation argument \eqref{localisationArgument}. For instance in an open system (see e.g.~\cite{Salcedo:2024smn}) non-unitary interactions couple fields on different time contours, allowing mixed-time-ordered loops to diverge at any bulk time. On the other hand, having excited initial states allows for mixed-time-ordered divergences to localise at the initial time.\footnote{One can therefore understand the $i\epsilon$-prescription as imposing adiabatic decoupling at \emph{early} times.}

\subsection{Counterterms and the boundary dressing}\label{boundaryDressingSection}

Having pinpointed their origin, we now renormalise and interpret these UV divergences in Born loops. As described in Section \ref{sec:renorm-perspective}, we adopt a two-stage renormalisation prescription where we ask both the wavefunction coefficients and the correlators be made UV-finite by the addition of bulk and boundary counterterms. For wavefunction loops in the bulk, we make the split
\begin{align}
    S_0[\phi_0]= S[\phi]+\int^{\eta_0}_{-\infty}\d\eta\, \d^d \mathbf{x} \,\mathcal{L}_{\rm ct}(\phi)~,
\end{align}
with $S_0[\phi_0]$ denoting the bare action of the bare field and $S[\phi]$ denoting the renormalised action of the renormalised field. Here $\mathcal{L}_{\rm ct}$ consists of local bulk counterterms with coefficients tuned such that the renormalised wavefunctional $\widehat{\Psi}[\varphi;\eta_0]$ is finite. Note that $\mathcal{L}_{\rm ct}$ can contain total derivatives in time as wavefunction coefficients are sensitive to them~\cite{Salcedo:2022aal}, and therefore a subset of the wavefunction counterterms in the action may kill divergences in $\Psi$ localised on the $\eta_0$ boundary (i.e. those analytic in $k_T$). At one-loop order, the wavefunction coefficients get renormalised as
\begin{align}
    \widehat\psi_n^{(1)}=\psi_n^{(1)}+\psi_{n}^{\rm ct}~,
\end{align}
where $\psi_{n}^{\rm ct}$ denotes a tree diagram with counterterm interactions. Due to potential new divergences in the Born rule, one needs to modify the Born rule to include boundary counterterms,
\begin{align}
 	    \langle\mathcal{O}(\phi,\uppi)\rangle_{\eta_0} =\frac{\int \mathcal{D}\varphi \, \widehat\Psi^* e^{-i\Theta}\,\mathcal{O}(\varphi,-i\delta/\delta\varphi)\, e^{i\Theta} \widehat\Psi}{\int \mathcal{D}\varphi \, \widehat\Psi^* \,\widehat\Psi}~,\label{BornRuleNew}
 \end{align}
 where
 \begin{align}
     \Theta[\varphi,\uppi;\eta_0]=\int\d^d \mathbf{x}\, \mathcal{Q}_{\rm ct}(\varphi,\uppi;\eta_0)
 \end{align}
is a collection of local boundary counterterms that live at $\eta_0$. $\mathcal{Q}_{\rm ct}$ is chosen such that the UV divergences in the Born loops are cancelled. For instance, at one loop we require the finiteness of
\begin{align}
    \widehat B_n^{[1]} = B_n^{[1]} +B_n^{\rm ct}~,
\end{align}
where $B_n^{\rm ct}$ is computed with a tree Born diagram with counterterm interactions in $\mathcal{Q}_{\rm ct}$. (As described in Section \ref{sec:renorm-perspective}, we assume that all divergences in wavefunction loops have been renormalised so that $B_n^{\rm ct}$ only subtracts those from the Born loop.) Unitarity also requires the Hermiticity of $\Theta$. Consequently, one can view the modified Born rule either as the unitary squeeze
\begin{align}
    \widehat\Psi_\Theta \equiv e^{i\Theta}\widehat \Psi~,
\end{align}
or the dressing of the operator,
\begin{align}
    \mathcal{O}_\Theta=e^{-i\Theta} \mathcal{O} e^{i\Theta}~.
\end{align}
The state/operator dressing is fundamentally driven by the mismatch between the field operator diagonalised on the boundary and the usual renormalised one in the bulk~\cite{Symanzik:1981wd}. In a renormalisable QFT in Minkowski, Symanzik showed that the mismatch is a multiplicative factor with logarithmic divergence~\cite{Symanzik:1981wd}. Here we generalise the analysis to non-renormalisable EFTs and show that the boundary field receives both multiplicative and additive mixing with higher-dimensional operators under the renormalisation group flow. For concreteness, we go back to the toy model \eqref{ToyModelLagrangian} and set $d=3$, $N=0,1$ \emph{without} imposing adiabatic decoupling, and still ignoring the Legendre transform vertices.

\paragraph{$\bm{N=0\ (\lambda\phi^4):}$} In the usual $\lambda\phi^4$ theory, the two-point Born loop diverges as
\begin{align}
    B_2^{[1](0)}=-\frac{\lambda}{16k^{2}}\int^\Lambda\frac{\d^3 \mathbf{q}}{(2\pi)^3}\frac{1}{q(k+q)}=\frac{\lambda}{2(4\pi)^2}\left(-\frac{\Lambda}{k^2}+\frac{1}{k}\log\frac{\Lambda}{k}+\mathcal{O}(\Lambda^{-1})\right)~.\label{B21BLCutoffReg}
\end{align}
As always the power-law divergences are scheme-dependent and are absent when using dimensional regulators, while the logarithmic divergence is universal at one loop. In the following we will only consider the regulator-independent logarithmic part. To cancel this Born loop divergence, we include a counterterm
\begin{align}
    \Theta=\int\d^3\mathbf{x} \frac{\delta_{\rm ct}}{2} (\varphi \uppi+\uppi\varphi)
\end{align}
at the boundary, which gives a contribution
\begin{align}
    B_2^{\rm ct}=B_2^{[0]}(k)\cdot [-i\delta_{\rm ct}\cdot (-i)+i\delta_{\rm ct}\cdot (+i)]=-\frac{\delta_{\rm ct}}{k}~,
\end{align}
where $\pm i=\mp\frac{\delta}{i\delta \varphi}\varphi$ comes from the boundary contraction of $\varphi$ and $\uppi$. Renormalisation at a scale $\mu$ thus requires
\begin{align}
    \delta_{\rm ct}=\frac{\lambda}{2(4\pi)^2}\log\frac{\Lambda}{\mu}~.
\end{align}
When viewed from the operator dressing perspective, this boundary counterterm generates a multiplicative renormalisation group (RG) flow,
\begin{align}
    \varphi_\Theta= e^{-i\Theta} \varphi e^{i\Theta}=\left(\frac{\Lambda}{\mu}\right)^{-\frac{\lambda}{2(4\pi)^2}}\varphi~.
\end{align}
This reproduces the anomalous dimension $Z_5 Z_3^{-1}$ calculated in~\cite{Symanzik:1981wd}. Since Born loops at four points and above in $\lambda\phi^4$ are UV-convergent, they do not induce further counterterms and the net effect is just a boundary field rescaling.

\paragraph{$\bm{N=1\ (\lambda\dot\phi^4):}$} In this non-renormalisable theory, as shown in Section \ref{UVdivsSubsection}, Born loops diverge at both two and four points. At two points, the balloon diagram reads
\begin{align}
    \label{eq:odd-power-law}
    B_2^{[1](0)}=\frac{\lambda}{2(4\pi)^2}\left(-\frac{\Lambda^3}{3}+\frac{\Lambda^2}{2}k-\Lambda k^2+k^3\log\frac{\Lambda}{k}+\mathcal{O}(\Lambda^{-1})\right)~.
\end{align}
The logarithmic part induces a boundary counterterm
\begin{align}
    \Theta\supset \int\d^3\mathbf{x} \frac{\delta_{\rm ct}}{2} (\partial^4\varphi \uppi+\uppi\partial^4\varphi)~,\quad \delta_{\rm ct}=\frac{\lambda}{2(4\pi)^2}\log\frac{\Lambda}{\mu}~,
\end{align}
which now offers an \emph{additive} renormalisation of the boundary field,  
\begin{align}
    \varphi_\Theta= \varphi-i[\Theta,\varphi]+\mathcal{O}(\Theta^2)=\varphi -\frac{\lambda}{2(4\pi)^2}\log\frac{\Lambda}{\mu}\,[\partial^4\varphi]+\mathcal{O}(\lambda^2)~,
\end{align}
mixing $\varphi$ with its spatial gradients. At four points, the bubble and octopus diagrams add to
\begin{align}
    \nonumber B_4^{[1](0)}
    &=\frac{\lambda^2}{(4\pi)^2}\left[-\frac{\Lambda^{3}}{192} +\frac{3k_{T}\Lambda^{2}}{256} +\frac{\Lambda}{192} \left(-6k_{12}^{2}-9k_{12}k_{34}-6k_{34}^{2}+k_s^{2}\right) \right.\\
    &\qquad\quad\left.+\frac{k_{T}}{384} \left(15\left(k_{12}^{2}+k_{12}k_{34}+k_{34}^{2}\right)+k_s^{2}\right) \log\frac{\Lambda}{k_s} +\mathcal{O}(\Lambda^0)\right]+\text{2 perms.}~\label{B41BLCutoffReg}
\end{align}
with $\vk_s=\vk_1+\vk_2$ and where we imposed the cut-off on $\int_{k_s}^\Lambda dq_+$. To find the boundary counterterms, we identify the kinematic structures of operators:
\begin{subequations}
	\begin{align}
		\frac{1}{k_T}&\longleftrightarrow \dot{\phi}^4\\
		\frac{s^2}{k_T}&\longleftrightarrow \left[\partial_i(\dot{\phi}^2)\right]^2=4\dot{\phi}^2(\partial_i\dot{\phi})^2\\
		\frac{k_{12}k_{34}}{k_T}&\longleftrightarrow \left[\partial_t(\dot\phi^2)\right]^2=4\dot{\phi}^2(\partial_i^2\phi)^2\\
		\frac{k_{12}^2+k_{34}^2}{k_T}&\longleftrightarrow \dot{\phi}^2\left[\partial_t^2(\dot\phi^2)\right]=2\dot{\phi}^3\,\partial_i^2\dot{\phi}+2\dot{\phi}^2(\partial_i^2\phi)^2~,
	\end{align}
\end{subequations}
and map bulk operators to boundary operators by noting $\mathcal{O}_1/k_T\leftrightarrow \mathcal{O}_2$ means $\mathcal{O}_1\leftrightarrow \del_t\mathcal{O}_2$. Thus to renormalise $B_4^{[1](0)}$, we need the following boundary counterterms
\begin{align}
	\nonumber\Theta&\supset\kappa_{\rm ct}\int\d^3 \mathbf{x}\,\partial_t\left[\frac{15}{4} \dot{\phi}^2\left[\partial_t^2(\dot{\phi}^2)\right]+\frac{15}{8}\left[\partial_t(\dot{\phi}^2)\right]^2-\frac{1}{8}\left[\partial_i(\dot{\phi}^2)\right]^2\right]\\
	&=\kappa_{\rm ct}\int\d^3 \mathbf{x}\, :\left[30(\partial^2\varphi)^3\uppi+53(\partial^2\varphi)\uppi^2\partial^2\uppi+\frac{23}{3}(\partial^4\varphi)\uppi^3\right]:~,\quad \kappa_{\rm ct}=\frac{-1}{48}\frac{\lambda^2}{(4\pi)^2}\log\frac{\Lambda}{\mu}~,\label{generalbRGflow}
\end{align}
where in the second line we have applied on-shell reduction $\Ddot{\phi}=\partial^2\varphi$, spatial IBPs and replaced $\dot{\phi}=\uppi+\mathcal{O}(\lambda)$ to simplify the operators.\footnote{Both the on-shell reduction and the replacement of $\dot\phi$ by $\uppi$ are valid at this order in perturbation theory, as $\kappa_{\rm ct}$ is already $\mathcal{O}(\lambda^2)$.} We also assume normal ordering and arrange all canonical momenta to the right. We note that there is always an odd power of $\uppi$ in the unitary boundary counterterms. Notice also that the last two terms of \eqref{generalbRGflow} carry more than one power of the conjugate momentum and therefore only contribute to contact configurations in the four-point field correlator. These Born loops therefore induce further operator mixings with non-linear terms,
\begin{keyeqn}
    \begin{align}
        \varphi_\Theta&= \varphi +\frac{1}{(4\pi)^2}\log\frac{\Lambda}{\mu}\left[\frac{-\lambda}{2}\, [\partial^4\varphi]+\frac{5\lambda^2}{8}\Bigg([(\partial^2\varphi)^3]+\mathcal{O}(\varphi\uppi^2)\Bigg)+\mathcal{O}(\lambda^3\varphi^5)\right]+\mathcal{O}(\Theta^2)~,
    \end{align}
\end{keyeqn}
where we have omitted the $\mathcal{O}(\varphi\uppi^2)$ terms that drop out in $\widehat B_4^{[1]}$ for non-contact configurations. Our conclusion is, therefore, that UV-divergent Born loops can induce more than a field strength renormalisation in a general EFT with non-renormalisable interactions. Rather, they generate a flow of operator mixings on the boundary that is equivalent to a local but non-linear field redefinition. This is one of our main results. Physically, one may understand this field redefinition as describing which field value an observer may actually measure at a fixed time $\eta_0$ and energy scale $\mu$. It is not simply the bulk renormalised field $\phi$, which instead becomes dressed with a cloud of higher-dimensional operators which projects onto a finite observable.

We also note that this boundary operator dressing is similar to the boundary operator expansion encountered in AdS and dS holography~\cite{Cespedes:2020xqq}. The difference here is that our operator mixing is induced by UV divergences rather than IR/late-time divergences, and therefore happens generally at any $\eta_0$ in any spacetime background. In cases where both types of divergences are present, we anticipate a non-trivial interplay between the two operator-mixing effects, which we leave to future studies.

We conclude this section by noting that the odd power-law divergences, such as the $\mathcal{O}(\Lambda^3,\Lambda)$ terms in \eqref{eq:odd-power-law} and \eqref{B41BLCutoffReg}, cannot be renormalised by boundary counterterms that are simultaneously unitary and local. However, due to their (near) analyticity in the squared momenta $\mathbf{k}^2$, they only contribute to (semi-)contact configurations that are proportional to one or more Dirac $\delta$-functions in space. Such odd-power-law divergences are an artefact of cut-off regularisation, and the genuine odd-power-law contributions must be matched from the physical state~\cite{Green:2024cmx,Bucciotti:2024lvb}. An intuitive way to interpret this phenomenon is that, when using a momentum cut-off $\Lambda$, the Born integral is restricted to measurement outcomes with $k<\Lambda$. This is a \emph{subspace} of the full basis $\ket{\varphi}$ which agrees with these counterterms being non-unitary (since not all outcomes are considered, in particular those which are sensitive to violent UV fluctuations).

\section{Soft Born loops in de Sitter}\label{dSBoundsSection}

Returning to one of our principal motivations---namely the study of cosmological correlators at the boundary of de Sitter---we ask the question: are there theories for which Born loops are UV-convergent? As mentioned in the introduction, this feature of Born-finiteness is highly desirable when performing renormalisation in the wavefunction formalism.

\subsection{Wave packet separation and adiabatic decoupling}

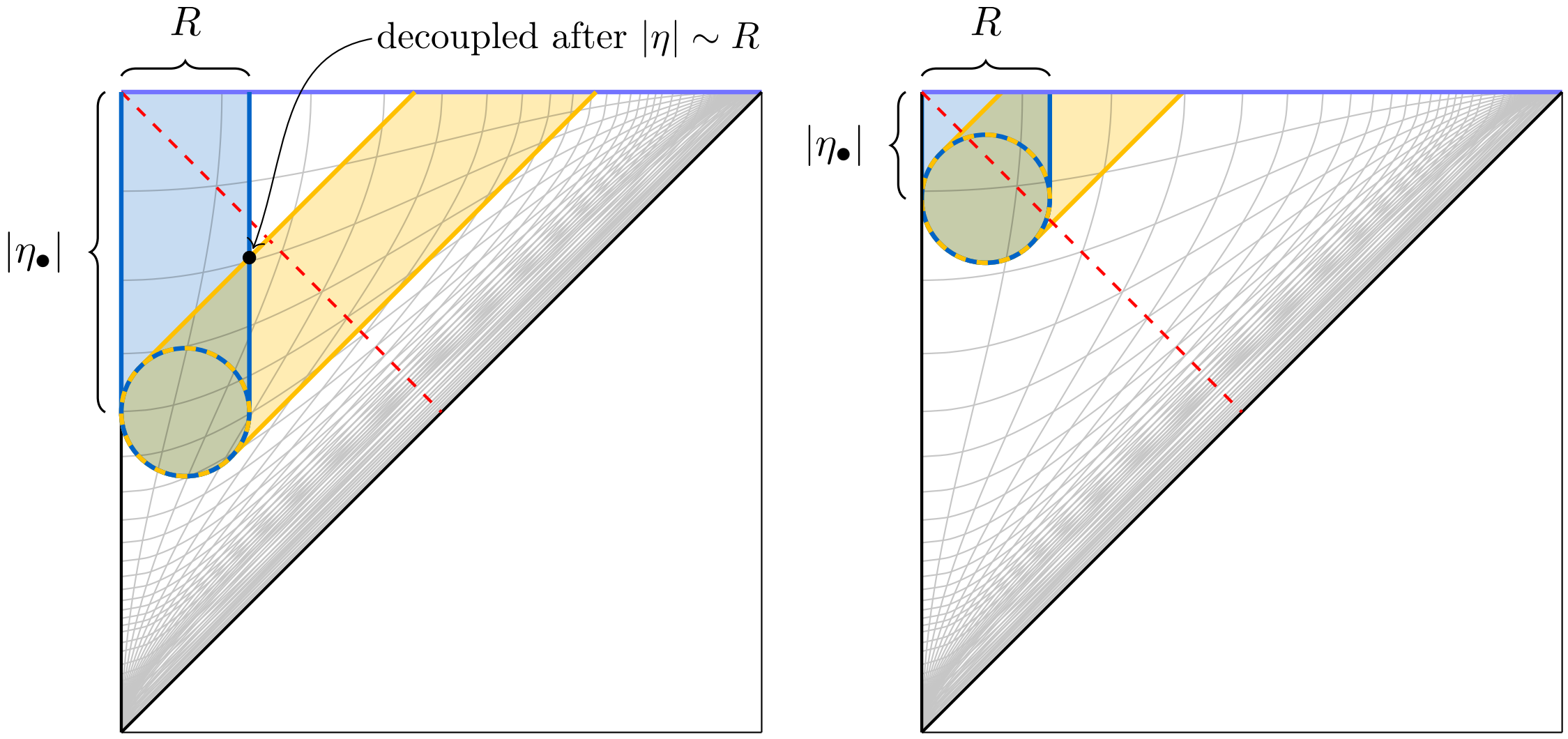
\begin{figure}[htbp]
\centering
\sbox{\dSgridbox}{\begin{tikzpicture}
  \useasboundingbox (0,0) rectangle (6,6);
  \clip (0,0) -- (0,6) -- (6,6) -- cycle;
  \foreach \e in {-0.25,-0.5,...,-4,-4.5,-5,-6,-7,-8,-10,-12,-15,-20,-30,-50}{
    \pgfmathsetmacro{\Vmin}{atan(\e)}
    \draw[gray!45,thin,smooth,samples=40,variable=\V] plot[domain=\Vmin:89.9]
      ({(\V-atan(2*\e-tan(\V)))/30},{(\V+atan(2*\e-tan(\V))+180)/30});}
  \foreach \r in {0.25,0.5,...,4,4.5,5,6,7,8,10,12,15,20,30,50}{
    \pgfmathsetmacro{\Vmax}{atan(\r)}
    \draw[gray!45,thin,smooth,samples=40,variable=\V] plot[domain=-89.9:\Vmax]
      ({(\V-atan(tan(\V)-2*\r))/30},{(\V+atan(tan(\V)-2*\r)+180)/30});}
\end{tikzpicture}}%
\resizebox{\textwidth}{!}{%
\begin{tikzpicture}
  \begin{scope}
    \node[inner sep=0,anchor=south west] at (0,0) {\usebox{\dSgridbox}};
    \wavepacketfills
    \poincareframe
    \wavepacketoutlines
      \coordinate (dec) at (1.2,{3.6+0.6*sqrt(2)});
    \fill (dec) circle[radius=1.8pt];
    \node[anchor=west,font=\small,inner sep=1pt] (declab) at (2.35,6.5) {decoupled after $\abs{\eta}\sim R$};
    \draw[->,thin,shorten >=2.5pt] (declab.west) to[out=190,in=67] (dec);
    \draw[decorate,decoration={brace,amplitude=4pt},line width=0.6pt] (0,6.15) -- (1.2,6.15) node[midway,above=7pt] {$R$};
    \draw[decorate,decoration={brace,amplitude=4pt,mirror},line width=0.6pt] (-0.15,6) -- (-0.15,3) node[midway,left=7pt] {$|\eta_\bullet|$};
  \end{scope}
  \begin{scope}[xshift=7.5cm]
    \node[inner sep=0,anchor=south west] at (0,0) {\usebox{\dSgridbox}};
    \begin{scope}
      \clip (0,0) rectangle (6,6);
      \begin{scope}[yshift=2cm] \wavepacketfills \wavepacketoutlines \end{scope}
    \end{scope}
    \poincareframe
    \draw[decorate,decoration={brace,amplitude=4pt},line width=0.6pt] (0,6.15) -- (1.2,6.15) node[midway,above=7pt] {$R$};
    \draw[decorate,decoration={brace,amplitude=4pt,mirror},line width=0.6pt] (-0.15,6) -- (-0.15,5) node[midway,left=7pt] {$|\eta_\bullet|$};
  \end{scope}
  \path let \p1 = (current bounding box.south west) in ({13.5cm-\x1},\y1);
\end{tikzpicture}}
\caption{Wave packet separation on the Penrose diagram of de Sitter space in the Poincaré patch. The \textcolor{blue2}{blue} and \textcolor{orange2}{orange} blobs depict two wave packets of comoving size $R$ that are static and travelling, respectively. If the characteristic interaction time $\eta_\bullet$ is early (\textit{left}), the wave packets separate and decouple in a finite time $\abs{\eta}\sim R$. Yet if the characteristic interaction time is so late that $\abs{\eta_\bullet}<R$ (\textit{right}), the wave packets cannot separate before reaching the future conformal boundary, and decoupling may not happen. The \textcolor{red}{red} dashed line here represents the Hubble horizon, and the grey curves are equal-time and -radius contours.}
\label{wavepacketSeparationFigure}
\end{figure}
We have shown that Born loops converge in the UV with adiabatic decoupling. In Minkowski scattering processes, adiabatic decoupling naturally happens at weak coupling because the particles' wave packets cease to overlap in the asymptotic future. In de Sitter, however, such decoupling is far from obvious. A conceptual dilemma arises because particles are pairwise produced everywhere in de Sitter space and spatially separated outgoing states are not naturally given. Schematically, for two out-going wave packets of comoving radius $R$, a sufficient condition for decoupling is to require the wave packets to avoid overlapping before the measurement at the conformal boundary (see Figure \ref{wavepacketSeparationFigure}), giving
\begin{align}
    R\lesssim |\eta_{\bullet}|~,\label{wavePacketSeparationCondition}
\end{align}
where $\eta_{\bullet}$ is the characteristic interaction time where the wave packets completely overlap. For modes with momenta of order $k$ experiencing an interaction which peaks at a characteristic energy scale $E_{\bullet}=k/|a(\eta_{\bullet})|$, \eqref{wavePacketSeparationCondition} implies that the momentum uncertainty must satisfy
\begin{align}
    \Delta k=\frac{1}{R}\gtrsim\frac{H}{E_{\bullet}} k~.
\end{align}
Meanwhile, for out-going $k$-modes to be well-defined we must also require $\Delta k\ll k$. Therefore, decoupling via wave-packet separation requires the characteristic energy scale of the interaction to be \emph{parametrically higher} than the Hubble scale,
\begin{align}
    E_{\bullet}\gg H~.\label{wavePacketSeparationConditionForEnergyScales}
\end{align}
For IR-divergent interactions (such as a massless $\lambda \phi^4$), the characteristic energy scale is sub-Hubble and decoupling in momentum space is not guaranteed by wave-packet separation.\footnote{Yet they can still be decoupled non-perturbatively in position space due to ultra-locality.} However, for sufficiently IR-convergent interactions, such as for those theories with higher-derivative EFT interactions, adiabatic decoupling is guaranteed by the wave-packet-separation argument. For instance, an interaction with $N\gg 1$ derivatives scales schematically as
\begin{align}
    \int\d \eta \,\eta^{N} e^{i k\eta}\sim \eta_{\bullet}^{N+1} e^{i k\eta_{\bullet}}\sim k^{-N-1}N!~,\quad \eta_\bullet=\frac{iN}{k}~,
\end{align}
where we have applied Stirling's formula $N!\propto N^N e^{-N}$. This gives rise to a parametrically super-Hubble characteristic energy scale
\begin{align}
    E_{\bullet}= k|\eta_\bullet|H \sim N H\gg H~,
\end{align}
thus guaranteeing adiabatic decoupling and thus Born-finiteness. An obvious candidate is the massless shift-symmetric scalar which, by scale invariance, has interactions suppressed by the scale factor $a(\eta)$. This suppression only guarantees that the interactions turn off completely at the boundary if we choose the observation time to be $\eta_0\to 0$, as we shall assume in this section. The separation of wave packets and \eqref{wavePacketSeparationConditionForEnergyScales} merely provide an intuitive understanding of the physical picture for adiabatic decoupling in de Sitter, rather than a precise bound. To arrive at a stricter constraint on the UV behaviour of Born loops, we must work with more specific classes of theories, which we will discuss next.

\subsection{Bounding UV divergences}
\label{sec:bounding-dS}

We start with the late-time, renormalised wavefunction of a massless scalar in $d+1$ dimensions where UV divergences due to wavefunction loops have been removed by renormalising the theory with counterterms. (Recall we denote these finite, renormalised coefficients with a hat $\widehat\psi_n^{(\ell)}$.) We will focus on Born loops in field correlators $B_n$, but the generalisation to correlators involving the conjugate momentum $\uppi$ is straightforward (see e.g.~the Appendix of~\cite{Farren:2026hao}) and therefore use $\widehat\psi_n$ and $\widehat\rho_n$ interchangeably because we will find an upper bound. 

Consider the contribution to an $n$-point field correlator that consists of $L$ Born loops, $I$ boundary propagators and $V$ boundary vertices,
\begin{equation}
    B_n^{[L]}(\{\mathbf{k}\})\supset \begin{tikzpicture}[scale=1.5,baseline={([yshift=-.6ex]current bounding box.center)}, line cap=round]
    \drawcorr; 
    \coordinate (C) at (0.5,0);
    \def\rloop{0.34}  
    \def\rleg{0.62}   
    \def\rdots{0.50}  
    \foreach \name/\ang in {V1/155, V2/85, V3/20, Vn/-95, Vm/-155} {
        \coordinate (\name) at ($(C)+(\ang:\rloop)$);
        \draw[prop] (\name) -- ($(C)+(\ang:\rleg)$);
    }
    \coordinate (A) at ($(C)+(130:0.13)$);
    \coordinate (B) at ($(C)+(-45:0.12)$);
    \draw[prop] (V3) arc[start angle=20, end angle=265, radius=\rloop];
    \draw[prop] (V1) -- (A) -- (V2);
    \draw[prop] (A) -- (B) -- (V3);
    \draw[prop] (B) -- (Vn);
    \draw[momentum] (V3) arc[start angle=20, end angle=-95, radius=\rloop];
    \foreach \ang in {-20,-37.5,-55}
        \fill ($(C)+(\ang:\rdots)$) circle (0.5pt);
    \foreach \p in {V1,V2,Vn,Vm,B} \node[vertex] at (\p){};
    \node[vertex] at (V3){};
    \node[vertex] at (A){};
    \node[loopvertex] at (V3){};
    \node[loopvertex] at (A){};
\end{tikzpicture}=
\begin{aligned}[t]
& (-1)^{n+I}\left(\widehat\rho_2(k_1)\cdots\widehat\rho_2(k_n)\right)^{-1} \\
&\qquad\times \int_{\mathbf{q}_1\cdots \mathbf{q}_L} \left(\widehat\rho_2(q_1)\cdots\widehat\rho_2(q_I)\right)^{-1}\prod_{v=1}^V \widehat{\rho}_{n_v}(\{\mathbf{k}\},\{\mathbf{q}\})~,
\end{aligned}
\label{classicalLoopsGeneralForm}
\end{equation}
where in the boundary path integral, the massless power spectra $\widehat\rho_2(q)\propto q^{d}$ serve as propagators on the boundary and wavefunction coefficients $\widehat{\rho}_n$ serve as vertices. To study the UV divergences, we won't need to keep track of symmetry factors in the Born loops and it also does not matter how many wavefunction loops $\ell_v$ each vertex (or propagator) carries. The notation $\widehat{\rho}_{n_v}(\{\mathbf{k}\},\{\mathbf{q}\})$ simply means that the vertex $v$ has $n_v$ legs composed of a subset of the external momenta $\{\mathbf{k}\}$ and a subset of the internal loop momenta $\{\mathbf{q}\}$. Recall that we may focus on 1PI Born diagrams, where all power spectra involve loop momenta. 

We now need to examine the behaviour of the momentum integrals \eqref{classicalLoopsGeneralForm} at large $\mathbf{q}$. To do so, we rescale the hard momenta by $\mathbf{q}\to\QQ\mathbf{q}$ and examine the $\QQ\to\infty$ limit of the integrand, which will give us the superficial degree of UV divergence of $B_n^{[L]}$ which we denote by $\mathcal{D}_n^{[L]}$, i.e. $\lim_{\QQ\to\infty}B_n^{[L]}(\{\mathbf{k}\})=\mathcal{O}(\QQ^{\mathcal{D}_n^{[L]}})$. The integral measure and the power spectra contribute
\begin{align}
    \label{eq:bounding-measure}
    \int_{\mathbf{q}_1\cdots \mathbf{q}_L}\left(\widehat\rho_2(q_1)\cdots\widehat\rho_2(q_I)\right)^{-1}= \mathcal{O}\big( \QQ^{d(L-I)}\big)=\mathcal{O}\big(\QQ^{d(1-V)}\big)~.
\end{align}
To find the large-$\mathbf{q}$ behaviour of the vertices, we use the late-time scale invariance to shift the $\QQ$-dependence to the external momenta,
\begin{align}
     \widehat{\rho}_{n_v}(\{\mathbf{k}\},\{\QQ\mathbf{q}\})=\QQ^d\, \widehat{\rho}_{n_v}(\{\QQ^{-1}\mathbf{k}\},\{\mathbf{q}\})~.\label{scaleInvArgument}
\end{align}
If the vertex $v$ is not attached to any external legs, then this simply reduces to $\widehat{\rho}_{n_v}(\{\QQ\mathbf{q}\})=\QQ^d\, \widehat{\rho}_{n_v}(\{\mathbf{q}\})$ and all divergence is extracted from the integral. Let us denote this subset of vertices by $V_{\rm hard}$. Conversely for the non-trivial cases \eqref{scaleInvArgument}, which we denote by $V_{\rm soft}=V-V_{\rm hard}$, we see that scale invariance at the de Sitter boundary translates the problem of constraining the UV behaviour of Born loops to bounding the \emph{softness} of wavefunction coefficients.
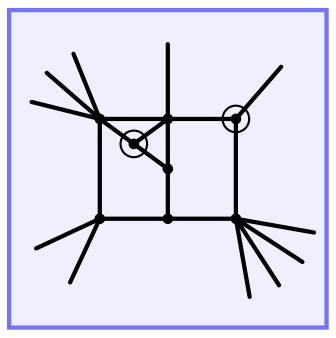
\begin{figure}[htp]
    \centering
\begin{tikzpicture}[baseline={([yshift=-.6ex]current bounding box.center)}, line cap=round,scale=1.5]
    \drawcorr; 
    \coordinate (T1) at (0,0);
    \coordinate (T2) at (1.0,0.5);
    \coordinate (T3) at (1.0,-0.5);
    \coordinate (V1) at (0.15,0);   
    \coordinate (V2) at (0.375,0);  
    \coordinate (C)  at (0.6,0);    
    \draw[prop] (T1) -- (V1);
    \draw[prop] (T2) -- (C);
    \draw[prop] (T3) -- (C);
    \draw[prop] (V2) -- (C);
    \node[vertex] (M1) at (V1){};
    \node[vertex] (M2) at (V2){};
    \node[vertex] (M)  at (C){};
    \draw[prop] (M1) to[out=60,  in=120,  looseness=1.0] (M2);
    \draw[prop] (M1) to[out=-60, in=-120, looseness=1.0] (M2);
\end{tikzpicture}\hspace{0.5em}%
$\begin{aligned}
V&=3\\
V_{\rm soft}&=3\\
V_{\rm hard}&=0
\end{aligned}$
\hspace{3em}
\begin{tikzpicture}[baseline={([yshift=-.6ex]current bounding box.center)}, line cap=round,scale=1.5]
    \drawcorr; 
    \coordinate (T1) at (0,0);
    \coordinate (T2) at (1.0,0.5);
    \coordinate (T3) at (1.0,-0.5);
    \coordinate (V1) at (0.15,0);   
    \coordinate (V2) at (0.375,0);  
    \coordinate (C)  at (0.6,0);    
    \draw[prop] (T1) -- (V1);
    \draw[prop] (T2) -- (C);
    \draw[prop] (T3) -- (C);
    \node[vertex] (M1) at (V1){};
    \node[vertex] (M2) at (V2){};
    \node[vertex] (M)  at (C){};
    \draw[prop] (M1) to[out=60,  in=120,  looseness=1.0] (M2);
    \draw[prop] (M1) to[out=-60, in=-120, looseness=1.0] (M2);
    \draw[prop] (M2) to[out=60,  in=120,  looseness=1.0] (M);
    \draw[prop] (M2) to[out=-60, in=-120, looseness=1.0] (M);
\end{tikzpicture}\hspace{0.5em}%
$\begin{aligned}
V&=3\\
V_{\rm soft}&=2\\
V_{\rm hard}&=1
\end{aligned}$\hspace{3em}%
\begin{tikzpicture}[scale=1.5,baseline={([yshift=-.6ex]current bounding box.center)}, line cap=round]
    \drawcorr; 
    \coordinate (V1) at (0.2,0.22);
    \coordinate (V2) at (0.5,0.22);
    \coordinate (V3) at (0.8,0.22);
    \coordinate (V4) at (0.8,-0.22);
    \coordinate (V5) at (0.5,-0.22);
    \coordinate (V6) at (0.2,-0.22);
    \coordinate (V7) at ($(V2)!0.5!(V5)$); 
    \coordinate (V8) at ($(V1)!0.5!(V7)$); 
    
    \foreach \ang in {112,139,166} \draw[prop] (V1) -- ++(\ang:0.31); 
    
    \draw[prop] (V2) -- (0.5,0.55);
    \draw[prop] (V3) -- (1.0,0.45);
    
    \foreach \ang in {-80,-57,-33,-10} \draw[prop] (V4) -- ++(\ang:0.35); 
    
    \foreach \ang in {205,245} \draw[prop] (V6) -- ++(\ang:0.31); 
    
    \draw[prop] (V1) -- (V2) -- (V3) -- (V4) -- (V5) -- (V6) -- cycle;
    \draw[prop] (V2) -- (V7) -- (V5);
    \draw[prop] (V1) -- (V8) -- (V7);
    \draw[prop] (V8) -- (V2);
    \foreach \p in {V1,V2,V3,V4,V5,V6,V7,V8} \node[vertex] at (\p){};
    \node[loopvertex] at (V3){};
    \node[loopvertex] at (V8){};
\end{tikzpicture}\hspace{0.5em}%
$\begin{aligned}
V&=8\\
V_{\rm soft}&=5\\
V_{\rm hard}&=3
\end{aligned}$
    \caption{Examples of Born loop diagrams with hard and soft vertices.}
    \label{fig:Vsoft-Vhard}
\end{figure}\\
As made evident in Fig.~\ref{fig:Vsoft-Vhard}, a Born diagram can have soft internal vertices if it is one-particle-reducible, as in the left figure with a single bubble. For the purposes of our bound, we can focus on 1PI diagrams for which the set of external vertices $V_{\rm ext}$ therefore coincides with the soft $V_{\rm soft}$. Moving forward we will use $V_{\rm ext}$ which in effect counts the wavefunction vertices whose soft limit determines the UV behaviour of the Born loop diagram.

Armed with this insight, our goal is to exploit the scaling with $\QQ$ of $\widehat{\psi}_n(\mathbf{p}_1,\ldots,\mathbf{p}_n)$ as a subset of the external momenta (corresponding to $\{\mathbf{k}\}$ above) are taken to be small when $\QQ\to\infty$. This is reminiscent of the classification of flat-space EFTs based on the single-leg softness of their scattering amplitudes $\lim_{p\to0} A(p)\sim \mathcal{O}(p^\sigma)$ where $\sigma$ is a non-negative \emph{soft factor} which characterises the theory~\cite{Adler:1964um,Cheung_2015,Cheung_2017}. Such theories are said to exhibit an \emph{ordinary} Adler zero if $\sigma$ is the expected softness from the Lagrangian's derivative structure (e.g. $(\del\phi)^4$ has $\sigma=1$), and an \emph{enhanced} or generalised Adler zero for $\sigma$ greater than expected (e.g. the Galileon $(\del \phi)^2(\del\del\phi)^n$ has $\sigma=2$ after adding all diagrams). For our study in de Sitter, in order to bound the Born loop divergences, we simply consider theories whose late-time wavefunctions exhibit a degree-$\sigma$ Adler zero\footnote{For $\sigma=0$, as in stochastic inflation or pure GR, naively one finds $B_n^{[L]}\leq \mathcal{O}(\xi^{+d})$ but one cannot take $\eta_0\to0$ without worrying about late-time divergences $\log(-k\eta_0)$ so our argument breaks down at \eqref{scaleInvArgument} (as seen in \eqref{finiteTimeNoScale}).} 
\begin{align}
    \label{eq:soft-wavefunction}
    \lim_{\xi \to\infty}\widehat{\psi}_n(\{\QQ^{-1}\mathbf{k}\},\{\mathbf{q}\})\leq \mathcal{O}\big(\QQ^{-\sigma}\big)~,\qquad \sigma\geq 1~,
\end{align}
without making assumptions of whether it is ordinary or enhanced. 

In order to determine the softness of a theory, the most basic approach is to examine the soft limit of individual external legs. The workhorse of this approach is the simple observation that, for the massless scalar in $d\geq2$, external legs of $\widehat\psi_n$ give a late-time bulk-to-boundary propagator with soft behaviour 
\begin{equation}
    \label{eq:massless-bulk-boundary}
   K_k(\eta) =-\frac{i \pi  2^{-d/2 }}{\Gamma (d/2)} (-k\eta)^{d/2 } H_{d/2 }^{(2)}(-k \eta )= 1+ \frac{(-k\eta)^2}{2 (d-2)}+\mathcal{O}\left((-k\eta)^{\min(4,d)}\right)
\end{equation}
which implies that derivatives $\del_i/a$ and $\del_t=\del_\eta/a$ act with (as exploited in e.g.~\cite{Jazayeri:2021fvk,Bittermann:2022nfh,Armstrong_2022})
\begin{equation}
\label{eq:soft-bulk-boundary}
\frac{-i\mathbf{k}_i}{a(\eta)} K_{k}(\eta)\approx i\mathbf{k}_i\eta H+...,\qquad \frac{\del_\eta}{a(\eta)} K_{k}(\eta)\approx -\frac{k^2\eta^2 H}{d-2}+...\ . 
\end{equation}
In $d=3$ this reduces to the familiar $K_k(\eta)=(1-i k\eta)e^{ik\eta}$ and so $\del_\eta K_k(\eta)= k^2\eta e^{ik\eta}\approx k^2\eta$. 
Clearly more care is needed for $d=2$, for which 
\begin{equation}
    K_k(\eta)=1+\frac{(-k\eta)^2}{4}\left(1-2\gamma_E-i\pi -2\log(\frac{-k\eta}{2})\right)+\mathcal{O}\left((-k\eta)^4\log(-k\eta)\right).
\end{equation}
Time derivatives now have the soft scaling $k^2\log(k)$, which is slightly less than $\sigma=2$. This will not affect any of our results, which hold for $d\geq2$. From the above observations, one can immediately identify classes of \emph{ordinary} soft scalar theories in dS$_{d+1}$ according to their late-time wavefunction coefficients:
\begin{itemize}
    \item $\mathbf{\sigma=1:}$ Derivatively coupled, shift-symmetric theories. An example is the EFT of inflation in the decoupling limit~\cite{Cheung:2007st,Green:2022slj,Du:2024soq} which has interactions $\dot\phi(\frac{\del_i}{a}\phi)^2$, $\dot\phi^3$, $(\frac{\del_i}{a}\phi)^4$, etc. Because such theories include operators like $(\frac{\del_i}{a}\phi)^4$ with a single spatial derivative acting on $\phi$, the leading softness of a generic wavefunction coefficient will be $\lim_{k\to0}\psi_n\sim\mathcal{O}(k)$.
    \item $\mathbf{\sigma=2:}$ Theories where interactions endow each field with at least one time derivative $\dot\phi$ or two spatial derivatives $\frac{\del_i^2}{a^2}\phi$, for example $\dot\phi^N$, $(\frac{\del_i^2}{a^2}\phi)^N$, etc.\footnote{We can safely switch $\del_i$ and $\nabla_i$ because the Christoffels give $\nabla_i\nabla_j\phi=\del_i\del_j\phi-a^2 H\delta_{ij}\dot\phi$ and $\dot\phi$ has $\sigma=2$.} Of course this excludes operators like $(\del_t\frac{\del_i}{a}\phi)^{2n}$ since time derivatives don't commute with $a(t)$. Unlike for the $\sigma=1$ simply soft case, it is not obvious that this class is closed under renormalisation. We will show that these theories in fact are so in Section \ref{sec:EFT-example}.
    \item $\mathbf{\sigma\geq3:}$ Theories with leading interactions like $(\frac{\del_i}{a}\dot\phi)^4, (\frac{\del_i^2}{a^2}\dot\phi)^3 ...$ and so on. 
\end{itemize}
Theories constructed in this way generically break boosts and---since they were specifically chosen to manifestly give their respective single-leg soft scaling---exhibit ordinary Adler zeros. To find which \emph{enhanced} theories have $\sigma=1,2,...$, one needs to enlarge the set of operators and consider Wess--Zumino terms. However, the single-scalar theories which are believed to be enhanced in dS have $m^2=\Delta(d-\Delta)\neq0$ \cite{Bonifacio:2018zex}: for instance the dS DBI and special galileon with $\Delta=4,5$ in $d=3$~\cite{Burrage:2011bt,Goon:2011qf,Bonifacio:2021mrf,Armstrong_2022}, whose enhanced soft limits have been checked at tree level at four points (six points for DBI), while candidate exceptional theories with $\Delta\geq6$~\cite{Du_2025} contain additional degrees of freedom. These tachyonic masses do not meet our assumption that the scalar was massless, which was important in deriving \eqref{eq:bounding-measure} at late times (for $\nu\neq d/2$ this limit is not finite). The study of these enhanced theories goes well beyond the scope of our current work, and we emphasise that our argument will just need an Adler zero with $\sigma\geq 1$, regardless of whether it is ordinary or enhanced. We refer to theories with $\sigma=1$ as `simply soft', those with $\sigma=2$ as `doubly soft' and so on.

From the outset, since the UV convergence of the Born loops is determined by the softness of the wavefunction coefficients \eqref{eq:soft-wavefunction}, we expect that greater $\sigma$ leads to better convergence. For example, we expect doubly soft theories to be tamer than their simply soft cousins. (We contrast this with finite-time or Minkowski expectation values in Appendix \ref{FLRWBoundsSection} where the derivatives only make the Born loop more divergent.) Henceforth we assume a massless scalar theory ($\nu=d/2$) with softness $\sigma\geq 1$ (ordinary or enhanced) as defined above. We can obtain a refined estimate of $\mathcal{D}_n^{[L]}$ by considering the multi-soft limits $\widehat{\psi}_n(\{\QQ^{-1}\mathbf{k}_1,\cdots, \QQ^{-1}\mathbf{k}_m\},\{\mathbf{q}\})$.
For single-scalar theories we consider, the multi-soft limit is factorisable, meaning that the $m$ external lines go soft separately as $ \widehat{\psi}_n\sim \mathcal{O}(\QQ^{-\sigma m})$. The only exception is when two or more soft external lines flow into a single internal line with spatial momentum $\mathbf{s}=\sum_{i}\mathbf{k}_i$ which is then forced to go soft by momentum conservation.  This line is associated with a bulk-to-bulk propagator $G_s(\eta_1,\eta_2)$ which roughly factorises into two bulk-to-boundary propagators $K_s(\eta_{1})K_s(\eta_2)$ as $(-s\eta_2)\to0$, where we have chosen the soft external momenta $\mathbf{k}_i$ to flow into the vertex at $\eta_1$. 
In Appendix \ref{app:soft-exchange} we discuss the exact factorisation and show that, no matter the derivative structure of the theory, wavefunction coefficients are bounded by the softness
\begin{equation}    
    \label{eq:refined-wf-bound}
    \widehat{\psi}_n(\{\QQ^{-1}\vk_1,\ldots ,\QQ^{-1}\vk_m\},\{\mathbf{q}\})\leq\mathcal{O}\big(\xi^{-\min(\sigma m,d)}\big)
\end{equation}
in the above multi-soft limit in $d\geq 2$ spatial dimensions. In particular, the soft exchange contribution always scales like $\QQ^{-d}$ at late times. We emphasise that this refined bound now includes all 1PI and 1PR \emph{wavefunction diagrams} but will still only apply to 1PI Born diagrams. If multiple exchanges are present, then one can recursively apply this multi-soft analysis but the leading contribution will be \eqref{eq:refined-wf-bound}.

Combining with \eqref{eq:bounding-measure} \& \eqref{scaleInvArgument} we immediately arrive at\footnote{One can of course derive a sharper upper bound by considering the softness $\sigma_v$ for each vertex separately.}
\begin{equation}
   \mathcal{D}_n^{[L]}\leq d(1-V)+\sum_{v\in V} d-\sum_{v\in V_{\rm ext}}\min(\sigma m_v,d)=
   d-\sum_{v\in V_{\rm ext}}\min(\sigma m_v,d) ~,\label{ClassicalLoopsUVDivboundRaw}
\end{equation}
where we have applied the refined bound \eqref{eq:refined-wf-bound} for $v\in V_{\rm ext}=V_{\rm soft}$. For $V_{\rm ext}=1$ the absence of tadpoles actually promotes this to $\mathcal{D}_n^{[L]}\leq d-\min(\sigma n,d+\sigma)$ as explained in Appendix~\ref{app:counting}. In general we can tighten this with straightforward counting (see Appendix~\ref{app:counting}) which finally gives an upper bound on the superficial degree of UV divergence for a 1PI Born diagram with $n$ external legs and $L$ Born loops 
\begin{keyeqn}
    \begin{align}
    \label{eq:final-refined-bound}
    \mathcal{D}_n^{[L]}\leq\begin{cases}
        -d & \sigma > d~,\\ 
        -\min(\sigma,\, \sigma \bar{n}-d) & \sigma \leq d~,\\ 
    \end{cases}
    \end{align}
\end{keyeqn}
where 
\begin{equation}
    \bar{n}=\begin{cases}
        2\lceil n/2\rceil & \text{parity-inv. ordinary}\ \sigma=1~,\\
        n & \text{otherwise}.
    \end{cases}
\end{equation}
In words, we round $n$ up to the nearest even number $2\lceil n/2 \rceil$ if the theory is ordinary $\sigma=1$ and is parity-invariant. We see that the bound is insensitive to the number of Born loops $L$. To arrive at this result we studied the 1PI Born diagrams $B_n^{[L]}$ made of late-time renormalised wavefunction coefficients $\widehat\psi_n$ of a theory which we assumed to be a single massless scalar with Adler zeros $\sigma\geq 1$ in the Bunch--Davies vacuum of dS$_{d+1}$ (with $d\geq2$), and we dropped tadpole contributions. We illustrate the bound in Table \ref{table:bounds} for $\sigma=1,2$. 

This superficial degree can be used to predict that Born loops are UV-convergent when $\sigma>d$, whereas when $\sigma\leq d$ they are convergent if $\sigma\bar{n}>d$. But, because this is an upper bound, we cannot guarantee $\sigma\bar{n}\leq d $ always correctly diagnoses a UV divergence and an even stronger bound may be available on a case-by-case basis. Some technical comments are in order:
\begin{itemize}
    \item For ordinary theories there is a subtlety about $d=2$ as explained above, whereby a leg with a time derivative now contributes $\QQ^{-2}\log\QQ$ instead of $\QQ^{-2}$. Our bound still holds away from the marginal log divergence ($\sigma\bar{n}= d$) since the extra log cannot undo a power of $\QQ$, whereas when the bound predicts a $\log\QQ$ it may be enhanced to $\log^2\QQ$.
    \item We remark the interesting consequence that, since $\sigma\bar{n}$ is even for $\sigma=1,2$, there can only be a leading log divergence in even $d$. In odd $d$ the log can still follow, say, a linear divergence (if present) but there is no universal/scheme independent Born divergence for shift symmetric theories which is unaccompanied by power laws. This is reminiscent of trace anomalies of a $d$-dimensional boundary which arise only for even $d$.
    \item As is standard in the study of multi-loop diagrams, if there are nested subdiagrams which have their own divergent loops (for example a propagator bubble \eqref{eq:1PR-examples}), then we assume that these have already been accounted for by counterterms as described in Section \ref{OriginSection}.
    \item Our upper bound was obtained by looking at the superficial degree of divergence $\mathcal{D}_n^{[L]}$ in the uniform UV limit where $q_a\to \infty$ simultaneously for every loop momentum $a=1,...,L$. The previous point about subdiagrams does not account for non-uniform \emph{subdivergences} where only a subset of non-nested loop momenta are hard. We believe that our bound still holds in a non-uniform UV limit to the extent that, according to the scale invariance argument \eqref{scaleInvArgument}, a non-uniform limit is simply another type of multi-soft limit from the perspective of wavefunction coefficients.
\end{itemize}
With those disclaimers out of the way, our most important conclusion is that in $d=3$ all $n\geq 2$ Born loops in at least doubly soft theories ($\sigma\geq2$) are UV-convergent, while all $n\geq 3$ Born loops in ordinary shift-symmetric theories ($\sigma=1$) are UV-convergent. Therefore, doubly soft theories are \emph{Born-finite} in $d=3$ whereas for ordinary shift-symmetric theories, one need only renormalise the $n=2$ Born loop divergences (the rest will be wavefunction loop renormalisation). This means that the wavefunction formalism in the context of renormalisation, as presented here, is still quite compatible with shift-symmetric theories, including the EFT of inflation.\footnote{For the $d=3$ EFT of inflation, our explicit calculations find no universal log Born divergence in $B_2^{[1]}$.} 

\definecolor{negTwo}{RGB}{220,220,220} \definecolor{negOne}{RGB}{238,238,238} \definecolor{zero}{RGB}{255,255,255} \definecolor{firstOne}{RGB}{243,223,223} \definecolor{firstTwo}{RGB}{230,190,190} \definecolor{firstThree}{RGB}{218,158,158} \definecolor{firstFour}{RGB}{205,125,125} \definecolor{firstFive}{RGB}{193,93,93} \definecolor{firstSix}{RGB}{180,60,60} \definecolor{secondOne}{RGB}{246,231,231} \definecolor{secondTwo}{RGB}{236,206,206} \definecolor{secondThree}{RGB}{227,182,182} \definecolor{secondFour}{RGB}{218,158,158} \definecolor{secondFive}{RGB}{208,133,133} \definecolor{secondSix}{RGB}{199,109,109} \definecolor{secondSeven}{RGB}{189,84,84} \definecolor{secondEight}{RGB}{180,60,60} \newcommand{\diagcell}{ \begin{tikzpicture}[baseline=(current bounding box.center)] \path[use as bounding box] (0,0) rectangle (1,0.6); \draw (0,0.6) -- (1,0); \node[anchor=south west,inner sep=1.5pt] at (0,0) {$d$}; \node[anchor=north east,inner sep=1.5pt] at (1,0.6) {$n$}; \end{tikzpicture} } \newcommand{\dmTwo}{\cellcolor{negTwo}-2} \newcommand{\dmOne}{\cellcolor{negOne}-1} \newcommand{\dZero}{\cellcolor{zero}0} \newcommand{\faOne}{\cellcolor{firstOne}1} \newcommand{\faTwo}{\cellcolor{firstTwo}2} \newcommand{\faThree}{\cellcolor{firstThree}3} \newcommand{\faFour}{\cellcolor{firstFour}4} \newcommand{\faFive}{\cellcolor{firstFive}\color{white}5} \newcommand{\faSix}{\cellcolor{firstSix}\color{white}6} \newcommand{\sbOne}{\cellcolor{secondOne}1} \newcommand{\sbTwo}{\cellcolor{secondTwo}2} \newcommand{\sbThree}{\cellcolor{secondThree}3} \newcommand{\sbFour}{\cellcolor{secondFour}4} \newcommand{\sbFive}{\cellcolor{secondFive}5} \newcommand{\sbSix}{\cellcolor{secondSix}6} \newcommand{\sbSeven}{\cellcolor{secondSeven}\color{white}7} \newcommand{\sbEight}{\cellcolor{secondEight}\color{white}8} \newcommand{\bdmTwo}{\cellcolor{negTwo}\mathbf{-2}} \newcommand{\bdmOne}{\cellcolor{negOne}\mathbf{-1}} \newcommand{\bsbOne}{\cellcolor{secondOne}\mathbf{1}} \newcommand{\thickboundary}{\vrule width 0.8pt} \newcommand{\thickhhline}[1]{ \noalign{\global\arrayrulewidth=0.8pt} \hhline{#1} \noalign{\global\arrayrulewidth=0.4pt} } 
\begin{table}[htbp] 
    \centering \setlength{\arraycolsep}{4pt} \resizebox{\textwidth}{!}{$ \begin{array}{c@{\qquad}c} \text{\bfseries Adler zero ($\sigma=1$)} & \text{\bfseries Double Adler zero ($\sigma=2$)} \\[4pt] \begin{array}{|@{}c@{}|rrrrrrrrr|} \hline \diagcell & 2 & 3 & 4 & 5 & 6 & 7 & 8 & 9 & 10 \\ \hline 2 & \multicolumn{1}{r!{\thickboundary}}{\dZero} & \dmOne & \dmOne & \dmOne & \dmOne & \dmOne & \dmOne & \dmOne & \dmOne \\ \mathbf{3} & \multicolumn{1}{r!{\thickboundary}}{\bsbOne} & \bdmOne & \bdmOne & \bdmOne & \bdmOne & \bdmOne & \bdmOne & \bdmOne & \bdmOne \\ \thickhhline{~~|--|~~~~~~} 4 & \sbTwo & \dZero & \multicolumn{1}{r!{\thickboundary}}{\dZero} & \dmOne & \dmOne & \dmOne & \dmOne & \dmOne & \dmOne \\ 5 & \sbThree & \sbOne & \multicolumn{1}{r!{\thickboundary}}{\sbOne} & \dmOne & \dmOne & \dmOne & \dmOne & \dmOne & \dmOne \\ \thickhhline{~~~~|--|~~~~} 6 & \sbFour & \sbTwo & \sbTwo & \dZero & \multicolumn{1}{r!{\thickboundary}}{\dZero} & \dmOne & \dmOne & \dmOne & \dmOne \\ 7 & \sbFive & \sbThree & \sbThree & \sbOne & \multicolumn{1}{r!{\thickboundary}}{\sbOne} & \dmOne & \dmOne & \dmOne & \dmOne \\ \thickhhline{~~~~~~|--|~~} 8 & \sbSix & \sbFour & \sbFour & \sbTwo & \sbTwo & \dZero & \multicolumn{1}{r!{\thickboundary}}{\dZero} & \dmOne & \dmOne \\ 9 & \sbSeven & \sbFive & \sbFive & \sbThree & \sbThree & \sbOne & \multicolumn{1}{r!{\thickboundary}}{\sbOne} & \dmOne & \dmOne \\ \thickhhline{~~~~~~~~|--|} 10 & \sbEight & \sbSix & \sbSix & \sbFour & \sbFour & \sbTwo & \sbTwo & \dZero & \multicolumn{1}{r!{\thickboundary}}{\dZero} \\ \hline \end{array} & \begin{array}{|@{}c@{}|rrrrrrrrr|} \hline \diagcell & 2 & 3 & 4 & 5 & 6 & 7 & 8 & 9 & 10 \\ \hline \multicolumn{1}{|@{}c@{}!{\thickboundary}}{2} & \dmTwo & \dmTwo & \dmTwo & \dmTwo & \dmTwo & \dmTwo & \dmTwo & \dmTwo & \dmTwo \\ \multicolumn{1}{|@{}c@{}!{\thickboundary}}{\mathbf{3}} & \bdmOne & \bdmTwo & \bdmTwo & \bdmTwo & \bdmTwo & \bdmTwo & \bdmTwo & \bdmTwo & \bdmTwo \\ \thickhhline{~|-|~~~~~~~~} 4 & \multicolumn{1}{r!{\thickboundary}}{\dZero} & \dmTwo & \dmTwo & \dmTwo & \dmTwo & \dmTwo & \dmTwo & \dmTwo & \dmTwo \\ 5 & \multicolumn{1}{r!{\thickboundary}}{\faOne} & \dmOne & \dmTwo & \dmTwo & \dmTwo & \dmTwo & \dmTwo & \dmTwo & \dmTwo \\ \thickhhline{~~|-|~~~~~~~} 6 & \faTwo & \multicolumn{1}{r!{\thickboundary}}{\dZero} & \dmTwo & \dmTwo & \dmTwo & \dmTwo & \dmTwo & \dmTwo & \dmTwo \\ 7 & \faThree & \multicolumn{1}{r!{\thickboundary}}{\faOne} & \dmOne & \dmTwo & \dmTwo & \dmTwo & \dmTwo & \dmTwo & \dmTwo \\ \thickhhline{~~~|-|~~~~~~} 8 & \faFour & \faTwo & \multicolumn{1}{r!{\thickboundary}}{\dZero} & \dmTwo & \dmTwo & \dmTwo & \dmTwo & \dmTwo & \dmTwo \\ 9 & \faFive & \faThree & \multicolumn{1}{r!{\thickboundary}}{\faOne} & \dmOne & \dmTwo & \dmTwo & \dmTwo & \dmTwo & \dmTwo \\ \thickhhline{~~~~|-|~~~~~} 10 & \faSix & \faFour & \faTwo & \multicolumn{1}{r!{\thickboundary}}{\dZero} & \dmTwo & \dmTwo & \dmTwo & \dmTwo & \dmTwo \\ \hline \end{array} \end{array} $} 
    \caption{Upper bounds on the UV divergence of Born loops at $n$ points in $(d+1)$-dimensional de Sitter space for a soft theory with $\sigma\leq d$ at late times $\eta_0\to0$. Entries are the superficial degree of divergence $\mathcal{D}_n^{[L]}=-\min(\sigma,\sigma\bar{n}-d)$ taken from \eqref{eq:final-refined-bound} where $\bar{n}$ assumes parity for $\sigma=1$. The border line marks the potentially UV-divergent cases (\textcolor{secondEight}{dark red}) and UV-convergent cases (\textcolor{gray}{grey}). The marginal cases in white allow for a log divergence. In bold we highlighted $d=3$ for which all $n\geq 3$ ($n\geq 2$) Born loops are UV-convergent for soft theories with $\sigma=1$ ($\sigma=2$).} 
    \label{table:bounds}
\end{table}

\subsection{Examples and non-examples}
\label{sec:examples}

To illustrate our bound, we will calculate in $d=3$ several leading Born loops $B_n^{[1](0)}$ coming from the wavefunction coefficients of two interactions: $\dot\phi^3$ as a doubly soft convergent example and, since simply soft cubic interactions turn out to be subtle (discussed in the next section), $(\frac{\partial_i}{a}\phi)^4$ for which $B_2^{[1](0)}(k)$ is the first divergent non-example. Then we will revisit $\dot\phi^3$ but for $\eta_0<0$ as another non-example.

\subsubsection*{\texorpdfstring{$\dot\phi^3$ at late times $\eta_0\to0$}{dotphi3 at late time}}
This is an example of a theory with leading softness $\sigma=2$, so from \eqref{eq:final-refined-bound} we expect all Born loops to be UV-convergent. We will focus on the leading terms in $B_2^{[1]}(k)$ and $B^{[1]}_3(\vk_1,\vk_2,\vk_3)$,
\begin{align}
    B_2^{[1](0)}(k)&=\begin{tikzpicture}[baseline={([yshift=-.6ex]current bounding box.center)}, line cap=round]
            \drawcorr;
            \draw[prop] (0,0) -- (1,0);
            \node[vertex] (M) at (0.5,0) {};
            \draw[prop] (M) to[out=40, in=140, loop, looseness=30] (M);
        \end{tikzpicture}+\begin{tikzpicture}[baseline={([yshift=-.6ex]current bounding box.center)}, line cap=round]
            \drawcorr
            \node[vertex] (M1) at (1/4, 0) {};
            \node[vertex] (M2) at (3/4, 0) {};
            \draw[prop] (0,0)  -- (M1);
            \draw[prop] (M2)   -- (1,0);
            \draw[prop] (M1) to[out=60,  in=120,  looseness=1.0] (M2);
            \draw[prop] (M1) to[out=-60, in=-120, looseness=1.0] (M2);
        \end{tikzpicture}~,\qquad
        B_3^{[1](0)}(\{\vk\})=
        \begin{tikzpicture}[baseline={([yshift=-.6ex]current bounding box.center)}, line cap=round]
            \drawcorr;
            \coordinate (T1) at (0,0);
            \coordinate (T2) at (1.0,0.5);
            \coordinate (T3) at (1.0,-0.5);
            \coordinate (T1half) at (0.3,0);
            \coordinate (T2half) at (0.8,0.25);
            \coordinate (T3half) at (0.8,-0.25);
            \draw[prop] (T1) -- (T1half);
            \draw[prop] (T2) -- (T2half);
            \draw[prop] (T3) -- (T3half);
            \draw[prop] (T1half) -- (T2half) -- (T3half) -- (T1half);
            \node[vertex] at (T1half){};
            \node[vertex] at (T2half){};
            \node[vertex] at (T3half){};
        \end{tikzpicture}+\begin{tikzpicture}[baseline={([yshift=-.6ex]current bounding box.center)}, line cap=round]
            \drawcorr; 
            \coordinate (T1) at (0,0);
            \coordinate (T2) at (1.0,0.5);
            \coordinate (T3) at (1.0,-0.5);
            \coordinate (C) at (0.6,0);
            \draw[prop] (T1) -- (C);
            \draw[prop] (T2) -- (C);
            \draw[prop] (T3) -- (C);
            \node[vertex] (M) at (C){};
            \draw[prop] (M) edge[out=80, in=170, loop, looseness=30] (M);
        \end{tikzpicture}+
        \begin{tikzpicture}[baseline={([yshift=-.6ex]current bounding box.center)}, line cap=round]
            \drawcorr;
            \coordinate (T1) at (0,0);
            \coordinate (T2) at (1.0,0.5);
            \coordinate (T3) at (1.0,-0.5);
            \coordinate (T1a) at (0.15,0);
            \coordinate (C) at (0.6,0);
            \draw[prop] (T1) -- (T1a);
            \draw[prop] (T2) -- (C);
            \draw[prop] (T3) -- (C);
            \node[vertex] (M) at (C){};
            \node[vertex] (M1) at (T1a){};
            \draw[prop] (M1) to[out=60,  in=120,  looseness=1.0] (M);
            \draw[prop] (M1) to[out=-60, in=-120, looseness=1.0] (M);
        \end{tikzpicture}~.
\end{align}
For $B_2^{[1](0)}(k)$ the relevant tree-level wavefunction coefficients are\footnote{Note the slight difference in $\psi_4^{(0)}$ from~\cite{Jain:2025maa} since here we are including all channels. In particular, the $s$-channel ($\mathbf{k}+\mathbf{q}$) and $t$-channel ($\mathbf{k}-\mathbf{q}$) add together under the $\mathbf{q}$ integral, while the $u$-channel is a tadpole.} (ignoring $H$ and the coupling)
\begin{subequations}
    \begin{align}
        \psi_3^{(0)}(\vk_1,\vk_2,\vk_3)&=\frac{2k_1^2 k_2^2 k_3^2}{(k_1+k_2+k_3)^3}=\frac{2k_1^2 k_2^2 k_3^2}{k_T^3}~,\\
        \psi_4^{(0)}(\vk,\vq,-\vq,-\vk)&=	- \frac{k^4 q^4}{4}\left[\frac{3}{(k+q)^5}+\frac{2 \left(3 k+q'+3 q\right)}{(k+q)^3 \left(k+q'+q\right)^3}+\frac{16 q'}{\left(k+q'+q\right)^6}\right]~,
    \end{align}
\end{subequations}
where $k_T\equiv k_1+k_2+k_3$ and $\vq'\equiv\mathbf{k}+\mathbf{q}$.
Note the double Adler zeros: $\psi_3^{(0)}(\vk,\vq,-\vq')\sim \mathcal{O}(k^2)$ and $\psi_4^{(0)}(\vk,\vq,-\vq,-\vk)\sim \mathcal{O}(k^4)$ as $k\to 0$. Note also that $\psi_4^{(0)}(\vk,\vq,-\vq,-\vk)\sim \mathcal{O}(q^{-1})$ as $q\to \infty$. Using these wavefunctions as vertices and recalling the Born propagator is $-1/\rho_2^{(0)}(q)=\frac{1}{2} q^{-3}$, it is straightforward to extract the UV behaviour of the Born loops as $q\to \infty$:
\begin{subequations}
\label{phidotcube2ptExamples}
    \begin{align}
        \begin{tikzpicture}[baseline={([yshift=-.6ex]current bounding box.center)}, line cap=round]
            \drawcorr;
            \draw[prop] (0,0) -- (1,0);
            \node[vertex] (M) at (0.5,0) {};
            \draw[prop] (M) to[out=40, in=140, loop, looseness=30] (M);
        \end{tikzpicture}
        &=\frac{1}{2\left(-\rho_2^{(0)}(k)\right)^2}\int_{\mathbf{q}} \frac{\rho_4^{(0)}(\vk,\vq,-\vq,-\vk)}{\left(-\rho_2^{(0)}(q)\right)}=k^{-2}\int\d^3 q \ \mathcal{O}(q^{-4})~,\\
        \begin{tikzpicture}[baseline={([yshift=-.6ex]current bounding box.center)}, line cap=round]
            \drawcorr
            \node[vertex] (M1) at (1/4, 0) {};
            \node[vertex] (M2) at (3/4, 0) {};
            \draw[prop] (0,0)  -- (M1);
            \draw[prop] (M2)   -- (1,0);
            \draw[prop] (M1) to[out=60,  in=120,  looseness=1.0] (M2);
            \draw[prop] (M1) to[out=-60, in=-120, looseness=1.0] (M2);
        \end{tikzpicture}
        &=\frac{1}{2\left(-\rho_2^{(0)}(k)\right)^2}\int_{\vq}\frac{\rho_3^{(0)}(\vk,\vq,-\vq')\rho_3^{(0)}(\vq',-\vq,-\vk)}{\left(-\rho_2^{(0)}(q)\right)\left(-\rho_2^{(0)}(q')\right)}=k^{-2}\int\d^3q\ \mathcal{O}(q^{-4})~.
    \end{align}
\end{subequations}
We find that the UV-scaling of these results exactly saturates the $n=2$ bound of \eqref{eq:final-refined-bound} and is UV-convergent. Similarly for $B_3^{[1]}(\vk_1,\vk_2,\vk_3)$ we have 
\begin{align}
    \begin{tikzpicture}[baseline={([yshift=-.6ex]current bounding box.center)}, line cap=round]
        \drawcorr;
        \coordinate (T1) at (0,0);
        \coordinate (T2) at (1.0,0.5);
        \coordinate (T3) at (1.0,-0.5);
        \coordinate (T1half) at (0.3,0);
        \coordinate (T2half) at (0.8,0.25);
        \coordinate (T3half) at (0.8,-0.25);
        \draw[prop] (T1) -- (T1half);
        \draw[prop] (T2) -- (T2half);
        \draw[prop] (T3) -- (T3half);
        \draw[prop] (T1half) -- (T2half) -- (T3half) -- (T1half);
        \node[vertex] at (T1half){};
        \node[vertex] at (T2half){};
        \node[vertex] at (T3half){};
    \end{tikzpicture}
    &=(k_1 k_2 k_3)^{-1}\int\d^3 q\  \mathcal{O}(q^{-6})~,\\
    \begin{tikzpicture}[baseline={([yshift=-.6ex]current bounding box.center)}, line cap=round]
            \drawcorr; 
            \coordinate (T1) at (0,0);
            \coordinate (T2) at (1.0,0.5);
            \coordinate (T3) at (1.0,-0.5);
            \coordinate (C) at (0.6,0);
            \draw[prop] (T1) -- (C);
            \draw[prop] (T2) -- (C);
            \draw[prop] (T3) -- (C);
            \node[vertex] (M) at (C){};
            \draw[prop] (M) edge[out=80, in=170, loop, looseness=30] (M);
    \end{tikzpicture}
    &=\frac{k_1}{k_2 k_3 k_T^3}\int\d^3 q\  \mathcal{O}(q^{-5})+\text{2 perms.}~,\label{eq:examples-3pt-octopus}\\
    \begin{tikzpicture}[baseline={([yshift=-.6ex]current bounding box.center)}, line cap=round]
        \drawcorr;
        \coordinate (T1) at (0,0);
        \coordinate (T2) at (1.0,0.5);
        \coordinate (T3) at (1.0,-0.5);
        \coordinate (T1a) at (0.15,0);
        \coordinate (C) at (0.6,0);
        \draw[prop] (T1) -- (T1a);
        \draw[prop] (T2) -- (C);
        \draw[prop] (T3) -- (C);
        \node[vertex] (M) at (C){};
        \node[vertex] (M1) at (T1a){};
        \draw[prop] (M1) to[out=60,  in=120,  looseness=1.0] (M);
        \draw[prop] (M1) to[out=-60, in=-120, looseness=1.0] (M);
    \end{tikzpicture}
    &=\frac{k_1}{k_2 k_3 k_T^3}\int\d^3 q\  \mathcal{O}(q^{-5})+\text{2 perms.}~,
\end{align}
again all being UV-convergent and exactly saturating their respective bounds in  \eqref{ClassicalLoopsUVDivboundRaw} with $\{m_v\}=\{1,1,1\}$, $m=n=3$ (since $V_{\rm ext}=1$) and $\{m_v\}=\{1,2\}$. Only the triangle does not saturate the common $n=3$ bound \eqref{eq:final-refined-bound}.

\subsubsection*{\texorpdfstring{$(\frac{\partial_i}{a}\phi)^4$ at late times $\eta_0\to0$}{delphi4 at late time}}
For this quartic theory the leading Born loops are
\begin{align}
    B_2^{[1](0)}(k)
    &=
    \begin{tikzpicture}[baseline={([yshift=-.6ex]current bounding box.center)}, line cap=round]
            \drawcorr;
            \draw[prop] (0,0) -- (1,0);
            \node[vertex] (M) at (0.5,0) {};
            \draw[prop] (M) to[out=40, in=140, loop, looseness=30] (M);
        \end{tikzpicture}\,,\qquad
        B_4^{[1](0)}(\{\vk\})
        =
        \begin{tikzpicture}[baseline={([yshift=-.6ex]current bounding box.center)}, line cap=round]
            \drawcorr; 
            \coordinate (L1) at (0,0.5);
            \coordinate (L2) at (0,-0.5);
            \coordinate (R1) at (1.0,0.5);
            \coordinate (R2) at (1.0,-0.5);
            \coordinate (C) at (0.5,0);
            \draw[prop] (R1) -- (C) -- (L2);
            \draw[prop] (L1) -- (C) -- (R2);
            \draw[prop] (C) to[out=50, in=130, loop, looseness=30, min distance=8mm] (C);
            \node[vertex] at (C) {};
        \end{tikzpicture}
+\left[\,
        \begin{tikzpicture}[baseline={([yshift=-.6ex]current bounding box.center)}, line cap=round]
            \drawcorr
            \coordinate (L1) at (0,0.5);
            \coordinate (L2) at (0,-0.5);
            \coordinate (R1) at (1.0,0.5);
            \coordinate (R2) at (1.0,-0.5);
            \node[vertex] (M1) at (1/4, 0) {};
            \node[vertex] (M2) at (3/4, 0) {};
            \draw[prop] (L1)  -- (M1);
            \draw[prop] (L2)  -- (M1);
            \draw[prop] (M2)   -- (R1);
            \draw[prop] (M2)   -- (R2);
            \draw[prop] (M1) to[out=60,  in=120,  looseness=1.0] (M2);
            \draw[prop] (M1) to[out=-60, in=-120, looseness=1.0] (M2);
        \end{tikzpicture} + (s\leftrightarrow t)+(s\leftrightarrow u)\right]
\end{align}
For $B_2^{[1](0)}$ we need the contact wavefunctions
\begin{equation}
    \psi_4^{(0)}(\vk,\vq,-\vq,-\vk)=\frac{k^2 \lambda  q^2 \left(2 \cos^2\theta_{kq}+1\right) \left(5 k^4+25 k^3 q+43 k^2 q^2+25 k q^3+5 q^4\right)}{4 (k+q)^5}.
\end{equation}
where $\vk\cdot\vq =k q \cos\theta_{kq}$. Clearly this goes like $k^2\mathcal{O}(q)$ as $q\to \infty$, while the more general version appearing in the $\mathbf{k}_s=\mathbf{k}_1+\mathbf{k}_2$ channel of $B_4^{[1](0)}$ bubble is
\begin{equation}    
    \label{eq:complicated-psi4}
    \begin{aligned}
    \lim_{q\to\infty}\psi_4^{(0)}(\vk_1,\vk_2,\vq,-\vq-\vk_s)&=\Big[k_1^2 \left(2 \cos\theta_{1q}^2+1\right)+k_2^2 \left(2 \cos\theta_{2q}^2+1\right)\\
    &\qquad -2 k_s \cos\theta_{sq}(k_1\cos\theta_{1q}+k_2\cos\theta_{2q}) -k_s^2\Big]\mathcal{O}(q)~.
    \end{aligned}
\end{equation}
Therefore we find that the power spectrum gets the UV-divergent contribution 
\begin{equation}
    \label{eq:problematicClassical}
    \begin{tikzpicture}[baseline={([yshift=-.6ex]current bounding box.center)}, line cap=round]
        \drawcorr;
        \draw[prop] (0,0) -- (1,0);
        \node[vertex] (M) at (0.5,0) {};
        \draw[prop] (M) to[out=40, in=140, loop, looseness=30] (M);
    \end{tikzpicture}
    =\frac{1}{2\left(-\rho_2^{(0)}(k)\right)^2}\int_{\mathbf{q}} \frac{\rho_4^{(0)}(\vk,\vq,-\vq,-\vk)}{\left(-\rho_2^{(0)}(q)\right)}=k^{-4}\int\d^3 q \ \mathcal{O}(q^{-2}),
\end{equation}
which is exactly the linear behaviour which saturates the bound \eqref{eq:final-refined-bound} for $(d,\sigma,n)=(3,1,2)$. Meanwhile for the trispectrum, focussing on the $s$-channel and approximating the rather complicated kinematic prefactor due to \eqref{eq:complicated-psi4}, the leading UV contribution is
\begin{equation}
    \begin{aligned}
    \begin{tikzpicture}[baseline={([yshift=-.6ex]current bounding box.center)}, line cap=round]
            \drawcorr
            \coordinate (L1) at (0,0.5);
            \coordinate (L2) at (0,-0.5);
            \coordinate (R1) at (1.0,0.5);
            \coordinate (R2) at (1.0,-0.5);
            \node[vertex] (M1) at (1/4, 0) {};
            \node[vertex] (M2) at (3/4, 0) {};
            \draw[prop] (L1)  -- (M1);
            \draw[prop] (L2)  -- (M1);
            \draw[prop] (M2)   -- (R1);
            \draw[prop] (M2)   -- (R2);
            \draw[prop] (M1) to[out=60,  in=120,  looseness=1.0] (M2);
            \draw[prop] (M1) to[out=-60, in=-120, looseness=1.0] (M2);
    \end{tikzpicture}
    &=\frac{1}{2(-1)^6}\int_{\vq}\frac{\rho_4^{(0)}(\vk_1,\vk_2,\vq,-\vq-\vk_s)\rho_4^{(0)}(\vk_3,\vk_4,-\vq,\vq+\vk_s)}{\rho_2^{(0)}(k_1)\rho_2^{(0)}(k_2)\rho_2^{(0)}(k_3)\rho_2^{(0)}(k_4)\rho_2^{(0)}(q)\rho_2^{(0)}(\abs{\vq+\vk_s})}\\
    &\sim (k_1 k_2 k_3 k_4)^{-3}(k_1k_2)^1(k_3k_4)^1\int d^3q\ \mathcal{O}(q^{-4})
    \end{aligned}
\end{equation}
which has $\{m_v\}=\{2,2\}$ and saturates the bound \eqref{eq:final-refined-bound} as expected. Similarly one finds
\begin{equation}
    \label{eq:examples-4pt-octopus}
    \begin{tikzpicture}[baseline={([yshift=-.6ex]current bounding box.center)}, line cap=round]
            \drawcorr; 
            \coordinate (L1) at (0,0.5);
            \coordinate (L2) at (0,-0.5);
            \coordinate (R1) at (1.0,0.5);
            \coordinate (R2) at (1.0,-0.5);
            \coordinate (C) at (0.5,0);
            \draw[prop] (R1) -- (C) -- (L2);
            \draw[prop] (L1) -- (C) -- (R2);
            \draw[prop] (C) to[out=50, in=130, loop, looseness=30, min distance=8mm] (C);
            \node[vertex] at (C) {};
        \end{tikzpicture}\sim \int d^3q\ \mathcal{O}(q^{-4})~.
\end{equation}

In fact, in $d=3$, the diagram \eqref{eq:problematicClassical} is the only UV-divergence at one-Born-loop $B_n^{[1](0)}$ for shift-symmetric theories. Although one may expect the bubble diagram like \eqref{phidotcube2ptExamples} from the ordinary $\sigma=1$ operator $\dot\phi(\frac{\del_i}{a}\phi)^2$ to produce a UV divergence, it turns out that the contact diagram $\psi_3^{(0)}$ goes like $\mathcal{O}(k^2)$ in the single soft leg limit which reduces the degree of divergence by 2. However, this does not mean that a theory whose leading operator is $\dot\phi(\frac{\del_i}{a}\phi)^2$ has $\sigma=2$ since, as we discuss in Appendix \ref{app:cubic}, this enhanced softness \emph{does not hold} for higher wavefunction coefficients. An additional detail is that the operator itself leads to $(\frac{\del_i}{a}\phi)^4$ after the Legendre transform to the Hamiltonian picture, and so a theory with  $\dot\phi(\frac{\del_i}{a}\phi)^2$ does in fact lead to \eqref{eq:problematicClassical} but indirectly.

\subsubsection*{\texorpdfstring{$\dot\phi^3$ at finite time $\eta_0<0$}{dotphi3 at finite time}}
This is a non-example that illustrates the importance of the late-time limit in our assumptions which underpin the bound \eqref{eq:final-refined-bound}. Take the doubly soft theory $\dot\phi^3$ for instance; when computed at a finite endpoint $\eta_0<0$, the 3-point wavefunction coefficient takes the form
\begin{align}
    \psi_3^{(0)}(\vk_1,\vk_2,\vk_3;\eta_0)&=\frac{k_1^2 k_2^2 k_3^2}{k_T^3}\frac{2-2ik_T\eta_0-k_T^2\eta_0^2}{(1-i k_1\eta_0)(1-i k_2\eta_0)(1-i k_3\eta_0)}~.
\end{align}
It still possesses a doubly-soft limit i.e. $\psi_3^{(0)}(\vk,\vq,-\vq';\eta_0)\sim k^2$, $k\to 0$, but the existence of an extra conformally dimensionful parameter $\eta_0$ invalidates the scale-invariance argument \eqref{scaleInvArgument} since
\begin{align}
    \label{finiteTimeNoScale}
    \psi_3^{(0)}(\vk,\QQ \vq,-\QQ \vq';\eta_0)=\QQ^3\psi_3^{(0)}(\QQ^{-1} \vk,\vq,-\vq';\QQ \eta_0)\neq \QQ^3\psi_3^{(0)}(\QQ^{-1} \vk,\vq,-\vq';\eta_0)~,
\end{align}
meaning that we cannot use soft limits to constrain hard limits. In fact, it diverges in the UV as
$\psi_3^{(0)}(\vk,\vq,-\vq';\eta_0)\sim \eta_0^2 q^3/[(1-i q\eta_0)(1-i q'\eta_0)]$, $q\to \infty$, where the denominator is irrelevant since they are always pairwise canceled by the finite-time power spectrum $\rho_2^{(0)}(q)\propto q^{3}/(1+q^2\eta_0^2)$. Consequently, the Born loop $B_2^{[1](0)}$ can develop UV divergences that depend on the endpoint $\eta_0$,
\begin{align}
    \begin{tikzpicture}[baseline={([yshift=-.6ex]current bounding box.center)}, line cap=round]
        \drawcorr;
        \node[vertex] (M1) at (1/4, 0) {};
        \node[vertex] (M2) at (3/4, 0) {};
        \draw[prop] (0,0)  -- (M1);
        \draw[prop] (M2)   -- (1,0);
        \draw[prop] (M1) to[out=60,  in=120,  looseness=1.0] (M2);
        \draw[prop] (M1) to[out=-60, in=-120, looseness=1.0] (M2);
    \end{tikzpicture}&=\int\d^3 q \left[\eta_0^4\Big(k^{-2}\mathcal{O}(q^{0})+k^{-1}\mathcal{O}(q^{-1})\Big)+\eta_0^2\Big(k^{-2} \mathcal{O}(q^{-2})+k^{-1} \mathcal{O}(q^{-3})\Big)+k^{-2} \mathcal{O}(q^{-4})\right]~.
\end{align}
As the endpoint tends to the de Sitter boundary $\eta_0\to 0$, the UV divergent pieces vanish and the last term survives and matches the scaling of \eqref{phidotcube2ptExamples} (though the coefficient is slightly different due to non-commuting limits of $q\to \infty$, $\eta_0\to0$). This agrees with our physical intuition in Fig.~\ref{classicalLoopsPhysPic}.

\subsection{Double-checking doubly soft}
\label{sec:EFT-example}
We have learned that, in de Sitter, the UV divergence of Born loops is bounded by \eqref{eq:final-refined-bound} for soft theories with $\sigma\geq 1$.  While the bound holds for both enhanced and ordinary soft theories, it would be nice to have a concrete ordinary example which is Born-finite. For simplicity we will therefore consider the class of theories which are \emph{explicitly} doubly soft, i.e. have an ordinary $\sigma=2$. We saw the criterion for a single interaction to have $\sigma=2$ is that fields must be endowed with (at least) one time derivative or (at least) two spatial derivatives. Therefore we shall consider such a single-field boost-breaking theory which is explicitly doubly soft in dS$_{d+1}$:
\begin{equation}
    \label{eq:doubly-EFT}
    \mathcal{L}_{\rm doub}[\phi]=\sqrt{-g}\left[\frac{1}{2}\dot\phi^2-\frac{1}{2}\left(\frac{\del_i}{a}\phi\right)^2-\sum_{m+n\geq 3}^{\infty}\frac{\lambda_{n,m}}{n!m!\Lambda_{\rm EFT}^{\alpha_{n,m}}}\dot\phi^n\left(\frac{\del_i^2}{a^2}\phi\right)^m+\mathrm{higher\ deriv.}\right]
\end{equation}
where $\lambda_{n,m}$ are dimensionless couplings, $\alpha_{n,m}=\frac{d+1}{2}(n+m-2)+m$ and $\Lambda_{\rm EFT}$ is a placeholder EFT scale. For a proper discussion of naturalness and power counting in a theory with broken boosts we refer the reader to~\cite{Grall_2020}. Here we are just interested in showing that we stay within the class \eqref{eq:doubly-EFT}, rather than exploring the hierarchy between the different operators, and so we keep a naive power counting with $\Lambda_{\rm EFT}$.  
The EFT of inflation in the decoupling limit does not belong to this class of theories since both $\dot{\phi}^3$ and $\dot{\phi}(\frac{\del_i}{a}\phi)^2$ are generally present, and in particular  $\dot\phi(\frac{\del_i}{a}\phi)^2$ (along  with $(\frac{\del_i}{a}\phi)^4$, etc) is tied to the sound speed $c_s$ by non-linearly realised time diffeomorphisms. In this subsection we are instead answering the question: are other (spectator) EFTs solely equipped with doubly soft operators like $\dot{\phi}^3$ radiatively stable? 

In $d=2,3$, our bound \eqref{eq:final-refined-bound} predicts this $\sigma=2$ theory should be Born-finite to all orders at $\eta_0\to0$. This would be violated if $\mathcal{L}_{\rm doub}[\phi]$ generates an explicitly $\sigma=1$ interaction from bulk loops, which would reduce the leading soft power unless there is some fortunate enhancement. (Our bound implies that $\sigma=2$ Born loops present no UV divergences in $d=2,3$, and hence \emph{any divergence} in $\psi_n^{(\ell)}$ must generate counterterms since they cannot be miraculously cancelled by the Born rule, even if they are analytic in $k_T$.)

However, by construction, the explicitly doubly soft criterion means each interaction in $\mathcal{L}_{\rm doub}[\phi]$ is invariant under $\phi\mapsto \phi+c+\mathbf{b}\cdot \mathbf{x}$ which is a polynomial shift symmetry \cite{Griffin_2013,Griffin_2015} sometimes called `dipole/fracton' symmetry.\footnote{We thank Enrico Pajer for pointing out this class.} The kinetic term is invariant up to a spatial derivative. Because this is a linear transformation of the field, the path integral measure in $\Psi[\varphi]$ is also invariant such that, provided one is using a symmetry-preserving regulator like dim reg, the renormalised wavefunctional $\widehat\Psi[\varphi]$ must satisfy the Ward identity (see e.g.~\cite[Ch. 16]{Weinberg:1996kr})
\begin{equation}
    0=\int \d^dx\ (c+\mathbf{b}\cdot \mathbf{x})\frac{\delta \log\widehat\Psi[\varphi]}{\delta \varphi(\mathbf{x})}~.  
\end{equation}
In momentum space this reads, using $\delta \varphi_{\vk}/\delta \varphi(\mathbf{x})=e^{-i\vk\cdot \mathbf{x}}$,
\begin{equation}
    0=(2\pi)^d\int \d^dk\ \delta^{(d)}(\vk)(c-i\mathbf{b}\cdot\nabla_{\vk})\frac{\delta \log\widehat\Psi[\varphi]}{\delta \varphi_{\vk}}
\end{equation}
such that, since $c$ and $\mathbf{b}$ are independent, we find for wavefunction coefficients
\begin{equation}
    \lim_{\mathbf{k}\to0}\widehat\psi_n(\vk,\ldots)=0~,\qquad \lim_{\mathbf{k}\to0}\nabla_{\vk} \widehat\psi_n(\vk,\ldots)=0~,
\end{equation}
which is precisely the $\sigma=2$ Adler zero \eqref{eq:soft-wavefunction}. We therefore expect loops will \emph{not} generate ordinary $\sigma=1$ operators like $\dot\phi(\frac{\del_i}{a}\phi)^2$ since the Ward identity is not anomalous. We will now confirm this by examining bulk loops in $\psi_n^{(\ell)}(\eta_0\to0)$ generated by the bare theory \eqref{eq:doubly-EFT} in perturbation theory, which will make clear that no operators from the ordinary shift-symmetric $\sigma=1$ class are required as counterterms. 

\subsubsection{Closure under renormalisation}
For the renormalisation of bulk loops, it is sufficient to look at 1PI diagrams contributing to a bare wavefunction $\psi_n^{(\ell)}(\{\mathbf{k}_a\})$ for $a=1,..,n$. The external legs each give a bulk-to-boundary propagator $K_k(\eta)$ which for the massless scalars we consider is \eqref{eq:massless-bulk-boundary} and in $d=3$ reduce to the familiar $K_k(\eta)=(1-i k\eta)e^{ik\eta}$. Such diagrams with arbitrary topology with an arbitrary number of loops but which are made of doubly soft vertices from our theory \eqref{eq:doubly-EFT} have external legs which \emph{all} scale quadratically in the soft limit as seen in \eqref{eq:soft-bulk-boundary}. (Except in $d=2$ where $\del_t \sim k^2\log k$, but this won't affect our argument.) This is true for each external leg separately so the bare wavefunctions $\psi_n^{(\ell)}(\{\vk_a\})$ in a theory with explicitly doubly soft interactions must scale as $\mathcal{O}(k_a^2)$ in the single-soft limit for each $a=1,..,n$ independently, i.e. $\mathcal{O}(\prod_a^nk_a^2$). 
(Because we consider 1PI diagrams, the special soft behaviour of the exchange diagram considered in Appendix \ref{app:soft-exchange} does not enter.)

Meanwhile tree diagrams containing putative ordinary operator counterterms must (by rotational invariance) have at least two legs, which we denote by $\overline{\vk}_a$ coming with a single spatial derivative $\del_i$ associated with $(\overline{\vk}_a)_i K_{\overline{k}_a}(\eta)$. The leading $1$ in  \eqref{eq:massless-bulk-boundary} thus implies the counterterm diagram scales linearly in at least two of the $k_{a}$ in the single-soft limit. Therefore, diagram-by-diagram in perturbation theory, any divergences arising from wavefunction loops of the theory \eqref{eq:doubly-EFT} may not be renormalised by such operators whose contact tree wavefunction coefficients exhibit a simple Adler zero ($\sigma=1$).

There is an exception to the above argument when considering counterterms for $\psi_3^{(\ell)}$, since all shift-symmetric, rotation-invariant cubic operators can produce an enhanced contact $\psi_3^{(0)}$ due to Bose symmetry and momentum conservation. We explain the origin of this kinematic enhancement in Appendix \ref{app:cubic} and show that it fails to happen when the cubic vertex is part of a larger diagram. Since counterterms are expected to accompany their divergence in sub-diagrams, the two cannot have different kinematic scaling and so this rules out simply soft cubic operators as counterterms for $\mathcal{L}_{\rm doub}[\phi]$. For example, in $d=3-\epsilon$ we show in the Appendix that the doubly soft operator $\frac{\lambda_{3,0}}{\Lambda_{\rm EFT}^2}\dot\phi^3\subset \mathcal{L}_{\rm doub}[\phi]$ generates the one-loop divergence
\begin{equation}
    \label{eq:triangle-divergence}
    \psi_3^{(1)}\big|_{1/\epsilon}=\frac{1}{\epsilon}\frac{\lambda_{3,0}^3}{\Lambda_{\rm EFT}^6}\frac{H^3k_1^2k_2^2k_3^2}{64\pi^2k_T^7}
\Big[5\sum k_i^4-12\sum_{i\ne j}k_i^3k_j+158\sum_{i<j}k_i^2k_j^2+188\,k_1k_2k_3k_T\Big]
\end{equation}
which, from a tree level calculation like \eqref{app:cubic-start}, can be fully removed by the counterterms
\begin{gather}
    \frac{\Lambda_{\rm EFT}^6}{\lambda_{3,0}^3}\frac{\Delta \mathcal{L}_{\rm doub}[\phi]}{\sqrt{-g}}=c_1\dot\phi^3+c_2\dot\phi\left(\frac{\del_i}{a}\dot\phi\right)^2+c_3\dot\phi\left(\frac{\del_i^2}{a^2}\dot\phi\right)^2+c_4\dot\phi^2\frac{\del_i^4}{a^4}\dot\phi\, ,\\
    c_1=-\frac{25H^4}{768\pi^2\epsilon},\quad 
    c_2=-\frac{7H^2}{192\pi^2\epsilon},\quad 
    c_3=-\frac{1}{768\pi^2\epsilon},\quad 
    c_4=-\frac{1}{2560\pi^2\epsilon}\, .
\end{gather}
As previously mentioned, the Hubble scale spoils the usual power counting argument `irrelevant only generate less relevant' for a massless EFT in dim reg.
To summarise, $\mathcal{L}_{\rm doub}[\phi]$ does not generate $\dot\phi(\frac{\del_i}{a}\phi)^2$ or $\frac{\del_i^2}{a^2}\phi(\frac{\del_i}{a}\phi)^2$ and so there is no risk of further generating ordinary $\sigma=1$ operators like $(\frac{\del_i}{a}\phi)^4$. 

We must also check whether our non-renormalisation argument survives when introducing a regulator for the bulk loops. Since the discussion above only relied on the soft scaling of $K_k(\eta)$ for any $d$ given by \eqref{eq:massless-bulk-boundary}, we can simply use dim reg $d=3-\epsilon$ which reproduces the $k^2$ scaling exactly at finite $\epsilon$. (The spurious $d=2$ singularity is resolved once one includes the higher order terms.) One could worry about the contribution of a diagram's internal details, like loops, to the overall scaling in $k_a$ but it is sufficient to examine the scaling of external legs alone for the following reason. Since we are already assuming the theory is soft and \emph{IR-finite}, and the Bunch--Davies initial condition precludes folded singularities, the loop integrals cannot reduce the scaling of a doubly soft operator by introducing a singular behaviour $k_a^{-1}$. (This is because the absence of folded/collinear singularities allows the soft limit and integration to commute.)

In conclusion, theories of the form \eqref{eq:doubly-EFT} with explicitly doubly soft $\psi_n(\{\vk_a\})\sim \mathcal{O}(\prod_a^n k_a^2)$ are radiatively protected from the ordinary shift-symmetric sector in de Sitter at late times.\\

We quickly highlight two extensions of our scope which evade this argument. Firstly, at finite time $\eta_0<0$ we expect even the $\sigma=2$ wavefunction coefficients to produce divergent Born loops. Therefore, although it is less interesting to ask if they are radiatively stable at finite $\eta_0$, they may generically mix with $\sigma=1$ vertices but with counterterms proportional to $\eta_0/\epsilon$. Secondly, although similar to non-renormalisation arguments previously made in flat space~\cite{de_Rham_2014,Goon_2016,P_eu_il_2019}, the softness mechanism \eqref{eq:soft-bulk-boundary} is specific to de Sitter. In Minkowski, where time and spatial derivatives are equally soft, power counting in dimensional regularisation already
guarantees that loops only generate operators with at least four additional derivatives, so the leading boost-breaking interactions $\dot\phi^a(\del_i\phi)^{2b}$ are not renormalised at all, while loops can trade time derivatives for spatial gradients among the \emph{higher-derivative} operators~\cite{Grall_2020}. This means that $\dot\phi^3$ and $\dot\phi(\del_i\phi)^2$ can be tuned separately. In de Sitter, $H$ provides a scale that potentially allows counterterms with fewer (or the same number of) derivatives, and it is the softness of the bulk-to-boundary propagators \eqref{eq:soft-bulk-boundary} that prevents $\dot\phi(\partial_i\phi/a)^2$ from being generated.

\section{Summary and outlook}\label{SummarySection}
We have studied loop divergences that appear in the Born rule in the Schrödinger picture of quantum field theory, with a focus on the techniques especially relevant to computing expectation values $B_n$ in cosmology.  

With a flat-space toy model whose interactions adiabatically decouple, we verified the intuition that Born loops carry UV divergences when bulk interactions persist until the observation time $\eta_0$. This allowed us to renormalise these divergences for a simple quartic model in flat space, in which we found that all the Born loop UV divergences can be removed by counterterms localised at $\eta_0$. We found that the logarithmic divergences could be removed by local Hermitian boundary generators, which turned out to be equivalent to a field redefinition, while (odd) power laws are scheme-dependent artefacts.

This illustrates that the usual UV divergences in the bulk (carried by wavefunction coefficients $\psi_n$) are qualitatively different from those arising in the Born rule. In particular this suggests that renormalising the intermediate wavefunction coefficients is not only convenient (in order to study their properties) but may carry the more physically interesting content of renormalisation usually probed by asymptotic observables like scattering amplitudes, which are famously insensitive to boundary terms and field redefinitions.

For de Sitter EFTs with ordinary softness $\sigma \leq d$ we found that the Born loops $B_n^{[L]}$ may have UV divergences only if $\sigma\bar{n}\leq d$, while if $\sigma>d$ they are always convergent. For $d=3$, this means that shift-symmetric theories ($\sigma=1$) only present divergences in the Born rule when computing the power spectrum, while `doubly soft' theories ($\sigma=2$) such as $\dot\phi^3$ are fully Born-finite. Clearly the situation is not so bad for $\sigma=1$ theories for which our renormalisation perspective is quite compatible. At the very least, this justifies the importance of studying the late-time wavefunction coefficients for soft theories in dS. In particular, we argued that ordinary doubly soft theories are radiatively stable in the sense that they do not generate simply shift-symmetric operators at the level of the late-time wavefunction coefficients. Our Born loop bound exposed two interesting facts, namely the factorisation of the soft exchange in de Sitter, as well as the feature that shift-symmetric cubic operators such as $\dot\phi(\frac{\del_i}{a}\phi)^2$ are sometimes doubly soft. \\

We believe our work opens up several interesting further questions which we now discuss.

\begin{itemize}
    \item \textbf{Interpretation.} One could ask: what does it \emph{mean} that the Born rule introduces time-localised loop divergences which can be removed by a field redefinition? An intuitive interpretation is that an observer in quantum mechanics cannot perform an infinitely precise measurement which, in quantum \emph{field} theory, manifests itself as a UV divergence. As previously demonstrated by Symanzik~\cite{Symanzik:1981wd} for $\lambda \phi^4$, the latter demands a dressing of the operator or state in order to project onto a more sensible measurement (Dirichlet) subspace of the field eigenbasis which gives a finite expectation value.
    
    \item \textbf{Other renormalisation schemes.} We adopted the perspective that one should generically renormalise bulk wavefunction coefficients themselves before carrying out the Born integral. This has the main advantage that one can study these intermediate objects, for example to uncover loop-level consequences of physical principles such as unitarity~\cite{Jain:2025maa,Farren:2026hao} and locality~\cite{Salcedo:2022aal,Lee:2023kno}. In the context of primordial cosmology, this is not strictly necessary if one only ever directly measures (presumably) late-time expectation values. In flat-space QFT, neither finite-time correlators nor wavefunctions are genuine observables and renormalisation is thus only performed for their asymptotics where adiabatic decoupling occurs. Either way, it would be interesting to compare different renormalisation perspectives or `schemes' when dealing with the Born rule for QFT.

    \item \textbf{Beyond quantum averaging.} In the most general case, expectation values are calculated using the Born rule $\langle \mathcal{O}(t)\rangle=\Tr[\hat{\rho} \  \hat{\mathcal{O}}(t)]$ for a possibly mixed initial state $\hat{\rho}$, and a quantum system which is possibly open or chaotic (see~\cite{Pajer:2026fuo} for a recent pedagogical review). In our work, the Born rule over the probability distribution introduces loops because $\abs{\Psi}^2$ is generically non-Gaussian. At first glance, because the integral is only over spatial field configurations $\int \mathcal{D}\varphi(\mathbf{x})$, it is mathematically identical to the calculation of classical field theoretic loops such as equilibrium thermodynamic systems or even the EFT of galaxies and large scale structure (LSS)~\cite{Pajer:2013jj}. In both cases there is non-linearity and fluctuations in a random field, but in the latter case loops arise due to non-linearity and \emph{classical} uncertainty---experimental ignorance warrants averaging over initial conditions, stochastic evolution, or ergodic ensembles---and the variance of the random fields is controlled by classical emergent notions like $k_BT$ thermal fluctuations. In contrast we assumed a pure initial vacuum ($\hat{\rho}=\ket{\Omega}\bra{\Omega}$), unitary deterministic time evolution (under which $\hat{\rho}$ remained pure, and only its diagonal affects field correlators $B_n$) and hence no classical uncertainty such that the fluctuations underlying the Born loops are \emph{quantum}. Although it is true that the IR contributions of the leading Born loops with tree wavefunctions $B_n^{[L](0)}$ as $\eta_0\to0$ can be interpreted as the fluctuations of a populated random superhorizon mode which left the horizon long ago ~\cite{Cespedes:2023aal,Assassi:2012et,van_der_Meulen_2007,Polarski_1996}, we hesitate to call those loops ``classical'' because their variance remains proportional to $\hbar$ (as we saw in Section \ref{sec:QvsC-loops}). We believe all Born loops $B_n^{[L](\ell)}$ as described in our standard set-up are just as quantum in origin as the bulk wavefunction loops $\psi_n^{(\ell)}$.
    Moreover, these additional classical sources of uncertainty could contribute to UV divergences in the more general Born rule described above. For example, in the Schwinger--Keldysh formalism for an open quantum system, these uncertainties lead to genuinely classical loops (which survive as $\hbar\to0$ or $\phi_a\to0$) made of vertices with a single advanced field~\cite{Aarts_1998,van_der_Meulen_2007}. It would be interesting to expand on the work relating the two formalisms~\cite{Palma:2026qgn}, in particular studying the UV/IR loop divergences and attributing them to both quantum and classical fluctuations keeping explicit $\hbar$, $k_B T$, etc may provide some new insights. Given that in the long-term the study of loops in $\langle \mathcal{O}(t)\rangle$ for a general quantum system will continue to make contact with other genuinely classical loops mentioned above, we hope that the name ``Born'' loops can prevent possible confusion and remove ambiguity. 

    \item \textbf{Soft EFTs in de Sitter.} In bounding the UV divergences of late-time Born loops in de Sitter, we were naturally led to consider theories which have a definite softness $\lim_{k\to0} \psi_n(k)\sim \mathcal{O}(k^\sigma)$ at the level of late-time wavefunction coefficients. For the massless, boost-breaking scalar in dS with action $\mathcal{L}_{\rm doub}[\phi]$, which is explicitly $\sigma=2$, the softness is protected by the comoving fracton symmetry $\phi\mapsto\phi+c+\mathbf{b}\cdot\mathbf{x}$ for constants $c,\ \mathbf{b}$---not to be confused with the covariant dipole shift symmetry employed in~\cite{hinterbichler2025partiallymasslesssuperconductor}.  One can think of our kinematic analysis of the diagrammatic expansion as the `softness' approach (e.g.~\cite{Cheung_2015}) to constructing the theory $\mathcal{L}_{\rm doub}$ where in particular we relied on the restriction to ordinary $\sigma=2$ operators. It would be interesting to see what Born-finite theories are available when including enhanced Wess--Zumino terms and to further formulate this in the complementary algebraic classification approach (e.g.~\cite{Grall:2020ibl,Bonifacio:2018zex,Cheung_2017,du2024softtheoremsboostlessamplitudes,Pajer_2019}).

    \item \textbf{EFT of Inflation.} We now better understand renormalisation in the wavefunction formalism for shift-symmetric theories (like the EFT of Inflation Goldstone $\pi$ in the decoupling limit), where our bounds imply only the power spectrum's Born rule involves UV divergences. It would be interesting to compare this approach with the complete in-in computation but with a momentum cut-off, in contrast with the scheme-independent results of~\cite{Braglia:2025cee}. More generally, in single-field inflation, it is known that curvature modes are conserved to all orders since they are only additively renormalised by operators that decay at late times~\cite{Assassi:2012et}. It is also interesting to study the superhorizon dynamics~\cite{Fiore:2026ivs} and the higher-order operator mixing~\cite{Beneke:2026ksj} from an adiabatic decoupling perspective. Meanwhile, our bound does not hold for the curvature perturbation $\zeta$ and the graviton since they have $\sigma=0$; their soft limits are fixed by consistency relations that relate $\psi_{n+1}$ to $\psi_n$~\cite{Maldacena:2002vr,Creminelli:2004yq,Hinterbichler:2013dpa,Pimentel:2013gza}, so only a combination of wavefunction coefficients exhibits an Adler zero. At late times the difference between $\zeta$ and $-H\pi$ is a local non-linear relation at the measurement time, i.e.\ a boundary field redefinition of the type generated by $\Theta$, and the leading consistency-relation terms can be removed by a change to physical coordinates~\cite{Pajer:2013ana,Cabass:2016cgp}. It would be interesting to see whether a suitably subtracted notion of softness (of the combination of $\psi_n$'s), together with a diff-invariant boundary dressing, extends our bound to $\zeta$ and gravitons.

    \item \textbf{Massive fields, gauge fields and gravity.} We have only considered massless scalars so far but the methodology appears general. We expect more structures to emerge when the mass and spin are taken into account. It is known, for instance, that Born loops can intertwine with wavefunction loops and introduce non-trivial corrections to the anomalous dimension of gauge fields and gravitons, leading to anomalous Ward identities in late-time CFT correlators~\cite{Sleight:2025dmt,Ankur:2026ylr,Baumann:2026lnt}. It is thus interesting to extend our Born-loop analysis to the massive sector and the spinning sector, perhaps also under different boundary conditions (see~\cite{Adamo:2026dkh} for an interesting recent example).
\end{itemize}

\paragraph{Acknowledgements.} We would like to thank Daniel Baumann, Thomas Colas, Scott Melville, Nathan Meurrens, Enrico Pajer, Andrea F. Sanfilippo, David Stefanyszyn, and Dong-Gang Wang for helpful discussions and useful comments on the draft. X.T. has been supported by STFC consolidated grant ST/T000694/1, ST/X000664/1, and by the European Union (ERC, UNIVERSE+, 101118787). A.F. is supported by the Robert Gardiner and Helen Stone awards of the Cambridge Trust. All main results were derived by the human authors. AI was used for literature search, proofreading our manuscript, checking calculations and for generating figures. AI also helped with the integral in Appendix \ref{app:cubic}. 



\appendix

\newpage
\section{Details of the Born loops bound}
\label{app:details-bound}

\subsection{Soft exchange in de Sitter}
\label{app:soft-exchange}

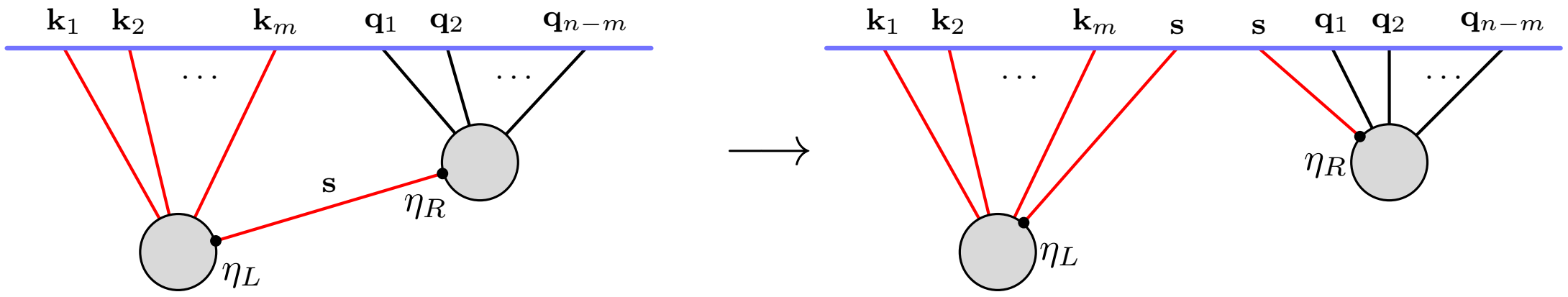
\begin{figure}[htp]
    \centering
    \begin{minipage}[h]{0.4\textwidth}
    \begin{tikzpicture}[line cap=round,
    blob/.style={circle, draw, line width=0.6pt, fill=gray!30, minimum size=7mm, inner sep=0pt},
    vertex/.style={circle, fill=black, minimum size=3pt, inner sep=0pt},scale=1.5]
    \useasboundingbox (-0.35,-1.45) rectangle (3.6,0.75);
    \coordinate (B1) at (0.7,-0.95);
    \coordinate (B2) at (2.55,-0.4);
    \draw[prop,red] (B1) -- (0.0,0.3);
    \draw[prop,red] (B1) -- (0.4,0.3);
    \draw[prop,red] (B1) -- (1.3,0.3);
    \node at (0.85,0.12) {\scriptsize$\cdots$};
    \draw[prop] (B2) -- (1.95,0.3);
    \draw[prop] (B2) -- (2.35,0.3);
    \draw[prop] (B2) -- (3.2,0.3);
    \node at (2.775,0.12) {\scriptsize$\cdots$};
    \node[blob] (BL) at (B1) {};
    \node[blob] (BR) at (B2) {};
    \draw[prop,red] (BL) -- coordinate[pos=0] (VL) coordinate[pos=1] (VR)
        node[midway,above,black] {\scriptsize$\mathbf s$} (BR);
    \node[blobvertex] at (VL) {};
    \node[blobvertex] at (VR) {};
    \node[anchor=north west, inner sep=1pt] at (BL.-10)  {\small$\eta_L$};
    \node[anchor=north east, inner sep=1pt] at (BR.225) {\small$\eta_R$};
    \draw[reheatContour, line width=1.2pt] (-0.35,0.3) -- (3.6,0.3);
    \node[above] at (0.0,0.3)  {\scriptsize$\mathbf k_1$};
    \node[above] at (0.4,0.3)  {\scriptsize$\mathbf k_2$};
    \node[above] at (1.3,0.3)  {\scriptsize$\mathbf k_m$};
    \node[above] at (1.95,0.3) {\scriptsize$\mathbf q_1$};
    \node[above] at (2.35,0.3) {\scriptsize$\mathbf q_2$};
    \node[above] at (3.2,0.3)  {\scriptsize$\mathbf q_{n-m}$};
    \end{tikzpicture}
    \end{minipage}
    {\Large$\longrightarrow$}
    \begin{minipage}[h]{0.4\textwidth}
    \begin{tikzpicture}[line cap=round,scale=1.5]
    \useasboundingbox (-0.35,-1.45) rectangle (4.15,0.75);
    \coordinate (B1) at (0.7,-0.95);
    \coordinate (B2) at (3.1,-0.4);
    \draw[prop,red] (B1) -- (0.0,0.3);
    \draw[prop,red] (B1) -- (0.4,0.3);
    \draw[prop,red] (B1) -- (1.3,0.3);
    \node at (0.85,0.12) {\scriptsize$\cdots$};
    \draw[prop] (B2) -- (2.75,0.3);
    \draw[prop] (B2) -- (3.1,0.3);
    \draw[prop] (B2) -- (3.8,0.3);
    \node at (3.45,0.12) {\scriptsize$\cdots$};
    \node[blob] (BL) at (B1) {};
    \node[blob] (BR) at (B2) {};
    \draw[prop,red] (BL) -- coordinate[pos=0] (VL) (1.8,0.3);
    \draw[prop,red] (BR) -- coordinate[pos=0] (VR) (2.3,0.3);
    \node[blobvertex] at (VL) {};
    \node[blobvertex] at (VR) {};
    \node[anchor=north west, inner sep=1pt] at (BL.20)  {\small$\eta_L$};
    \node[anchor=north east, inner sep=1pt] at (BR.160) {\small$\eta_R$};
    \draw[reheatContour, line width=1.2pt] (-0.35,0.3) -- (4.15,0.3);
    \node[above] at (0.0,0.3)  {\scriptsize$\mathbf k_1$};
    \node[above] at (0.4,0.3)  {\scriptsize$\mathbf k_2$};
    \node[above] at (1.3,0.3)  {\scriptsize$\mathbf k_m$};
    \node[above] at (1.8,0.3)  {\scriptsize$\mathbf s$};
    \node[above] at (2.3,0.3)  {\scriptsize$\mathbf s$};
    \node[above] at (2.75,0.3) {\scriptsize$\mathbf q_1$};
    \node[above] at (3.1,0.3)  {\scriptsize$\mathbf q_2$};
    \node[above] at (3.8,0.3)  {\scriptsize$\mathbf q_{n-m}$};
    \end{tikzpicture}
    \end{minipage}
    \caption{Factorisation of the exchange contribution to $\widehat\psi_n$ where all soft legs lie on one side in the soft limit where $k_i$ are small, i.e. $(-k_i\eta_R)\to 0$ and $(-s\eta_R)\to0$. Red propagators are soft.}
    \label{fig:factorisation}
\end{figure}

In this section we expand on the details of the factorisation of a contribution to the multi-soft limit ${\psi}_n(\{\QQ^{-1}\mathbf{k}_1,\cdots, \QQ^{-1}\mathbf{k}_m\},\{\mathbf{q}\})$ in which some subset $2\leq \tilde{m}\leq m$ of the $m$ soft legs add to a spatial momentum $\mathbf{s}=\sum_{i=1}^{\tilde{m}}\mathbf{k}_i$ flowing through an internal bulk-to-bulk propagator $G_s(\eta_L,\eta_R)$ which is then forced to go soft. Let us first focus on the simplest case $\tilde{m}=m$ where all soft external legs are on the same side of the exchange, such that $G_s(\eta_L,\eta_R)$ connects the vertex at $\eta_L$ with the $m$ soft legs with $\mathbf{k}_i$ to the vertex at $\eta_R$ with $(n-m)$ other `hard' legs with $\mathbf{q}_a$ (see Fig.~\ref{fig:factorisation}). We will see that this contribution dominates over $\tilde{m}<m$.

It has been established in the literature~\cite{Arkani-Hamed:2018kmz,Baumann:2020dch,Bittermann:2022nfh,Jazayeri:2021fvk} that the partial energy limit $E_L\equiv s+\sum_i k_i\to0$, which subsumes our soft limit, admits the factorisation known as a `flat-space limit'
\begin{equation}
    \label{app:flat-space-limit}
    \lim_{k_i,s\to0}{\psi}_n(\{\mathbf{k}\},\mathbf{s},\{\mathbf{q}\})\sim \frac{A_{m+1}\times \tilde{\psi}_{n-m+1}}{E_L}
\end{equation}
where $A_{m+1}(\mathbf{k}_i,\mathbf{s})$ is a Lorentz-invariant Minkowski scattering amplitude for dS invariant theories and $\tilde{\psi}_{n-m+1}(\mathbf{q}_a,s)$ is a `shifted' wavefunction coefficient. For our purposes, we would instead like to determine the factorisation in terms of other wavefunction coefficients. This is because our assumption about Adler zeros $\sigma\geq1$ pertains directly to $\psi_n$ instead of $A_n$ and, more importantly, we readily consider boost-breaking theories.
\\
Explicitly, we seek the factorisation of
\begin{equation}
    \label{app:wf_full}
    \begin{aligned}
     \lim_{k_i,s\to0}{\psi}_n(\{\mathbf{k}\},\mathbf{s},\{\mathbf{q}\})&= \lim_{k_i,s\to0}\int_{\eta_L,\eta_R}\left(\cdots\mathscr{D}_L K_s(\eta_L)\right)\times\left[\frac{\mathscr{D}_L\mathscr{D}_R G_s(\eta_L,\eta_R)}{\mathscr{D}_L K_s(\eta_L)\mathscr{D}_R K_s(\eta_R)}\right]\left( \mathscr{D}_R K_{s}(\eta_R)\cdots\right)
    \end{aligned}
\end{equation}
where we remain agnostic about the structure attached to $\mathbf{k}_i$ and $\mathbf{q}_a$ (grey blobs in Fig.~\ref{fig:factorisation}), and have deliberately left schematic the derivative structure of the bulk vertices (black dots in Fig.~\ref{fig:factorisation}) at $\eta_L$ and $\eta_R$ for now. We introduced the ratio
\begin{equation}
    \label{app:ratio}
    R_s(\eta_L,\eta_R)\equiv \left[\frac{\mathscr{D}_L\mathscr{D}_RG_s(\eta_L,\eta_R)}{\mathscr{D}_LK_s(\eta_L)\mathscr{D}_RK_s(\eta_R)}\right]
\end{equation}
which admits factorisation if the time dependence factorises in $\lim_{s\to 0}R_s(\eta_L,\eta_R)$. Recalling the form of the late-time, Dirichlet bulk-to-bulk propagator
\begin{equation}
    \label{app:bulk-bulk}
    G_s(\eta_L,\eta_R)=-2iP(s)\left[K_s(\eta_L) \Im K_s(\eta_R)\theta(\eta_R-\eta_L)+K_s(\eta_R) \Im K_s(\eta_L)\theta(\eta_L-\eta_R)\right],
\end{equation}
we see that factorisation requires the soft limit to pick out a specific time ordering, for which one may naively expect the ratio to be the late-time power spectrum, $R_s(\eta_L,\eta_R)\sim P(s)$, whereby
\begin{equation}
    \lim_{k_i,s\to0}{\psi}_n(\{\mathbf{k}\},\mathbf{s},\{\mathbf{q}\})\sim {\psi}_{m+1}(\{\mathbf{k}\},\mathbf{s})\frac{1}{\psi_2(s)}{\psi}_{n-m+1}(\mathbf{s},\{\mathbf{q}\})~.
\end{equation} 
This is not quite the case as we will now show.

To make this soft limit more meaningful, we should really be comparing the soft momenta to another mass-dimensionful scale. Scale invariance allows us to call the momenta $\mathbf{k}_i,\ \mathbf{s}$ soft only \emph{relative} to the remaining $\mathbf{q}_a$. This means that, letting $k_L=\sum_{i=1}^m k_i$ and $E_R=\sum_{a=1}^{n-m}q_a$, by momentum conservation we have $E_L\sim k_L\sim s$ being soft in the sense that $E_L/E_R\sim k_L/E_R\sim s/E_R\ll 1$. As usual with these nested time integrals, because of the oscillatory behaviour of the integrand, we expect the dominant part of this contribution to $\widehat\psi_n$ to come from $\eta_L\sim-1/E_L$ and $\eta_R\sim -1/E_R$. In turn this means we expect the soft limit to pick out $\eta_L/\eta_R\gg 1$, i.e. when the soft vertex is `dragged down' much earlier than the hard one. In particular we learn that the appropriate limit for $R_s(\eta_L,\eta_R)$ is really $(-s\eta_R)\to0$ such that the soft modes have long exited the horizon by $\eta_R$. 

We are now ready to take the limit of \eqref{app:ratio} explicitly. Consider a light scalar with de Sitter mass $\nu=\sqrt{(d/2)^2-(m/H)^2}\leq d/2$ which has softness $\sigma$ at late times $\eta_0\to 0$. The bulk-boundary propagator and power spectrum are
\begin{equation}
    \label{app:bulk-boundary}
    K_s(\eta)=-\frac{i \pi  2^{-\nu }}{\Gamma (\nu )} \left(\frac{\eta}{\eta_0}\right)^{d/2} (-s\eta_0)^{\nu } H_{\nu }^{(2)}(-s \eta )~,\qquad P(s)=\frac{4^{\nu -1} \Gamma (\nu )^2 }{\pi  H}(-\eta_0)^{d-2\nu}H^ds^{-2\nu}
\end{equation}
and correspondingly
\begin{equation}
    \Im K_s(\eta)=-\frac{\pi  2^{-\nu }}{\Gamma (\nu )} \left(\frac{\eta}{\eta_0}\right)^{d/2} (-s\eta_0)^{\nu } J_{\nu }(-s \eta )~.
\end{equation}
The ratio \eqref{app:ratio} contains two time orderings, of which we should expect the ordering in which the soft vertex is earlier ($\eta_L<\eta_R$) to be leading. Let us demonstrate this. First consider the ordering $\eta_L<\eta_R$, for which 
\begin{align}
    \nonumber \lim_{(-s\eta_R)\to0}R_s(\eta_L,\eta_R)&=\lim_{(-s\eta_R)\to0}  -2iP(s)\frac{\mathscr{D}_R\Im K_s(\eta_R)}{\mathscr{D}_R K_s(\eta_R)}\\
    \nonumber &=-2P(s)\lim_{(-s\eta_R)\to0}  \frac{\mathscr{D}_R\left[(-\eta_R)^{d/2} J_{\nu }(-s \eta_R )\right]}{\mathscr{D}_R\left[(-\eta_R)^{d/2} H_{\nu }^{(2)}(-s \eta_R )\right]}\\
    \nonumber &=+2iP(s)\frac{\pi 4^{-\nu}}{\Gamma(\nu)\Gamma(\nu+1)}\frac{\mathscr{D}_R\left[(-\eta_R)^{\frac{d+2\nu}{2}} s^\nu+...\right]}{\mathscr{D}_R\left[(-\eta_R)^{\frac{d-2\nu}{2}}s^{-\nu}(1+\frac{(-s\eta_R)^2}{4(\nu-1)}+...)\right]}\\
    &=+2iP(s)\frac{s^{2\nu} \pi 4^{-\nu}}{\Gamma(\nu)\Gamma(\nu+1)}\frac{\mathscr{D}_R\left[(-\eta_R)^{\frac{d+2\nu}{2}} +...\right]}{\mathscr{D}_R\left[(-\eta_R)^{\frac{d-2\nu}{2}}(1+\frac{(-s\eta_R)^2}{4(\nu-1)}+...)\right]}~.  \label{app:limit-ratio}
\end{align}
From the first line we see that the soft limit of the exchange propagator is only sensitive to the later vertex (and its derivative structure) which makes sense intuitively since, unlike the left blob in Fig.~\ref{fig:factorisation} which can be moved up or down by scale invariance, the softness of the later blob directly is related to $s/E_R$. In this ordering, the later vertex is integrated over $\int_{\eta_L}^{\eta_0}d\eta_R$ which is a region of size $(\eta_0-\eta_L)\sim 1/E_L$. The other possibility is if the soft vertex is the later one ($\eta_L>\eta_R$) which has $\eta_L\in(\eta_R,0)$. This means $(-s\eta_L)<(-s\eta_R)\ll 1$ and so we again expand the ratio as above but with $\eta_R\to \eta_L$. However, this time the later vertex is  integrated over $\int_{\eta_R}^{\eta_0}d\eta_L$ which is a region with a smaller size $1/E_R$ and hence is suppressed relative to the first ordering. Therefore, we conclude that the exchange contribution does indeed factorise with $\eta_R>\eta_L$, and that its overall softness is bounded by the softness of the `hard' vertex at $\eta_R$.

Now we need to use the limit \eqref{app:limit-ratio} to determine this bound. In particular, instead of the simple power spectrum $P(s)\sim s^{-2\nu}$, we see that the factorisation introduces a compensating $s^{2\nu}$. This difference comes from the non-time-ordered Dirichlet part of the bulk-to-bulk propagator which turns $K_s(\eta_R)$ into $\Im K_s(\eta_R)$, or equivalently $H^{(2)}_\nu(-s\eta_R)$ into $J_\nu(-s\eta_R)$. Therefore the dependence on $s$ will come from the ratio of derivatives in the last line of \eqref{app:limit-ratio}. If we focus on the case of a massless scalar with $\nu=d/2$ then we find
\begin{equation}
    \label{app:massless-ratio}
    \lim_{(-s\eta_R)\to0}R_s(\eta_L,\eta_R)=+i\frac{H^{d-1}}{d}\frac{\mathscr{D}_R\left[(-\eta_R)^{d} +...\right]}{\mathscr{D}_R\left[1+\frac{(-s\eta_R)^2}{2(d-2)}+...\right]}~.
\end{equation}
In Section \ref{dSBoundsSection}  we consider soft theories with $\sigma\geq1$. In the case of ordinary theories this means each field carries at least one time or one spatial derivative acting directly on $\phi$ (e.g. $\del_t$ does not in  $\partial_t(\frac{\del_i}{a}\phi)$). Conversely for an enhanced theory, say with $\sigma=1$, the field does not need to carry any derivatives. Let us consider all cases separately:
\begin{itemize}
    \item If $N$ spatial derivatives originally act on $G_s(\eta_1,\eta_2)$ (where $N=0$ , is the case without derivatives) then in momentum space one has $\mathscr{D}_R\sim (i s)^N$ and so \eqref{app:massless-ratio} reduces to 
\begin{equation}
    \lim_{(-s\eta_R)\to0}R_s(\eta_L,\eta_R)=+i\frac{H^{d-1}}{d}(-\eta_R)^{d}+...\sim(E_L/E_R)^0\sim \QQ^{0}
\end{equation}
where we use the scaling $s\to\QQ^{-1}s$ as in the main text. 
\item If instead $\mathscr{D}_R$ contains at least one conformal time derivative, then the soft behaviour of $K_s(-s\eta_R)$ in the denominator is picked out 
\begin{equation}
    \label{app:time-deriv}
    \lim_{(-s\eta_R)\to0}R_s(\eta_L,\eta_R)\sim +i(d-2)H^{d-1}(-\eta_R)^{d-2}s^{-2}+...\sim \QQ^{+2}.
\end{equation}
In $d=2$, the $\log\QQ$ appearing in $K_s(\eta)$ as discussed in the main text is now in the denominator and therefore can only add more softness as $\QQ\to\infty$.
\end{itemize}
In summary, the right vertex either picks up $\QQ^{-N}$ for $N\geq 0$ spatial derivatives or at least $\QQ^{-2}$ for time derivatives and we find the factorisation scales as
\begin{align}
     \lim_{\QQ\to\infty}{\psi}_n(\{\QQ^{-1}\mathbf{k}\},\QQ^{-1}\mathbf{s},\{\mathbf{q}\})&= {\psi}_{m+1}(\{\QQ^{-1}\mathbf{k}\},\QQ^{-1}\mathbf{s})R(\QQ^{-1}s){\psi}_{n-m+1}(\QQ^{-1}\mathbf{s},\{\mathbf{q}\})\\
     &\sim\QQ^{-d}\times{\begin{cases}    
     \QQ^{0}\QQ^{-N}=\QQ^{-N} & \mathscr{D}_R\sim (is)^N,\\
     \QQ^{+2}\QQ^{-2}=\QQ^0 & \mathscr{D}_R\sim (\partial_{\eta_R})^M.
     \end{cases}}
\end{align}
where we defined $R(s)$ to be what is leftover in $R_s(\eta_L,\eta_R)$ once the time dependence has been redistributed to the left $\psi_{m+1}$ and right $\psi_{n-m+1}$ pieces. So, no matter the derivative interactions in the theory, this type of exchange contribution with $\tilde{m}=m$ has the upper bound
\begin{equation}
    \label{app:final-bound}
    \lim_{\QQ\to\infty}{\psi}_n(\{\QQ^{-1}\mathbf{k}\},\{\mathbf{q}\})\leq \mathcal{O}(\QQ^{-d}).
\end{equation}
What if only a proper subset $2\leq \tilde{m}<m$ of the external legs flow into $\mathbf{s}$? In that case, additional soft legs contribute to the softness of the right blob $\psi_{n-\tilde{m}+1}$ which means the whole exchange is subleading to $\tilde{m}=m$. Moreover, from the above argument we see that adding more exchanges to $\psi_{n}$ by creating more soft `blobs' will only increase the softness by $\QQ^{-d}$ for each blob. Therefore the leading exchange-type contribution is a single exchange with $\tilde{m}=m$.

Focusing again on $\tilde{m}=m$, there is another (slightly) less technical way to phrase this argument which ties back to the commonly used flat-space limit \eqref{app:flat-space-limit}. Due to the definite time ordering $\eta_L<\eta_R$ enforced by $(-s\eta_R)\to0$, we find
\begin{equation}
    \begin{aligned}
     \lim_{k_i,s\to0}{\psi}_n(\{\mathbf{k}\},\mathbf{s},\{\mathbf{q}\})&= \lim_{k_i,s\to0}\int_{\eta_L,\eta_R}\left(\cdots\mathscr{D}_L K_s(\eta_L)\right)(-2iP(s))\left(\mathscr{D}_R\Im K_s(\eta_R)\cdots\right)\\
     &=\lim_{k_i,s\to0}\psi_{m+1}(\mathbf{k}_i,\mathbf{s})(-2iP(s))\frac{1}{2i}\int_{\eta_R}\left[\left(\mathscr{D}_RK_s(\eta_R)\cdots\right)-\left(\mathscr{D}_RK_s^*(\eta_R)\cdots\right)\right].
    \end{aligned}
\end{equation}
However, by definition of the bulk-to-boundary propagator $K_s(\eta)=f_s^*(\eta)/f_s^*(\eta_0)$, flipping the spatial momentum's norm has the effect of conjugating $K_{-s}(\eta_R)=K_s^*(\eta_R)$ so we can rewrite this as
\begin{equation}
     \lim_{k_i,s\to0}{\psi}_n(\{\mathbf{k}\},\mathbf{s},\{\mathbf{q}\})=\lim_{k_i,s\to0}\psi_{m+1}(\mathbf{k}_i,s)(-2iP(s))\frac{1}{2i}\left[\psi_{n-m+1}(\mathbf{q}_a,s)-\psi_{n-m+1}(\mathbf{q}_a,-s)\right].
\end{equation}
But we have just recovered the so-called `shifted' coefficient $\tilde{\psi}_{n-m+1}(\mathbf{q}_a,s)\equiv P(s)\mathrm{disc}_s \psi_{n-m+1}(\mathbf{q}_a,s)$ at $\eta_R$ which is found by taking a discontinuity
\begin{gather}
    \mathrm{disc}_s \psi_{n-m+1}(\mathbf{q}_a,s)=\frac{1}{2i}\left[\psi_{n-m+1}(\mathbf{q}_a,s)-\psi_{n-m+1}(\mathbf{q}_a,-s)\right]
\end{gather}
so that, recognising $\lim_{k_i,s\to0}\psi_{m+1}\sim A_{m+1}/E_L$ since the energy-conserving delta function is reduced to a half-integral $1/E_L$, we have recovered the expected \eqref{app:flat-space-limit}. In particular we find
\begin{equation}
     \lim_{k_i,s\to0}{\psi}_n(\{\mathbf{k}\},\mathbf{s},\{\mathbf{q}\})=\lim_{k_i,s\to0}\psi_{m+1}(\mathbf{k}_i,s)(-2iP(s))\mathrm{disc}_s\psi_{n-m+1}(\mathbf{q}_a,s)
\end{equation}
from which we again deduce, since $\psi_{m+1}\sim \QQ^{-d}$ and $P(s)\sim \QQ^{+d}$, that the overall softness is bounded by the later vertex which carries $\lim_{k_i,s\to0}\mathrm{disc}_s\psi_{n-m+1}(\mathbf{q}_a,s)$. We have learned above that $\Im K_s(\eta_R)/K_s(\eta_R)\sim s^{2\nu}=s^{d}$ as $(-s\eta_R)\to0$ (with conformal time derivatives contributing an extra $s^{-2}$ from the denominator in \eqref{app:time-deriv}) so that 
\begin{equation}
    \begin{aligned}
     \lim_{k_i,s\to0}{\psi}_n(\{\mathbf{k}\},\mathbf{s},\{\mathbf{q}\})&\leq \lim_{k_i,s\to0}\mathrm{disc}_s\psi_{n-m+1}(\mathbf{q}_a,s)\\
     &\leq \left[\lim_{k_i,s\to0}\psi_{n-m+1}(\mathbf{q}_a,s)\right] \QQ^{-d}{\begin{cases}    
     \QQ^{0} & \mathscr{D}_R\sim (is)^N,\\
     \QQ^{+2} & \mathscr{D}_R\sim (\partial_{\eta_R})^M.
     \end{cases}}
    \end{aligned}
\end{equation}
But (as was used above) the later vertex wavefunction coefficient itself scales as
\begin{equation}
    \lim_{k_i,s\to0}\psi_{n-m+1}(\mathbf{q}_a,s)\sim{\begin{cases}    
     \QQ^{-N} & \mathscr{D}_R\sim (is)^N,\\
     \QQ^{-2} & \mathscr{D}_R\sim (\partial_{\eta_R})^M
     \end{cases}}
\end{equation}
and so this is an equivalent derivation of the final upper bound \eqref{app:final-bound}.

Finally, since there may be other contributions in the multi-soft limit of $m$ external legs $\mathbf{k}_i$ which \emph{do not} have a soft internal line and therefore scale normally (i.e. $\QQ^{-\sigma m}$ for theories which have softness $\sigma$) we conclude the refined upper bound is \eqref{eq:refined-wf-bound} for \emph{any} wavefunction coefficient in theories with $\sigma\geq 1$ (ordinary or enhanced). 

\subsection{Counting argument}
\label{app:counting}
To illustrate the counting argument, we start with \eqref{ClassicalLoopsUVDivboundRaw} and consider soft theories with a definite $\sigma$. It will be useful to isolate the subset $W_{\rm ext}$ of external vertices $V_{\rm ext}$ which have $1\leq  \sigma m_v<d$. We can then define the softness coming from wavefunctions as 
\begin{equation}
    \mathcal{C}\equiv \sum_{v\in V_{\rm ext}}\min(\sigma m_v,d)
    = \sum_{v\in V_{\rm ext}\backslash W_{\rm ext}}d+\sigma\sum_{v\in W_{\rm ext}}  m_v
    =(V_{\rm ext}-W_{\rm ext})d+\sigma n_{W}
    \label{eq:defining-calC}
\end{equation}
where $n_W$ is the number of soft external lines connecting to the vertex set $W_{\rm ext}$ and satisfies $W_{\rm ext}\leq n_W\leq n$. We used the fact that the 1PI assumption implies $V_{\rm ext}=V_{\rm soft}$ such that $m_v$ counts \emph{external} legs and therefore $n_W\leq n$. To show convergence of Born loops we need $\mathcal{C}\geq d+1$. 

If $V_{\rm ext}=1$ then we naively get $\mathcal{C}=\min(\sigma n,d)$ which is never convergent ($\mathcal{D}_n^{[L]}=0\sim \log\QQ$). The problematic scaling with $\mathcal{C}\sim d$ comes from the exchange contributions discussed in Appendix \ref{app:soft-exchange}, and we saw that the leading scaling $\QQ^{-d}$ came from $\tilde{m}=m$. However, if $V_{\rm ext}=1$, then $\tilde{m}=m$ corresponds to a boundary tadpole diagram (which we chose to subtract at the start) and therefore the leading scaling is actually $ \tilde{m}=m-1\geq 2$ so that, for $V_{\rm ext}=1$, we have $\mathcal{C}=\min(\sigma n,d+\sigma)$. For example the diagrams \eqref{eq:examples-3pt-octopus}, \eqref{eq:examples-4pt-octopus} are part of this class. For the $n=2$ balloon diagram \eqref{eq:problematicClassical}, the exchange (which has no contribution other than the tadpole $\tilde{m}=m=2$) does not contribute to the bound $\mathcal{D}_n^{[L]}\leq d-2\sigma$.

\begin{figure}[htp]
    \centering
\begin{tikzpicture}[scale=1.5,baseline={([yshift=-.6ex]current bounding box.center)}, line cap=round]
    \drawcorr; 
    \coordinate (V1) at (0.25,0.25);
    \coordinate (V2) at (0.75,0.25);
    \coordinate (V3) at (0.75,-0.25);
    \coordinate (V4) at (0.25,-0.25);
    \draw[prop] (V1) -- (0,0.5);
    \draw[prop] (V2) -- (1.0,0.5);
    \draw[prop] (V3) -- (1.0,-0.5);
    \draw[prop] (V4) -- (-0.03,-0.33);
    \draw[prop] (V4) -- (0.06,-0.45);
    \draw[prop] (V4) -- (0.17,-0.53);
    \draw[prop] (V1) -- (V2) -- (V3) -- (V4) -- cycle;
    \foreach \p in {V1,V2,V3,V4} \node[vertex] at (\p){};
    \node[loopvertex] at (V2){};
\end{tikzpicture}\hspace{0.5em}%
$\begin{aligned}
V&=4\\
V_{\rm ext}&=4\\
W_{\rm ext}&=3
\end{aligned}$\hspace{3em}%
\begin{tikzpicture}[scale=1.5,baseline={([yshift=-.6ex]current bounding box.center)}, line cap=round]
    \drawcorr; 
    \coordinate (V1) at (0.2,0.22);
    \coordinate (V2) at (0.5,0.22);
    \coordinate (V3) at (0.8,0.22);
    \coordinate (V4) at (0.8,-0.22);
    \coordinate (V5) at (0.5,-0.22);
    \coordinate (V6) at (0.2,-0.22);
    \coordinate (V7) at ($(V2)!0.5!(V5)$); 
    \coordinate (V8) at ($(V1)!0.5!(V7)$); 
    
    \foreach \ang in {112,139,166} \draw[prop] (V1) -- ++(\ang:0.31); 
    
    \draw[prop] (V2) -- (0.5,0.55);
    \draw[prop] (V3) -- (1.0,0.45);
    
    \foreach \ang in {-80,-57,-33,-10} \draw[prop] (V4) -- ++(\ang:0.35); 
    
    \foreach \ang in {205,245} \draw[prop] (V6) -- ++(\ang:0.31); 
    
    \draw[prop] (V1) -- (V2) -- (V3) -- (V4) -- (V5) -- (V6) -- cycle;
    \draw[prop] (V2) -- (V7) -- (V5);
    \draw[prop] (V1) -- (V8) -- (V7);
    \draw[prop] (V8) -- (V2);
    \foreach \p in {V1,V2,V3,V4,V5,V6,V7,V8} \node[vertex] at (\p){};
    \node[loopvertex] at (V3){};
    \node[loopvertex] at (V8){};
\end{tikzpicture}\hspace{0.5em}%
$\begin{aligned}
V&=8\\
V_{\rm ext}&=5\\
W_{\rm ext}&=3
\end{aligned}$\hspace{3em}%
\begin{tikzpicture}[scale=1.5,baseline={([yshift=-.6ex]current bounding box.center)}, line cap=round]
    \drawcorr; 
    \coordinate (V) at (0.5,-0.08);
    \foreach \ang in {200,235,270,305,340}
        \draw[prop] (V) -- ++(\ang:0.5);
    \draw[prop] (0.5,0.18) circle (0.26);
    \node[vertex] at (V){};
\end{tikzpicture}\hspace{0.5em}%
$\begin{aligned}
V&=1\\
V_{\rm ext}&=1\\
W_{\rm ext}&=0
\end{aligned}$
    \caption{Examples of Born loop diagrams in $d=3$ with $\sigma=1$. Only vertices which have external legs attached count towards $V_{\rm ext}$, and only those which have softness
    $\sigma m_v<d$ count toward $W_{\rm ext}$.  We drop terms with $V_{\rm ext}=1$ where the wavefunction coefficient contributes an exchange of the form Fig.~\ref{fig:factorisation} with $\tilde{m}=m$ which corresponds to a tadpole.}
    \label{fig:counting-examples}
\end{figure}
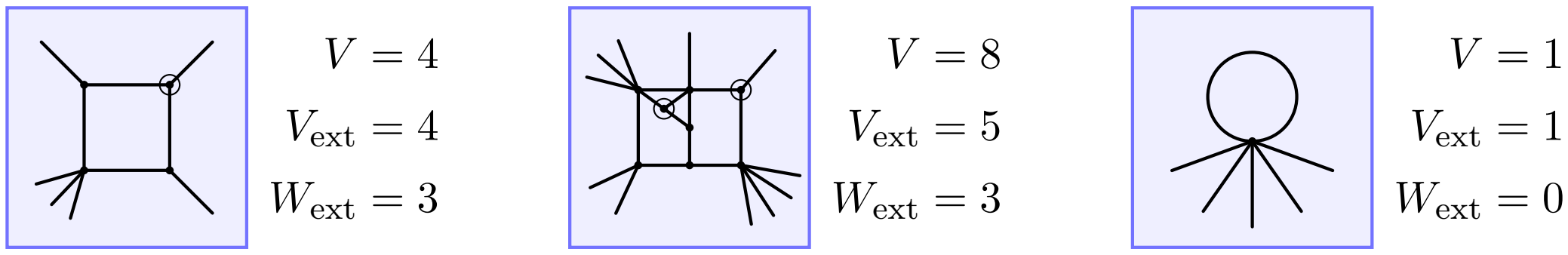

Now considering $V_{\rm ext}\geq 2$, there are three possibilities for $\mathcal{C}\geq (V_{\rm ext}-W_{\rm ext})d+\sigma W_{\rm ext}$:
\begin{itemize}
    \item $W_{\rm ext}=0\implies \mathcal{C}=V_{\rm ext}d\geq 2d$ which is convergent,
    \item $1\leq W_{\rm ext}<V_{\rm ext}\implies \mathcal{C}\geq d+\sigma$  which is convergent,
    \item $W_{\rm ext}=V_{\rm ext}\implies \mathcal{C}= \sigma n$ which may be UV-divergent.
\end{itemize}
To get an upper bound we assume all above cases ($V_{\rm ext}=1$ and all three types of $V_{\rm ext}\geq2$ diagrams) appear as diagram contributions to $B_n^{[L]}$ so that $\mathcal{C}\geq \min(\sigma n,\, 2d,\,  d+\sigma)$. If $\sigma>d$ then $W_{\rm ext}=0$ by definition and therefore $\mathcal{C}\geq 2d$, while the interesting case is if $\sigma\leq d$ whereby $\mathcal{C}\geq \min(\sigma n,\,  d+\sigma)$. Therefore, for any $V_{\rm ext}\geq 1$ and assuming $d\geq 2$, the superficial degree is
\begin{equation}
    \label{eq:appendix-naive-final-bound}
   \mathcal{D}_n^{[L]}\leq d-\mathcal{C}\leq\begin{cases}
        -d & \sigma > d~,\\ 
        -\min(\sigma,\, \sigma n-d) & \sigma \leq d~.\\ 
    \end{cases}
\end{equation}
There is one more detail which can further refine the bound in the case of \emph{parity-invariant ordinary} $\sigma=1$. When the correlator has an odd number of fields (odd $n$), by parity and rotational invariance the loop will vanish unless there is at least one leg which is doubly soft (as $\del_i^2$ or $\partial_\eta$) so that no external $\vk$ is dotted into a loop $\vq$ (otherwise $\int_{\mathbf{q}}\vq\cdot \vk=0$). This means that in our original sum there must exist at least one $m_v$ which we need to upgrade to $m_v+1$. Following the above proof, we simply add $1$ to \eqref{eq:defining-calC} and arrive again to the bounds \eqref{eq:appendix-naive-final-bound} but with $n$ upgraded to $n+1$. For general $n$, this amounts to rounding up to the nearest even number. If we let $\bar{n}=2\lceil n/2\rceil$ for $\sigma=1$ and $\bar{n}=n$ for $\sigma\geq 2$ then we can summarise all cases as \eqref{eq:final-refined-bound}. If the vertex is \emph{enhanced} $\sigma=1$, then it may not even carry a derivative at all which is why we need the ordinary assumption. The reason why $\bar{n}=n$ for odd $\sigma\geq 3$ even for ordinary and parity-invariant theories is because, supposing $d\geq 3$, one can fine tune a combination of operators such that $\del_\eta^3$ is acting on $K_k(\eta)$ and kills the $\mathcal{O}(k^2)$ term. Therefore it is in general not true that an extra spatial derivative must be added for odd $\sigma\geq 3$ theories.

\section{Details of cubic vertex renormalisation}
\label{app:cubic}

\subsection{Are cubic vertices doubly soft?}
Suppose one computed the late-time contact wavefunction coefficient $\psi_3^{(0)}(\mathbf{k}_1,\mathbf{k}_2,\mathbf{k}_3)$ made of the cubic vertex $\dot\phi(\frac{\del_i}{a}\phi)^2$ in a theory of a single massless scalar $\phi$. According to our discussion in Section \ref{sec:bounding-dS}, this operator naively has $\sigma=1$. To illustrate the problem, take $d=3$ and consider the contact contribution from this vertex when the $\del_\eta$ acts on the $k_1$ leg:
\begin{equation}
    \label{app:cubic-start}
    \begin{aligned}
    \psi_3^{(0)}(\{\mathbf{k}\})&\supset \frac{-i\lambda}{3}(\mathbf{k}_2\cdot \mathbf{k}_3)\int_{-\infty}^{\eta_0} d\eta\ a(\eta)\ \del_\eta K_{k_1}(\eta) K_{k_2}(\eta)K_{k_3}(\eta)\\
    &\supset+\frac{\lambda}{3}(\mathbf{k}_2\cdot \mathbf{k}_3)\frac{ k_1^2 \left(k_1^2+3k_1k_2+3k_1k_3+2 \left(k_2^2+3 k_2 k_3+k_3^2\right)\right)}{H k_T^3}\, .
    \end{aligned}
\end{equation}
By Bose symmetry, one must add all three permutations of the derivative structure so that, using \eqref{eq:massless-bulk-boundary} in the single-soft limit of $k_1\to0$, the total is 
\begin{equation}
    \lim_{k_1\to0}\psi_3^{(0)}(\{\mathbf{k}\})= \frac{\lambda }{3H (k_2+k_3)^2} \left[k_3^2 (\vk_1\cdot\vk_2) (2 k_2+k_3)+k_2^2 (\vk_1\cdot\vk_3 ) (k_2+2 k_3)\right]+\mathcal{O}(k_1^2)
\end{equation}
Naively one concludes that, as expected from a vertex with $\frac{\del_i}{a} \phi$, the leading soft scaling is $\mathcal{O}(k_1)$. But $\psi_3(\{\mathbf{k}\})$ is special because, by momentum conservation, in this limit $k_3\sim k_2+\mathcal{O}(k_1)$ so
\begin{equation}
    \begin{aligned}
   \lim_{k_1\to0}\psi_3^{(0)}(\{\mathbf{k}\})&= \frac{\lambda }{3H 4k_2^2} \left[3k_2^3 (\vk_1\cdot\vk_2)+3k_2^3 (\vk_1\cdot\vk_3 ) \right]+\mathcal{O}(k_1^2)\\
    &=\frac{\lambda}{4H}k_2 \mathbf{k}_1\cdot(\vk_2+\vk_3)+\mathcal{O}(k_1^2)\\
    &=\mathcal{O}(k_1^2).
    \end{aligned}
\end{equation}
The same calculation follows for $\frac{\del_i^2}{a^2}\phi(\frac{\del_i}{a}\phi)^2$. Therefore it seems we cannot conclude from our single-soft scaling argument that the cubic vertices $\dot\phi(\frac{\del_i}{a}\phi)^2$ and $\frac{\del_i^2}{a^2}\phi(\frac{\del_i}{a}\phi)^2$ do not get generated by, say, the $\dot\phi^3$ triangle diagram $\psi_3^{(1)}$ which we know scales like $\sigma=2$. (Usually we expect irrelevant operators to only generate even further suppressed operators by power counting, but in de Sitter the Hubble scale spoils this.) However, this enhancement to $\mathcal{O}(k_1^2)$ is purely due to momentum conservation in the special case of 3-point kinematics so that the putative simply soft counterterm cannot match the contribution of a triangle $\psi_3^{(1)}$ in a diagram where one of the three legs is internal. 

To see how this works, we should go back to before the time integrals are performed and can generalise $d$. Suppose the $\sigma=1$ cubic vertex sits at a time $\eta$ somewhere inside the diagram, then we know that the permutation where $\del_\eta$ acts on $k_1$ (the single soft external scale) will automatically scale as $k_1^2$. This means the $\mathcal{O}(k_1)$ contributions could only ever come from the two other permutations where a spatial gradient is on the soft leg, which add to contribute a vertex 
\begin{equation}
    \label{app:cubic-two-perms}
    \int_\eta a^{d-2}(\eta) L_{k_1}(\eta;\eta_1) \left[(\vk_1\cdot \mathbf{p}_A) L_A(\eta;\eta_A)\del_\eta L_B(\eta;\eta_B)+(\vk_1\cdot \mathbf{p}_B)\del_\eta L_A(\eta;\eta_A)L_B(\eta;\eta_B)\right]+\mathcal{O}(k_1^2)
\end{equation}
where $A,B$ denote the two other legs attached to the vertex, which end at other times $\eta_{A,B}$ respectively, and $L_k(\eta;\zeta)$ is a placeholder for either a bulk-to-boundary propagator $L_k(\eta;\eta_0)=K_k(\eta)$ or bulk-to-bulk propagator $L_k(\eta;\zeta<\eta_0)=G_k(\eta,\zeta)$. By momentum conservation, in the soft limit $\mathbf{p}\equiv\mathbf{p}_A=-\mathbf{p}_B+\mathcal{O}(k_1)$ so that the vertex actually contributes
\begin{equation}
    \int_\eta a^{d-2}(\eta) L_{k_1}(\eta;\eta_1) (\vk_1\cdot \mathbf{p}) \left[L_p(\eta;\eta_A)\del_\eta L_p(\eta;\eta_B)-\del_\eta L_p(\eta;\eta_A)L_p(\eta;\eta_B)\right]+\mathcal{O}(k_1^2)
\end{equation}
where we recognise the Wronskian $W_\eta[L_A,L_B]=L_A\del_\eta L_B-\del_\eta L_A L_B$. There are two possibilities:
\begin{itemize}
    \item Both times $\eta_{A,B}$ are on the same side of $\eta$, e.g. $\eta<\eta_A, \eta_B$ (including $\eta_{A,B}=\eta_0$ like \eqref{app:cubic-start}). In this case both hard legs have $L_p(\eta;\eta_{A,B})\propto K_p(\eta)$ (or $\Im K_p(\eta)$ if $\eta>\eta_{A},\eta_B$) so that the Wronskian vanishes exactly and the leading contribution is $\mathcal{O}(k_1^2)$.
    \item The vertex $\eta$ is between $\eta_A$ and $\eta_B$, e.g. $\eta_A<\eta<\eta_B$. In this case the earlier leg is $L_p(\eta;\eta_A)=-2iP(p)K_p(\eta_A)\Im K_p(\eta)$ while the later one is $L_p(\eta;\eta_B)=-2iP(p) \Im K_p(\eta_B)K_p(\eta)$. From the normalisation of the Wronskian of the mode functions $a^{d-1}(\eta)W_\eta[f_k,f_k^*]=i$, one has $W_\eta[K_p,\Im K_p]=1/2a^{d-1}(\eta)P(p)$ so that $W_\eta[L_A,L_B]=ia^{1-d}(\eta)G_p(\eta_A,\eta_B)$. The contribution becomes
    \begin{equation}
        i(\vk_1\cdot\mathbf{p})G_p(\eta_A,\eta_B)\int_{\eta_A}^{\eta_B}\frac{d\eta}{a(\eta)}=-\frac{iH}{2}(\vk_1\cdot\mathbf{p})(\eta_B^2-\eta_A^2)G_p(\eta_A,\eta_B)
    \end{equation}
    which illustrates the $\mathcal{O}(k_1)$ contribution must have time-separated neighbouring vertices.
\end{itemize}
For example, just by estimating the single-soft scaling we have 
\begin{equation}
\begin{gathered}
    \lim_{k_1\to0}
    \begin{tikzpicture}[baseline={([yshift=-.6ex]current bounding box.center)}, line cap=round]
        \useasboundingbox (-0.15,-1.0) rectangle (1.15,0.6);
        \coordinate (M1) at (1/4,-0.4);
        \coordinate (M2) at (1/2,0);
        \coordinate (M3) at (3/4,-0.4);
        \draw[prop] (0.1,0.3) -- (M1);
        \draw[prop] (0.5,0.3) -- (M2);
        \draw[prop] (0.9,0.3) -- (M3);
        \draw[prop] (M1) -- (M2) -- (M3) -- cycle;
        \draw[reheatContour, line width=1.2pt] (-0.15,0.3) -- (1.15,0.3);
        \node[below] at ($(M1)!.5!(M3)$) {\scriptsize$\dot\phi^3$};
        \node[above] at (0.1,0.3) {\scriptsize$\mathbf k_1$};
        \node[above] at (0.5,0.3) {\scriptsize$\mathbf k_2$};
        \node[above] at (0.9,0.3) {\scriptsize$\mathbf k_3$};
    \end{tikzpicture}
    \;\sim\;
    \lim_{k_1\to0}
    \begin{tikzpicture}[baseline={([yshift=-.6ex]current bounding box.center)}, line cap=round]
        \useasboundingbox (-0.15,-1.0) rectangle (1.15,0.6);
        \coordinate (M) at (1/2,-0.4);
        \draw[prop] (0.1,0.3) -- (M);
        \draw[prop] (0.5,0.3) -- (M);
        \draw[prop] (0.9,0.3) -- (M);
        \draw[reheatContour, line width=1.2pt] (-0.15,0.3) -- (1.15,0.3);
        \node[xcircle] (X) at (M) {};
        \node[below] at (X.south) {\scriptsize$\dot\phi\,(\frac{\del_i}{a}\phi)^2$};
        \node[above] at (0.1,0.3) {\scriptsize$\mathbf k_1$};
        \node[above] at (0.5,0.3) {\scriptsize$\mathbf k_2$};
        \node[above] at (0.9,0.3) {\scriptsize$\mathbf k_3$};
    \end{tikzpicture}\,,
    \\[2ex]
    \lim_{k_1\to0}
    \begin{tikzpicture}[baseline={([yshift=-.6ex]current bounding box.center)}, line cap=round]
        \useasboundingbox (-0.15,-1.0) rectangle (2.5,0.6);
        \coordinate (M1) at (1/4,-0.4);
        \coordinate (M2) at (1/2,0);
        \coordinate (M3) at (3/4,-0.4);
        \coordinate (B)  at (1.9,-0.4);
        \draw[prop] (0.1,0.3) -- (M1);
        \draw[prop] (0.5,0.3) -- (M2);
        \draw[prop] (M1) -- (M2) -- (M3) -- cycle;
        \draw[prop] (M3) -- (B);
        \draw[prop] (1.45,0.3) -- (B);
        \draw[prop] (1.75,0.3) -- (B);
        \draw[prop] (2.35,0.3) -- (B);
        \node at (2.0,0.1) {\scriptsize$\cdots$};
        \node[blob] at (B) {};
        \draw[reheatContour, line width=1.2pt] (-0.15,0.3) -- (2.5,0.3);
        \node[below] at ($(M1)!.5!(M3)$) {\scriptsize$\dot\phi^3$};
        \node[above] at (0.1,0.3) {\scriptsize$\mathbf k_1$};
        \node[above] at (0.5,0.3) {\scriptsize$\mathbf k_2$};
    \end{tikzpicture}
    \;\neq\;
    \lim_{k_1\to0}
    \begin{tikzpicture}[baseline={([yshift=-.6ex]current bounding box.center)}, line cap=round]
        \useasboundingbox (-0.15,-1.0) rectangle (2.5,0.6);
        \coordinate (M) at (1/2,-0.4);
        \coordinate (B) at (1.9,-0.4);
        \draw[prop] (0.1,0.3) -- (M);
        \draw[prop] (0.5,0.3) -- (M);
        \draw[prop] (M) -- (B);
        \draw[prop] (1.45,0.3) -- (B);
        \draw[prop] (1.75,0.3) -- (B);
        \draw[prop] (2.35,0.3) -- (B);
        \node at (2.0,0.1) {\scriptsize$\cdots$};
        \node[blob] at (B) {};
        \draw[reheatContour, line width=1.2pt] (-0.15,0.3) -- (2.5,0.3);
        \node[xcircle] (X) at (M) {};
        \node[below] at (X.south) {\scriptsize$\dot\phi\,(\frac{\del_i}{a}\phi)^2$};
        \node[above] at (0.1,0.3) {\scriptsize$\mathbf k_1$};
        \node[above] at (0.5,0.3) {\scriptsize$\mathbf k_2$};
    \end{tikzpicture}\,.
\end{gathered}
\end{equation}
Since we demand that the counterterm for this triangle divergence must accompany and cancel it whenever it nests in a larger diagram, we finally conclude that the ordinary simply soft cubic vertices are \emph{not} generated by the ordinary doubly soft theory \eqref{eq:doubly-EFT}.

\subsection{One-loop triangle check}
To confirm the above conclusion, let us compare the divergence of the triangle $\psi_3^{(1)}$ in \mdreg (letting $d=3-\epsilon$ but continuing the mass to keep $\nu=3/2$ fixed~\cite{Melville:2021lst,Jain:2025maa}) for the $\lambda_{3,0}\dot\phi^3$ vertex of the doubly soft theory at late times $\eta_0\to0$ with the simple cubic counterterms contact wavefunction $\psi_3^{\rm ct}$. This calculation was performed using a Mathematica script developed with the assistance of Claude Opus 5.5.

Because the interaction involves time derivatives, one must worry about the usual inconvenient $\del_\zeta\del_\eta \theta(\eta-\zeta)$ appearing in the bulk-to-bulk propagators $G_k(\eta,\zeta)$. To circumvent these $\delta,\delta'$ appearing in the time integrals, we go to the Hamiltonian formalism~\cite{Senatore:2009cf} in which only $\theta(\eta-\zeta)$ appear, at the cost of introducing an extra `seagull' interaction $H_{\rm int}\supset \frac{3\lambda_{3,0}^2}{4!}\dot\phi^4$ coming from the Legendre transform. For clarity we separate these contributions as $\psi_3^{(1)}=\psi_3^{\rm tri}+\psi_3^{\dot\phi^4}$ and will illustrate the computation by focussing on the triangle $\psi_3^{\rm tri}$, which is given by
\begin{equation*}    
    \psi_3^{\rm tri}=
    \begin{tikzpicture}[baseline={([yshift=-.6ex]current bounding box.center)}, line cap=round, scale=1]
    \useasboundingbox (-0.6,-1.3) rectangle (3.6,2.0);
    \coordinate (M1) at (0.5,-0.6);
    \coordinate (M2) at (1.5,0.6);
    \coordinate (M3) at (2.5,-0.6);
    \draw[prop] (0.2,1.6) -- (M1);
    \draw[prop] (1.5,1.6) -- (M2);
    \draw[prop] (2.8,1.6) -- (M3);
    \draw[prop] (M1) -- (M2) -- (M3);
    \draw[prop] (M1) -- (M3);
    \draw[reheatContour, line width=1.2pt] (-0.6,1.6) -- (3.6,1.6);
    \foreach \a/\b/\q in {M1/M2/\mathbf{q}_1, M2/M3/\mathbf{q}_2, M3/M1/\mathbf{q}_3}{
      \draw[-stealth, thin] ($(\a)!0.3!(\b)!0.2cm!90:(\b)$) -- ($(\a)!0.7!(\b)!0.2cm!90:(\b)$);
      \node at ($(\a)!0.5!(\b)!0.45cm!90:(\b)$) {\scriptsize$\q$};
    }
    \node[left=1pt]  at (M1) {\scriptsize$\eta_1$};
    \node[below=3pt] at (M2) {\scriptsize$\eta_2$};
    \node[right=1pt] at (M3) {\scriptsize$\eta_3$};
    \node[above] at (0.2,1.6) {\scriptsize$\mathbf k_1$};
    \node[above] at (1.5,1.6) {\scriptsize$\mathbf k_2$};
    \node[above] at (2.8,1.6) {\scriptsize$\mathbf k_3$};
\end{tikzpicture}
\begin{aligned}[t]
&=\left(-i\frac{\lambda_{3,0}}{\Lambda_{\rm EFT}^2}\right)^3\int_{\mathbf{q}}\int_{\eta_1,\eta_2,\eta_3}a(\eta_1)a(\eta_2)a(\eta_3)\\
&\qquad \times K_{k_1}'(\eta_1)K_{k_2}'(\eta_2)K_{k_3}'(\eta_3)\\
&\qquad \times \del_{\eta_1}\del_{\eta_2}G_{q_1}(\eta_1,\eta_2)\del_{\eta_2}\del_{\eta_3}G_{q_2}(\eta_2,\eta_3)\del_{\eta_3}\del_{\eta_1}G_{q_3}(\eta_3,\eta_1)
\end{aligned}
\end{equation*}
where we drop all derivatives of Heaviside thetas, the loop variables are $\{\mathbf{q}_1=\mathbf{q},\ \mathbf{q_2}=\mathbf{q}+\mathbf{k}_2,\ \mathbf{q}_3=\mathbf{q}-\mathbf{k}_1\}$, the loop integral has measure $\int \d^dq/(2\pi)^d$ and the time integrals each run from $-\infty(1-i\varepsilon_{\rm BD})$ to $\eta_0$. Although this integral is complicated (it was only recently computed in flat space for the simple $\phi^3$ interaction~\cite{Pimentel:2026kqc}), even using \mdreg instead of usual dim reg, the calculation greatly simplifies because we are only interested in the divergent part at late times.

First, the bulk-to-bulk propagators are expanded out to carve out time-ordered regions. The mode functions $f_k(\eta)$ in \mdreg are the usual ones of a massless scalar in dS with a dimension-dependent power of $\eta$. This means that each set of nested time integrals is just a polynomial in $\eta_{j}$ and exponentials $e^{i\omega \eta_j}$ for some positive frequency $\omega$ which is a linear combination of $k_{j}$ and $q_{j}$ with $j=1,2,3$. These integrals can be easily evaluated using the identity
\begin{equation}
    \int_{-\infty_{\rm BD}}^x \eta ^m e^{i \omega  \eta } \, d\eta =e^{i \omega  x}\sum _{r=0}^m \frac{(-1)^r m! }{(m-r)! (i \omega )^{r+1}}x^{m-r}
\end{equation}
such that the outermost integral up to $x=\eta_0$ only gives the $r=m$ term and the Bunch--Davies $i\varepsilon_{\rm BD}$ prescription has killed the lower bound contributions. After the time integrals and the limit $\eta_0\to0$, the remaining momentum integrand is a sum of rational functions of the kinematic variables $k_j, q_j$ with strictly positive denominators by Bunch--Davies. As in usual dim reg the divergence comes only from the radial part of the measure $d^dq$ so one can perform the angular average of the integrand in $d=3$. We then expand in $q^{-1}$ and pick out the scheme-independent $\int \d q/q$ term which in dim reg appears as $\int \d q/q^{1+\epsilon}$. To perform the angular integration, one way to proceed is to align $\vk_1=(0,0,k_1)$ with $\vk_1\cdot\mathbf{q}=k_1 q\cos\theta_{1q}$ so that the integration is over
\begin{equation}
    \int \frac{d\Omega_2}{4\pi}=\frac{1}{4\pi}\int_{-1}^1 d\cos\theta_{1q} \int_0^{2\pi}d\varphi_q,\quad  \mathbf{q}=q(\sin\theta_{1q}\cos\varphi_q,\sin\theta_{1q}\sin\varphi_q,\cos\theta_{1q}), 
\end{equation}
where $\varphi_q$ is the azimuthal angle. Putting everything together, this gives
\begin{equation}
    \psi_3^{\rm tri}\big|_{1/\epsilon}=\frac{\lambda_{3,0}^3}{\Lambda_{\rm EFT}^6}\frac{H^3 k_1^2 k_2^2 k_3^2 }{64 \pi ^2 k_T^7\epsilon}\left[5\sum k_i^4 +84 \sum_{i\neq j}k_i^3 k_j-226 \sum_{i<j}k_i^2k_j^2-196 k_1 k_2 k_3k_T\right]
\end{equation}
and adding the $\dot\phi^4$ seagull contributions from $\mathcal{L}_{\rm doub}\supset\sqrt{-g}\lambda_{3,0}\dot\phi^3$ gives the final \eqref{eq:triangle-divergence}.

\section{FLRW at one Born loop}\label{FLRWBoundsSection}

We now go beyond Minkowski and de Sitter, showing that the UV behaviour of Born loops in power-law FLRW spacetimes can be similarly bounded. The main challenge here is that the dilation isometry is absent in general FLRW spacetimes, and we can no longer trade the UV scalings with the IR softness of wavefunction coefficients. We must then retreat to the one-loop order and work diagram-by-diagram, the resulting bounds are thus less universal than in de Sitter.

Consider a $(d+1)$-dimensional power-law FLRW spacetime with infinite conformal time in the past (so that the Bunch--Davies vacuum can be defined),
\begin{align}
    \d s^2=a^2(\eta)(-\d\eta^2+\d\mathbf{x}^2)~,\quad a(\eta)=\left(\eta/\eta_*\right)^{-p}~,\quad -\infty<\eta<0~,
\end{align}
with $p=1$ being de Sitter and $p=0$ being Minkowski. $\eta_*<0$ here denotes a characteristic time in the FLRW universe. The negative-frequency mode function of a massless scalar field with a Bunch--Davies initial condition is
\begin{align}
    f_k(\eta)=\frac{\sqrt{\pi}}{2}a^{-1}(\eta)\left(-\eta\right)^{\frac{1}{2}+\frac{(d-3)p}{2}} H^{(2)}_{\frac{1}{2}+\frac{(d-1)p}{2}}(-k\eta)~.
\end{align}
At boundary time $\eta_0$, the two-point wavefunction in the free theory is given in terms of the on-shell free action,
\begin{align}
    \log\Psi=\frac{1}{2}\int \frac{\d^d\mathbf{k}}{(2\pi)^d}  \varphi(\mathbf{k})\varphi(-\mathbf{k})\left[i a^{d-1}(\eta_0)\frac{f'_k(\eta_0)}{f_k(\eta_0)}\right]\equiv \frac{1}{2}\int\frac{\d^d\mathbf{k}}{(2\pi)^d}\varphi(\mathbf{k})\varphi(-\mathbf{k})\psi_2^{(0)}(k;\eta_0)~.
\end{align}
Near the future boundary, the free-theory wavefunction coefficient asymptotes to\footnote{For simplicity, we will not consider the edge case $(d-1)p=1$.}
\begin{align}
    \nonumber \psi_2^{(0)}&\simeq -\frac{\pi  k \left(-k\eta _*/2\right)^{(d-1)p}}{\Gamma \left(\frac{1}{2}+\frac{(d-1)p}{2}\right)^2} \Bigg[1+i \Bigg(\tan \frac{(d-1)p\pi}{2}\\
    &\quad +\frac{ 2/\pi }{-1+(d-1)p }\Gamma \left(\frac{1}{2}+\frac{(d-1)p}{2}\right)^2 \left(\frac{-k\eta _0}{2}\right)^{1-(d-1) p}\Bigg)\Bigg]~,\quad \eta_0\to 0~.
\end{align}
Therefore the power spectrum at the future boundary freezes as a massless adiabatic mode should,
\begin{align}
    B_2^{[0](0)}=-\frac{1}{2\Re \psi_2^{(0)}}=\frac{\Gamma \left(\frac{1}{2}+\frac{(d-1)p}{2}\right)^2}{\pi } \left(\frac{2}{-k\eta _*}\right)^{(d-1)p}\frac{1}{2k}+\mathcal{O}\left(\eta_0^{2}\right)~,
\end{align}
whereas the phase freezes or diverges depending on the expansion parameter $p$:
\begin{align}
    \frac{\Im \psi_2^{(0)}}{\Re \psi_2^{(0)}}=\begin{cases}
        \tan \frac{(d-1)p\pi}{2}~&,\quad p<(d-1)^{-1}~,\\[5pt]
        \frac{ 2/\pi }{-1+(d-1)p }\Gamma \left(\frac{1}{2}+\frac{(d-1)p}{2}\right)^2 \left(\frac{-k\eta _0}{2}\right)^{1-(d-1) p}~&,\quad p>(d-1)^{-1}~.
    \end{cases}
\end{align}
Since the power spectrum plays the role of boundary propagators in a Born loop, it is useful to examine its UV scaling. Depending on the observation time $\eta_0$, there are two distinct cases:
\begin{enumerate}
    \item \textit{Finite time: }$\eta_0<0$. At finite boundary time, the UV scaling agrees with Minkowski since the short modes live effectively in the Minkowski vacuum, henceforth
    \begin{align}
    \lim_{k\to\infty} B_2^{[0](0)}=\frac{1}{2k}\left(\frac{\eta _0}{\eta _*}\right)^{(d-1)p}\sim k^{-1}~&,\quad \eta_0<0~.
    \end{align}
    The OPE limit in position space is therefore
    \begin{align}
    \lim_{\delta\equiv|\mathbf{x}-\mathbf{y}|\to 0} \partial_{\eta_0}^m \partial_{\mathbf{x}}^n B_2^{[0](0)}(\eta_0;\mathbf{x},\mathbf{y})\sim
        \delta^{-(d-1)-m-n}~,\quad \eta_0<0~,\label{OPEfiniteTime}
    \end{align}
    exactly matching the Minkowski result. Note that here the time derivative is schematic and is understood to act only on either vertex before taking the equal-time limit.

    \item \textit{Future infinity: }$\eta_0=0$. After sending the boundary time to exact zero, further taking $k\to \infty$ does \emph{not} recover the Minkowski modes and the contribution is intrinsically from the curved spacetime.
    \begin{align}
    \lim_{k\to\infty} B_2^{[0](0)}=\frac{\Gamma \left(\frac{1}{2}+\frac{(d-1)p}{2}\right)^2}{2^{1-(d-1)p}\pi}\frac{\left(-\eta _*\right)^{-(d-1) p}}{k^{1+(d-1)p}}\sim k^{-1-(d-1)p}~&,\quad \eta_0=0~.
    \end{align}
    These different scalings are technically due to the non-commuting limits of sending $k\to \infty$ and $\eta_0\to 0$. The OPE limit in position space is therefore\footnote{Note that the $\eta_0\to 0$ limit is taken after taking time derivatives. Since each time derivative brings down one power of $-\eta_0\sim c\delta$, $c<1$, we also deduct the corresponding power of $\delta$ for the estimate.}
    \begin{align}
    \lim_{\delta\equiv|\mathbf{x}-\mathbf{y}|\to 0} \partial_{\eta_0}^m \partial_{\mathbf{x}}^n B_2^{[0](0)}(\eta_0;\mathbf{x},\mathbf{y})\sim
        \delta^{(d-1)(p-1)-m-n}~,\quad \eta_0=0~.\label{OPEfutureInfinity}
    \end{align}
\end{enumerate}

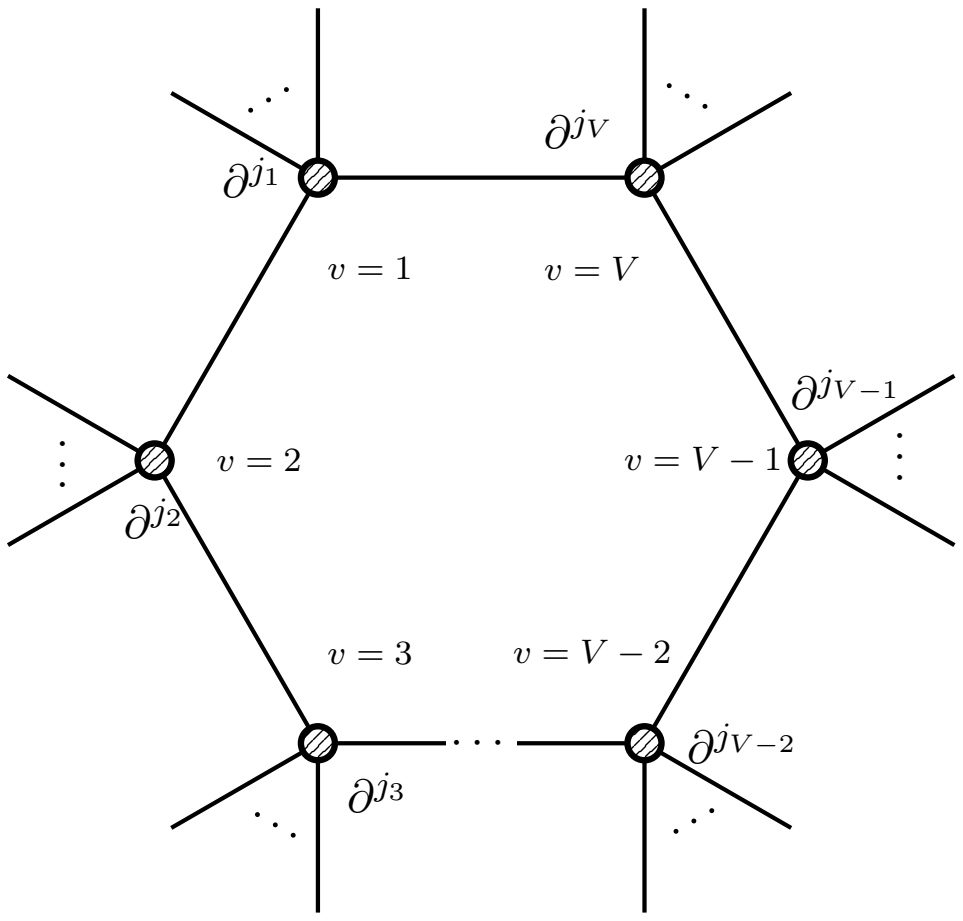
\begin{figure}[ht] 
	\centering 
	\begin{tikzpicture}[ scale=.8, transform shape, vertex/.style={ circle, draw=black, line width=1.2pt, minimum size=8pt, inner sep=0pt, fill=white, postaction={ pattern={Lines[ angle=45, distance=1.5pt, line width=.25pt ]}, pattern color=black } }, vlabel/.style={font=\scriptsize,inner sep=1pt}, every path/.style={line width=.8pt} ] \def\R{2.7} \def\L{1.4} \foreach \i/\a in {1/180,2/120,3/60,4/0,5/-60,6/-120} \coordinate (v\i) at (\a:\R); \draw (v1)--(v2)--(v3)--(v4)--(v5); \draw (v5)--($(v5)!.42!(v6)$); \draw ($(v5)!.58!(v6)$)--(v6)--(v1); \foreach \i/\a in {1/180,2/120,3/60,4/0,5/-60,6/-120}{ \foreach \o in {-30,30} \draw (v\i)--++(\a+\o:\L); \node[fill=white,inner sep=1pt,rotate=\a-90] at ($(v\i)+(\a:.75)$) {$\cdots$}; } \node[fill=white,inner sep=1pt] at ($(v5)!.5!(v6)$) {$\cdots$}; \foreach \i in {1,...,6} \node[vertex] at (v\i) {}; \node[vlabel] at ($(v2)!.32!(0,0)$) {$v=1$}; \node[vlabel] at ($(v1)!.32!(0,0)$) {$v=2$}; \node[vlabel] at ($(v6)!.32!(0,0)$) {$v=3$}; \node[vlabel] at ($(v5)!.32!(0,0)$) {$v=V-2$}; \node[vlabel] at ($(v4)!.32!(0,0)$) {$v=V-1$}; \node[vlabel] at ($(v3)!.32!(0,0)$) {$v=V$}; \node[left=4pt] at (v2) {$\partial^{j_1}$}; \node[below=5pt] at (v1) {$\partial^{j_2}$}; \node[below right=4pt] at (v6) {$\partial^{j_3}$}; \node[right=6pt] at (v5) {$\partial^{j_{V-2}}$}; \node[above left=4pt] at (v3) {$\partial^{j_V}$}; \node[above=8pt] at (v4) {$~~~~~\partial^{j_{V-1}}$}; 
	\end{tikzpicture}
	\caption{One-loop Schwinger--Keldysh diagram with multiple derivatives at each vertex. Out of the $j_v$ derivatives at the $v$th vertex, $q_v$ derivatives act on the loop.} \label{fig:one-loopSKUVestimate} 
\end{figure}

We now use the UV behaviour of the boundary power spectrum \eqref{OPEfiniteTime}, \eqref{OPEfutureInfinity} to bound the one-Born-loop contributions. Consider a massless scalar EFT with interactions of the schematic form
\begin{align}
    S_{\rm int}\supset\int_{-\infty}^{\eta_0} \d^{d+1} x\, a^{d+1}(\eta) \sum_{j=N}^\infty c_j \Poly_j\left(\frac{\partial_\eta}{a(\eta)},\frac{\partial_{\mathbf{x}}}{a(\eta)}\right)\phi^N~,
\end{align}
where we have assumed shift symmetry so that each field has at least one derivative. At one-loop order, $n$-point correlators are computed by polygon diagrams with $V$ vertices (see Figure \ref{fig:one-loopSKUVestimate}). As discussed in Section \ref{SKperspectiveSubsection}, Born loops are linear combinations of mixed-time-ordered diagrams in the Schwinger--Keldysh formalism. In position space, these mixed-time-ordered loops diverge only when all $V$ vertices approach the same boundary point $(\eta_0,\mathbf{\bar x})$ with $\mathbf{\bar x}=(\mathbf{x}_1+\cdots+\mathbf{x}_V)/V$. Therefore, we can isolate the most UV-divergent region of the spacetime integrals,
\begin{align}
    \nonumber B_n^{[1]} &\sim \sum_{\sf \{a\}=\text{mixed}} \int \left[\prod_{v=1}^V \d^d \mathbf{x}_v \right]\int_{-\infty}^{\eta_0}\Bigg[\prod_{v=1}^V \d \eta_v \,a^{d+1}(\eta_v)\,\Poly_{j_v}\left(\frac{\partial_\eta}{a(\eta)}\frac{\partial_{\mathbf{x}}}{a(\eta)}\right) \\
    \nonumber &\qquad\qquad\qquad\qquad\qquad\times K_{{\sf a}_v}^{N_v-2}(\eta_v,\mathbf{x}_v;\cdots) G_{\sf{a}_v \sf{a}_{v+1}}(\eta_v,\mathbf{x}_v;\eta_{v+1},\mathbf{x}_{v+1})\Bigg]\\
    \nonumber &\sim \sum_{\sf \{a\}=\text{mixed}}\int\d^d\mathbf{\bar x}\int_{|\mathbf{y}|\lesssim \delta} \left[\prod_{v=1}^{V-1} \d^d \mathbf{y}_v \right]\int_{\eta_0-c\delta}^{\eta_0}\Bigg[\prod_{v=1}^V \d \eta_v \,a^{d+1}(\eta_v)\,\Poly_{j_v}\left(\frac{\partial_\eta}{a(\eta)},\frac{\partial_{\mathbf{x}}}{a(\eta)}\right)\\
    &\qquad\qquad\qquad\qquad\qquad\times K_{{\sf a}_v}^{N_v-2}(\eta_v,\mathbf{x}_v;\cdots) G_{\sf{a}_v \sf{a}_{v+1}}(\eta_v,\mathbf{x}_v;\eta_{v+1},\mathbf{x}_{v+1})\Bigg]+\text{UV-finite}~,
\end{align}
where $\mathbf{y}_v\equiv \mathbf{x}_v- \mathbf{x}_{v+1}$ are the relative displacements between neighbouring points. The boundary point is approached temporally first (we choose $0<c<1$ to ensure that the vertices are space-like separated) so that all propagators reduce to the power spectrum. We can then apply the scalings of the boundary power spectrum estimate above. Assuming that at the $v$-th vertex, out of $j_v$ derivatives, $q_v$ acts on the internal propagators ($2\leq q_v\leq j_v-1$ when $N\geq1$), then we have
\begin{align}
    \Poly_{q_v}\left(\frac{\partial_\eta}{a(\eta)},\frac{\partial_{\mathbf{x}}}{a(\eta)}\right) B_2^{[0](0)}\sim & [a(\eta)]^{-q_v}\Poly_{q_v}'\left(\partial_\eta,\partial_{\mathbf{x}}\right) B_2^{[0](0)}
    \sim \begin{cases}
        \delta^{-(d-1+q_v)}~, & \eta_0<0~,\\[5pt]
        \delta^{(d-1+q_v) (p-1)}~,&\eta_0=0~.
    \end{cases}
\end{align}
where for the finite-time case $\eta_0<0$, the scale factors are nullified as they do not scale with $\delta\to 0$. Applying this estimate to the Born loop, we further approximate
\begin{align}
    \nonumber B_n^{[1]}&\lesssim  \int\d^d\mathbf{\bar x}\,\prod_{v=1}^V \Poly_{j_v-q_v}\left(\partial_{\eta_0},\partial_{\mathbf{\bar x}}\right)K_{{\sf a}_v}^{N_v-2}(\eta_0,\mathbf{\bar x};\cdots)\\
    \nonumber&\times\underbrace{\delta^{d(V-1)}}_{\text{spatial volume}}\times\underbrace{\delta^{V}}_{\text{temporal volume}}\begin{cases}
        \underbrace{\delta^{0}}_{\text{scale factors}} \times\underbrace{\delta^{-\sum_v(d-1+q_v)}}_{\text{differentiated propagators}}&,~ \eta_0<0~,\\[25pt]
        \underbrace{\delta^{-\sum_v (d+1)p}\, \delta^{\sum_v (j_v-q_v)p}}_{\text{scale factors}} \quad \times \underbrace{\delta^{\sum_v(d-1+q_v) (p-1)}}_{\text{differentiated propagators}}&,~ \eta_0=0~.
    \end{cases}
\end{align}
In terms of the asymptotic momentum parameter $\xi\sim\delta^{-1}\to \infty$, we arrive at the following one-loop bound on the superficial degree of divergence $\mathcal{D}^{[1]}_n$ for shift symmetric scalar theories in power-law FLRW spacetimes:
\begin{keyeqn}
    \begin{align}\label{FLRWCLUVBound}
    \mathcal{D}^{[1]}_n&\lesssim   \begin{cases}
        d-2V+\sum_v q_v~&,\quad \text{finite time: }\eta_0<0~,\\[5pt]
        d-2V-\sum_v [p(j_v-2)-q_v]~&,\quad \text{future infinity: }\eta_0=0~.
    \end{cases}
    \end{align}
\end{keyeqn}
Again due to the non-commutativity between the UV limit and the late-time limit, the UV behaviour of Born loops can become drastically different: finite-time Born loops in FLRW spacetime diverge identically as in Minkowski, whereas Born loops at the future conformal boundary carry intrinsic information about the curved spacetime. In particular, with a higher-derivative interaction, the former always diverges more badly while the latter can even become more convergent, depending on the cosmic dilution rate i.e. the value of $p$.

As a consistency check, taking the Minkowski case $p=0$ in the second row of \eqref{FLRWCLUVBound} with $\eta_0=0$ reproduces the first row for finite-time Born loops, which agrees with the intuition that at finite time of FLRW, the UV behaviour of Born loops is equivalent to that in Minkowski. Another check is that for $p=0$, taking $V=1$ ($V=2$) and $\sum_v q_v=2N$ ($\sum_v q_v=4N$), one reproduces the divergence estimate in \eqref{B21CLMink} (\eqref{B41CLMink}). Furthermore, taking the de Sitter case with $p=1$, we arrive at $\xi^{d-\sum_v(j_v-q_v)}$, which is indeed what one expects from a shift-symmetric theory with $\sum_v(j_v-q_v)\geq V$ spatial derivatives acting outside of the loop (multiple ordinary Adler zeros, see e.g. \eqref{ClassicalLoopsUVDivboundRaw}).
 
\bibliographystyle{JHEP}
\bibliography{Born_refs}

\end{document}